\documentclass[10pt,letterpaper]{rtp_tech_report}

\usepackage{url}
\usepackage{algorithm}
\usepackage[noend]{algorithmic}
\usepackage{tikz,pgfplots}
\pgfplotsset{compat=1.18}
\usetikzlibrary{arrows.meta,decorations.pathreplacing,calc,positioning,fit,backgrounds,patterns}
\tikzset{
  every picture/.append style={
    execute at begin picture={%
      \renewcommand{\rmfamily}{\fontfamily{ptm}\selectfont}\rmfamily
      \renewcommand{\footnotesize}{\fontsize{8}{9.5}\selectfont}%
      \renewcommand{\small}{\fontsize{9}{11}\selectfont}%
    }
  }
}

\newlength{\origcol}
\definecolor{otblue}{HTML}{0072B2}
\definecolor{otorange}{HTML}{E69F00}
\definecolor{otteal}{HTML}{009E73}
\definecolor{otpurple}{HTML}{CC79A7}
\definecolor{otgray}{HTML}{5A5A5A}
\definecolor{hwamber}{RGB}{236,214,174}
\definecolor{hwamberdark}{RGB}{138,94,28}

\newcounter{orcaline}
\newcommand{\orcaln}{\stepcounter{orcaline}\makebox[1.45em][r]{\fontsize{7.8}{9.6}\selectfont\textbf{\arabic{orcaline}}}\hspace{0.65em}}
\newcommand{\orcabar}{\hspace{0.16em}\smash{\color{black!82}\rule[-0.32\baselineskip]{0.48pt}{1.06\baselineskip}}\hspace{0.56em}}
\newcommand{\kw}[1]{\textbf{#1}}
\newcommand{\id}[1]{\textit{#1}}

\newcommand{\orcastep}[1]{\vspace{1.8pt}\hspace*{2.10em}{\fontsize{8.6}{10.2}\selectfont\color{black!62}\textit{// #1}}\par\vspace{0.5pt}}
\newcommand*{\econame}{ECO}
\newcommand{\eco}{\econame\xspace}
\newcommand*{\sysname}{SP-ECO}
\newcommand{\sys}{\sysname\xspace}

\DeclareRobustCommand{\eqstar}{\textcolor{rtpblue}{\bm{*}}}
\title{\sysname: Zero-Overhead Online Tile Planning for Expert-Parallel MoE Decoding}

\author[1,\#,\eqstar]{Peng Chen}
\author[2,\eqstar]{Yong Li}
\author[1,\#]{Jiarui Liu}
\author[2]{Ling Tang}
\author[1]{Hailiang Zhao}
\author[1,\#]{Xianliang Chen}
\author[2]{Kan Liu}
\author[2]{Tao Lan}
\author[1]{Shuiguang Deng}

\affiliation[1]{Zhejiang University}
\affiliation[2]{Alibaba Group}

\abstract{
  Expert-parallel Mixture-of-Experts (MoE) decoding on parallel AI accelerators (hereafter \emph{devices}) is limited by high-bandwidth memory (HBM) weight reads and pipeline stalls on the slowest device. Existing optimizations improve one factor at the expense of another: sharing execution units (EUs) on an accelerator between communication and matrix multiplications (MegaMoE~\cite{deepgemm,dsv4}) throttles HBM bandwidth, whereas splitting tokens evenly across duplicated hot experts (EPLB~\cite{deepseekai2024deepseekv3}) triggers extra weight reads and pads fixed-size hardware tiles.\par\vspace{1.8mm}

  We propose \eco{}, a single-kernel execution scheme built on spatial EU partitioning in SP-MoE~\cite{gcmoe} (SP-MoE + \eco{}, denoted \sys{}) that uses dedicated communication EUs to remove dispatch stalls and tile imbalance with zero critical-path overhead. \eco{} replaces SP-MoE's three-step dispatch handshake with a two-step push-then-pull protocol that broadcasts compact routes before pulling activations on demand. While compute EUs run the local shared expert and single-copy (1-copy) experts, communication EUs pack tokens for duplicated (multi-copy) experts into whole tiles online and leave unused copies idle. Across 8--32 devices on DeepSeek-V4.1-Flash and GLM-5.3 production traces, \sys{} reduces MoE layer latency by up to $29.1\%$ over MegaMoE + EPLB, matching an offline oracle within $1\,\mu$s on most settings. In live 32-device SGLang serving, \sys{} cuts end-to-end time per output token (TPOT) by $10.8\text{--}11.7\%$ up to $32\mathrm{K}$ context ($516.7\mathrm{k\,tok/s}$).
}

\begin{document}

\maketitle
\begin{NoHyper}
\begingroup
\makeatletter
\def\@thefnmark{}%
\@footnotetext{$^{\eqstar}$Equal contribution.}
\@footnotetext{$^{\#}$Work done during internship at Alibaba.}
\@footnotetext{Emails: \begin{tabular}[t]{@{}l@{}}\texttt{\{pgchen,22621231,hliangzhao,22651137,dengsg\}@zju.edu.cn},\\ \texttt{\{brucelee.ly,lingqingyan.tl,liukan.lk,tao.lant\}@alibaba-inc.com}.\end{tabular}}
\makeatother
\endgroup
\end{NoHyper}

%-------------------------------------------------------------------------------
\section{Introduction}
\label{sec:intro}
%-------------------------------------------------------------------------------

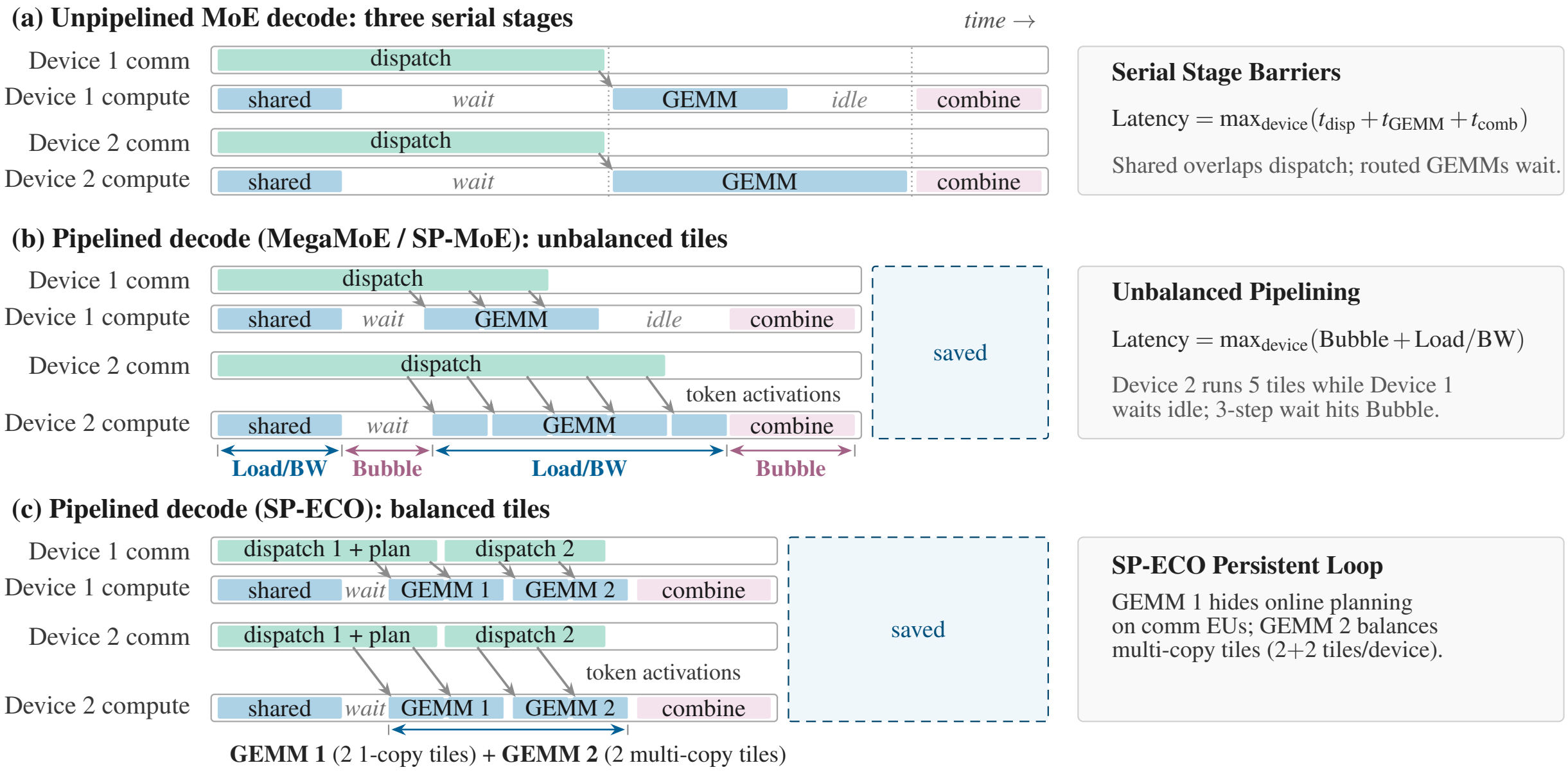
\begin{figure}[!htb]
  \centering
  \resizebox{0.98\textwidth}{!}{%
    \begin{tikzpicture}[font=\rmfamily\fontsize{7.8}{9.0}\selectfont, x=1cm, y=0.58cm,
        >={Stealth[length=1.55mm, width=1.22mm]},
        lane/.style={rounded corners=1.0pt, draw=black!34, line width=0.44pt, fill=white},
        bar/.style={rounded corners=0.6pt, draw=none},
        tile/.style={rounded corners=0.4pt, draw=none, fill=otblue!32},
        card/.style={rounded corners=1.6pt, draw=black!18, fill=black!2.2, line width=0.42pt},
        tarr/.style={draw=black!45, line width=0.72pt, ->}]
      \path (-0.32,-5.35) (16.46,8.95);

      % ---- (a) Unpipelined serial baseline ----
      \node[anchor=west, font=\rmfamily\fontsize{8.4}{9.6}\selectfont\bfseries, text=black!90] at (-0.32,8.62)
      {(a) Unpipelined MoE decode: three serial stages};
      \node[anchor=east, font=\rmfamily\fontsize{7.4}{8.5}\selectfont\itshape, text=black!68] at (10.90,8.62) {time $\rightarrow$};

      \node[anchor=east, font=\rmfamily\fontsize{7.8}{8.9}\selectfont, text=black!78] at (1.84,7.88) {Device 1 comm};
      \draw[lane] (1.94,7.63) rectangle (10.90,8.13);
      \fill[bar, fill=otteal!30] (2.01,7.68) rectangle (6.15,8.08);
      \node[font=\rmfamily\fontsize{7.4}{8.5}\selectfont, text=black!88] at (4.08,7.88) {dispatch};

      \node[anchor=east, font=\rmfamily\fontsize{7.8}{8.9}\selectfont, text=black!78] at (1.84,7.16) {Device 1 compute};
      \draw[lane] (1.94,6.91) rectangle (10.90,7.41);
      \fill[bar, fill=otblue!32] (2.01,6.96) rectangle (3.34,7.36);
      \node[font=\rmfamily\fontsize{7.4}{8.5}\selectfont, text=black!90] at (2.675,7.16) {shared};
      \node[font=\rmfamily\fontsize{7.4}{8.5}\selectfont\itshape, text=black!56] at (4.745,7.16) {wait};
      \fill[bar, fill=otblue!32] (6.24,6.96) rectangle (8.11,7.36);
      \node[font=\rmfamily\fontsize{7.4}{8.5}\selectfont, text=black!90] at (7.175,7.16) {GEMM};
      \node[font=\rmfamily\fontsize{7.4}{8.5}\selectfont\itshape, text=black!50] at (8.775,7.16) {idle};
      \fill[bar, fill=otpurple!22] (9.49,6.96) rectangle (10.83,7.36);
      \node[font=\rmfamily\fontsize{7.4}{8.5}\selectfont, text=black!88] at (10.16,7.16) {combine};

      \node[anchor=east, font=\rmfamily\fontsize{7.8}{8.9}\selectfont, text=black!78] at (1.84,6.36) {Device 2 comm};
      \draw[lane] (1.94,6.11) rectangle (10.90,6.61);
      \fill[bar, fill=otteal!30] (2.01,6.16) rectangle (6.15,6.56);
      \node[font=\rmfamily\fontsize{7.4}{8.5}\selectfont, text=black!88] at (4.08,6.36) {dispatch};

      \node[anchor=east, font=\rmfamily\fontsize{7.8}{8.9}\selectfont, text=black!78] at (1.84,5.64) {Device 2 compute};
      \draw[lane] (1.94,5.39) rectangle (10.90,5.89);
      \fill[bar, fill=otblue!32] (2.01,5.44) rectangle (3.34,5.84);
      \node[font=\rmfamily\fontsize{7.4}{8.5}\selectfont, text=black!90] at (2.675,5.64) {shared};
      \node[font=\rmfamily\fontsize{7.4}{8.5}\selectfont\itshape, text=black!56] at (4.745,5.64) {wait};
      \fill[bar, fill=otblue!32] (6.24,5.44) rectangle (9.39,5.84);
      \node[font=\rmfamily\fontsize{7.4}{8.5}\selectfont, text=black!90] at (7.815,5.64) {GEMM};
      \fill[bar, fill=otpurple!22] (9.49,5.44) rectangle (10.83,5.84);
      \node[font=\rmfamily\fontsize{7.4}{8.5}\selectfont, text=black!88] at (10.16,5.64) {combine};

      \draw[densely dotted, draw=black!40, line width=0.45pt] (6.195,5.36) -- (6.195,8.16);
      \draw[densely dotted, draw=black!40, line width=0.45pt] (9.44,5.36) -- (9.44,8.16);

      % Right summary card for (a)
      \draw[card] (11.22,5.39) rectangle (16.42,8.13);
      \node[anchor=west, font=\rmfamily\fontsize{7.8}{8.9}\selectfont\bfseries, text=black!88] at (11.46,7.62) {Serial Stage Barriers};
      \node[anchor=west, font=\rmfamily\fontsize{7.4}{8.5}\selectfont, text=black!84] at (11.46,6.76)
      {$\text{Latency}=\max_{\text{device}}(t_{\text{disp}}+t_{\text{GEMM}}+t_{\text{comb}})$};
      \node[anchor=west, font=\rmfamily\fontsize{7.2}{8.3}\selectfont, text=black!65] at (11.46,5.90)
      {Shared overlaps dispatch; routed GEMMs wait.};

      % ---- (b) Pipelined decode (MegaMoE / SP-MoE) ----
      \node[anchor=west, font=\rmfamily\fontsize{8.4}{9.6}\selectfont\bfseries, text=black!90] at (-0.32,4.55)
      {(b) Pipelined decode (MegaMoE / SP-MoE): unbalanced tiles};

      \node[anchor=east, font=\rmfamily\fontsize{7.8}{8.9}\selectfont, text=black!78] at (1.84,3.82) {Device 1 comm};
      \draw[lane] (1.94,3.57) rectangle (8.90,4.07);
      \fill[bar, fill=otteal!30] (2.01,3.62) rectangle (5.55,4.02);
      \node[font=\rmfamily\fontsize{7.4}{8.5}\selectfont, text=black!90] at (3.78,3.82) {dispatch};

      \node[anchor=east, font=\rmfamily\fontsize{7.8}{8.9}\selectfont, text=black!78] at (1.84,3.10) {Device 1 compute};
      \draw[lane] (1.94,2.85) rectangle (8.90,3.35);
      \fill[bar, fill=otblue!32] (2.01,2.90) rectangle (3.34,3.30);
      \node[font=\rmfamily\fontsize{7.4}{8.5}\selectfont, text=black!90] at (2.675,3.10) {shared};
      \node[font=\rmfamily\fontsize{7.4}{8.5}\selectfont\itshape, text=black!56] at (3.78,3.10) {wait};
      \fill[tile] (4.22,2.90) rectangle (4.81,3.30);
      \fill[tile] (4.86,2.90) rectangle (5.45,3.30);
      \fill[tile] (5.50,2.90) rectangle (6.09,3.30);
      \node[fill=otblue!32, fill opacity=0.84, text opacity=1, inner xsep=1.5pt, inner ysep=0.5pt, rounded corners=0.4pt, font=\rmfamily\fontsize{7.2}{8.3}\selectfont, text=black!92] at (5.155,3.10) {GEMM};
      \node[font=\rmfamily\fontsize{7.4}{8.5}\selectfont\itshape, text=black!50] at (6.79,3.10) {idle};
      \fill[bar, fill=otpurple!22] (7.49,2.90) rectangle (8.83,3.30);
      \node[font=\rmfamily\fontsize{7.4}{8.5}\selectfont, text=black!90] at (8.16,3.10) {combine};

      \node[anchor=east, font=\rmfamily\fontsize{7.8}{8.9}\selectfont, text=black!78] at (1.84,2.24) {Device 2 comm};
      \draw[lane] (1.94,1.99) rectangle (8.90,2.49);
      \fill[bar, fill=otteal!30] (2.01,2.04) rectangle (6.80,2.44);
      \node[font=\rmfamily\fontsize{7.4}{8.5}\selectfont, text=black!90] at (4.405,2.24) {dispatch};

      \node[anchor=east, font=\rmfamily\fontsize{7.8}{8.9}\selectfont, text=black!78] at (1.84,1.14) {Device 2 compute};
      \draw[lane] (1.94,0.89) rectangle (8.90,1.39);
      \fill[bar, fill=otblue!32] (2.01,0.94) rectangle (3.34,1.34);
      \node[font=\rmfamily\fontsize{7.4}{8.5}\selectfont, text=black!90] at (2.675,1.14) {shared};
      \node[font=\rmfamily\fontsize{7.4}{8.5}\selectfont\itshape, text=black!56] at (3.83,1.14) {wait};
      \fill[tile] (4.31,0.94) rectangle (4.90,1.34);
      \fill[tile] (4.95,0.94) rectangle (5.54,1.34);
      \fill[tile] (5.59,0.94) rectangle (6.18,1.34);
      \fill[tile] (6.23,0.94) rectangle (6.82,1.34);
      \fill[tile] (6.87,0.94) rectangle (7.46,1.34);
      \node[fill=otblue!32, fill opacity=0.84, text opacity=1, inner xsep=1.5pt, inner ysep=0.5pt, rounded corners=0.4pt, font=\rmfamily\fontsize{7.2}{8.3}\selectfont, text=black!92] at (5.885,1.14) {GEMM};
      \fill[bar, fill=otpurple!22] (7.49,0.94) rectangle (8.83,1.34);
      \node[font=\rmfamily\fontsize{7.4}{8.5}\selectfont, text=black!90] at (8.16,1.14) {combine};

      \draw[rounded corners=0.9pt, densely dashed, draw=otblue!60!black, fill=otblue!6, line width=0.44pt]
      (9.02,0.89) rectangle (10.90,4.07);
      \node[font=\rmfamily\fontsize{7.4}{8.5}\selectfont, text=otblue!70!black] at (9.96,2.48) {saved};

      % Dimension spans under Device 2
      \draw[draw=black!45, line width=0.42pt] (2.01,0.56) -- (2.01,0.78);
      \draw[draw=black!45, line width=0.42pt] (3.34,0.56) -- (3.34,0.78);
      \draw[draw=black!45, line width=0.42pt] (4.31,0.56) -- (4.31,0.78);
      \draw[draw=black!45, line width=0.42pt] (7.46,0.56) -- (7.46,0.78);
      \draw[draw=black!45, line width=0.42pt] (8.83,0.56) -- (8.83,0.78);

      \draw[draw=otblue!85!black, line width=0.52pt, <->] (2.04,0.67) -- (3.31,0.67);
      \node[font=\rmfamily\fontsize{7.0}{8.0}\selectfont\bfseries, text=otblue!85!black] at (2.675,0.34) {Load/BW};
      \draw[draw=otpurple!80!black, line width=0.52pt, <->] (3.37,0.67) -- (4.28,0.67);
      \node[font=\rmfamily\fontsize{7.0}{8.0}\selectfont\bfseries, text=otpurple!80!black] at (3.825,0.34) {Bubble};
      \draw[draw=otblue!85!black, line width=0.52pt, <->] (4.34,0.67) -- (7.43,0.67);
      \node[font=\rmfamily\fontsize{7.0}{8.0}\selectfont\bfseries, text=otblue!85!black] at (5.885,0.34) {Load/BW};
      \draw[draw=otpurple!80!black, line width=0.52pt, <->] (7.49,0.67) -- (8.80,0.67);
      \node[font=\rmfamily\fontsize{7.0}{8.0}\selectfont\bfseries, text=otpurple!80!black] at (8.145,0.34) {Bubble};

      % Right summary card for (b)
      \draw[card] (11.22,0.89) rectangle (16.42,4.07);
      \node[anchor=west, font=\rmfamily\fontsize{7.8}{8.9}\selectfont\bfseries, text=black!88] at (11.46,3.56) {Unbalanced Pipelining};
      \node[anchor=west, font=\rmfamily\fontsize{7.4}{8.5}\selectfont, text=black!84] at (11.46,2.70)
      {$\text{Latency}=\max_{\text{device}}(\text{Bubble}+\text{Load}/\text{BW})$};
      \node[anchor=west, align=left, font=\rmfamily\fontsize{7.2}{8.3}\selectfont, text=black!65] at (11.46,1.62)
      {Device~2 runs 5 tiles while Device~1\\[-1pt]waits idle; 3-step wait hits Bubble.};

      % ---- (c) Balanced pipelined MoE decode (SP-ECO) ----
      \node[anchor=west, font=\rmfamily\fontsize{8.4}{9.6}\selectfont\bfseries, text=black!90] at (-0.32,-0.45)
      {(c) Pipelined decode (\sysname{}): balanced tiles};

      \node[anchor=east, font=\rmfamily\fontsize{7.8}{8.9}\selectfont, text=black!78] at (1.84,-1.18) {Device 1 comm};
      \draw[lane] (1.94,-1.43) rectangle (8.00,-0.93);
      \fill[bar, fill=otteal!30] (2.01,-1.38) rectangle (4.36,-0.98);
      \node[font=\rmfamily\fontsize{7.4}{8.5}\selectfont, text=black!90] at (3.185,-1.18) {dispatch 1 + plan};
      \fill[bar, fill=otteal!30] (4.44,-1.38) rectangle (6.16,-0.98);
      \node[font=\rmfamily\fontsize{7.4}{8.5}\selectfont, text=black!90] at (5.30,-1.18) {dispatch 2};

      \node[anchor=east, font=\rmfamily\fontsize{7.8}{8.9}\selectfont, text=black!78] at (1.84,-1.90) {Device 1 compute};
      \draw[lane] (1.94,-2.15) rectangle (8.00,-1.65);
      \fill[bar, fill=otblue!32] (2.01,-2.10) rectangle (3.34,-1.70);
      \node[font=\rmfamily\fontsize{7.4}{8.5}\selectfont, text=black!90] at (2.675,-1.90) {shared};
      \node[font=\rmfamily\fontsize{7.2}{8.3}\selectfont\itshape, text=black!56] at (3.59,-1.90) {wait};
      \fill[tile] (3.84,-2.10) rectangle (4.43,-1.70);
      \fill[tile] (4.48,-2.10) rectangle (5.07,-1.70);
      \node[fill=otblue!32, fill opacity=0.84, text opacity=1, inner xsep=1.2pt, inner ysep=0.5pt, rounded corners=0.4pt, font=\rmfamily\fontsize{7.1}{8.1}\selectfont, text=black!92] at (4.455,-1.90) {GEMM 1};
      \fill[tile] (5.17,-2.10) rectangle (5.76,-1.70);
      \fill[tile] (5.81,-2.10) rectangle (6.40,-1.70);
      \node[fill=otblue!32, fill opacity=0.84, text opacity=1, inner xsep=1.2pt, inner ysep=0.5pt, rounded corners=0.4pt, font=\rmfamily\fontsize{7.1}{8.1}\selectfont, text=black!92] at (5.785,-1.90) {GEMM 2};
      \fill[bar, fill=otpurple!22] (6.50,-2.10) rectangle (7.93,-1.70);
      \node[font=\rmfamily\fontsize{7.4}{8.5}\selectfont, text=black!90] at (7.215,-1.90) {combine};

      \node[anchor=east, font=\rmfamily\fontsize{7.8}{8.9}\selectfont, text=black!78] at (1.84,-2.76) {Device 2 comm};
      \draw[lane] (1.94,-3.01) rectangle (8.00,-2.51);
      \fill[bar, fill=otteal!30] (2.01,-2.96) rectangle (4.36,-2.56);
      \node[font=\rmfamily\fontsize{7.4}{8.5}\selectfont, text=black!90] at (3.185,-2.76) {dispatch 1 + plan};
      \fill[bar, fill=otteal!30] (4.44,-2.96) rectangle (6.16,-2.56);
      \node[font=\rmfamily\fontsize{7.4}{8.5}\selectfont, text=black!90] at (5.30,-2.76) {dispatch 2};

      \node[anchor=east, font=\rmfamily\fontsize{7.8}{8.9}\selectfont, text=black!78] at (1.84,-4.08) {Device 2 compute};
      \draw[lane] (1.94,-4.33) rectangle (8.00,-3.83);
      \fill[bar, fill=otblue!32] (2.01,-4.28) rectangle (3.34,-3.88);
      \node[font=\rmfamily\fontsize{7.4}{8.5}\selectfont, text=black!90] at (2.675,-4.08) {shared};
      \node[font=\rmfamily\fontsize{7.2}{8.3}\selectfont\itshape, text=black!56] at (3.59,-4.08) {wait};
      \fill[tile] (3.84,-4.28) rectangle (4.43,-3.88);
      \fill[tile] (4.48,-4.28) rectangle (5.07,-3.88);
      \node[fill=otblue!32, fill opacity=0.84, text opacity=1, inner xsep=1.2pt, inner ysep=0.5pt, rounded corners=0.4pt, font=\rmfamily\fontsize{7.1}{8.1}\selectfont, text=black!92] at (4.455,-4.08) {GEMM 1};
      \fill[tile] (5.17,-4.28) rectangle (5.76,-3.88);
      \fill[tile] (5.81,-4.28) rectangle (6.40,-3.88);
      \node[fill=otblue!32, fill opacity=0.84, text opacity=1, inner xsep=1.2pt, inner ysep=0.5pt, rounded corners=0.4pt, font=\rmfamily\fontsize{7.1}{8.1}\selectfont, text=black!92] at (5.785,-4.08) {GEMM 2};
      \fill[bar, fill=otpurple!22] (6.50,-4.28) rectangle (7.93,-3.88);
      \node[font=\rmfamily\fontsize{7.4}{8.5}\selectfont, text=black!90] at (7.215,-4.08) {combine};

      \draw[rounded corners=0.9pt, densely dashed, draw=otblue!60!black, fill=otblue!6, line width=0.44pt]
      (8.12,-4.33) rectangle (10.90,-0.93);
      \node[font=\rmfamily\fontsize{7.4}{8.5}\selectfont, text=otblue!70!black] at (9.51,-2.63) {saved};

      \draw[draw=black!45, line width=0.42pt] (3.84,-4.58) -- (3.84,-4.39);
      \draw[draw=black!45, line width=0.42pt] (6.40,-4.58) -- (6.40,-4.39);
      \draw[draw=otblue!85!black, line width=0.52pt, <->] (3.87,-4.48) -- (6.37,-4.48);
      \node[anchor=north, font=\rmfamily\fontsize{7.2}{8.3}\selectfont, text=black!86] at (5.12,-4.56)
      {\textbf{GEMM 1} (2 1-copy tiles) + \textbf{GEMM 2} (2 multi-copy tiles)};

      % Right summary card for (c)
      \draw[card] (11.22,-4.33) rectangle (16.42,-0.93);
      \node[anchor=west, font=\rmfamily\fontsize{7.8}{8.9}\selectfont\bfseries, text=black!88] at (11.46,-1.48) {\sysname{} Persistent Loop};
      \node[anchor=west, align=left, font=\rmfamily\fontsize{7.2}{8.3}\selectfont, text=black!80] at (11.46,-2.60)
      {GEMM~1 hides online planning\\[-1pt]on comm EUs; GEMM~2 balances\\[-1pt]multi-copy tiles ($2{+}2$ tiles/device).};

      % ---- Topmost Z-layer: causal handoff arrows ----
      \draw[tarr] (6.09,7.68) -- (6.24,7.36);
      \draw[tarr] (6.09,6.16) -- (6.24,5.84);

      \draw[tarr] (4.06,3.62) -- (4.24,3.30);
      \draw[tarr] (4.70,3.62) -- (4.88,3.30);
      \draw[tarr] (5.34,3.62) -- (5.52,3.30);

      \draw[tarr] (4.04,2.04) -- (4.34,1.34);
      \draw[tarr] (4.68,2.04) -- (4.98,1.34);
      \draw[tarr] (5.32,2.04) -- (5.62,1.34);
      \draw[tarr] (5.96,2.04) -- (6.26,1.34);
      \draw[tarr] (6.60,2.04) -- (6.90,1.34);
      \node[anchor=west, font=\rmfamily\fontsize{7.0}{8.0}\selectfont, text=black!78] at (6.90,1.72) {token activations};

      \draw[tarr] (3.69,-1.38) -- (3.87,-1.70);
      \draw[tarr] (4.28,-1.38) -- (4.51,-1.70);
      \draw[tarr] (5.02,-1.38) -- (5.20,-1.70);
      \draw[tarr] (5.66,-1.38) -- (5.84,-1.70);

      \draw[tarr] (3.46,-2.96) -- (3.87,-3.88);
      \draw[tarr] (4.10,-2.96) -- (4.51,-3.88);
      \draw[tarr] (4.79,-2.96) -- (5.20,-3.88);
      \draw[tarr] (5.43,-2.96) -- (5.84,-3.88);
      \node[anchor=west, font=\rmfamily\fontsize{7.0}{8.0}\selectfont, text=black!78] at (5.83,-3.42) {token activations};
  \end{tikzpicture}}
  \caption{\textbf{MoE decode pipelines across two devices.} (a)~Unpipelined decode overlaps the local shared expert with dispatch, but runs routed dispatch, GEMMs, and combine serially behind stage barriers. (b)~MegaMoE and SP-MoE pipeline dispatch and GEMMs tile by tile, where GEMM time is $\text{Load}/\text{BW}$ and stalls form $\text{Bubble}$ (\cref{eq:intro-latency}), leaving Device~1 idle under uneven tiles. (c)~Inside one persistent SP-MoE kernel, \eco{} pulls and runs 1-copy tiles (dispatch~1, GEMM~1) before planned multi-copy tiles (dispatch~2, GEMM~2, $2{+}2$ tiles/device) to hide online planning.}
  \label{fig:moe-decode}
\end{figure}

Mixture-of-Experts (MoE) models now dominate large-scale language model serving~\cite{gshard,switch,deepseekai2024deepseekv3}, including 384-expert DeepSeek-V4.1-Flash~\cite{dsv41flash} and 256-expert GLM-5.3~\cite{glm5}, because activating only a few experts per token scales model capacity without proportional compute. Interactive decoding limits each parallel accelerator (\emph{device}) to $T\in[1,128]$ active tokens to meet a 10--20\,ms time per output token (TPOT) target. Production deployments keep key-value (KV) attention state in local high-bandwidth memory (HBM) and distribute routed experts across devices with \emph{expert parallelism} (EP)~\cite{gshard,switch}. Each MoE layer selects $k$ experts per token and runs three stages: dispatching tokens to target devices, executing grouped expert matrix multiplications (GEMMs) alongside a local shared expert, and combining weighted outputs back at the source devices.

Unpipelined engines run routed dispatch, grouped GEMMs, and combine back-to-back behind stage barriers (\cref{fig:moe-decode}a), even if the local shared expert starts at $t{=}0$. Pipelined kernels such as DeepGEMM MegaMoE~\cite{deepgemm,dsv4} and SP-MoE~\cite{gcmoe} also overlap routed token dispatch with routed expert GEMMs (\cref{fig:moe-decode}b), starting each routed expert as soon as its first token tile arrives. Because output combine waits for every peer, MoE layer latency is set by the slowest device:
\begin{equation}
  \label{eq:intro-latency}
  \text{Latency} = \max_{\text{device}}\!\biggl(\text{Bubble} + \frac{\text{Load}}{\text{BW}}\biggr).
\end{equation}
Here $\text{Bubble}$ captures exposed critical-path stalls from dispatch, planning, or combine, while $\text{Load}/\text{BW}$ expresses GEMM time as HBM bytes streamed ($\text{Load}$) divided by achieved HBM bandwidth ($\text{BW}$). Modeling GEMM time by memory traffic rather than FLOPs differs from compute-bound prefill, but Subsection~\ref{sec:bg-moe} shows that small decode batches ($T{\le}128$) keep expert GEMMs strictly HBM-bandwidth-bound. In practice, \cref{eq:intro-latency} separates kernel optimization into three concrete goals: removing $\text{Bubble}$, lowering peak $\text{Load}$, and keeping $\text{BW}$ near the hardware ceiling.

\begin{figure}[!htb]
  \centering
  \resizebox{0.98\textwidth}{!}{%
    \begin{tikzpicture}[font=\rmfamily\fontsize{7.8}{9.0}\selectfont, x=1cm, y=0.88cm,
        >={Stealth[length=1.45mm, width=1.12mm]},
        lane/.style={rounded corners=1.0pt, draw=black!34, line width=0.44pt, fill=white},
        tileblue/.style={rounded corners=0.6pt, fill=otblue!32, draw=black!44, line width=0.44pt},
        tileorange/.style={rounded corners=0.6pt, fill=otorange!38, draw=black!44, line width=0.44pt}]
      \path (-0.14,-0.62) (15.80,2.50);

      % ---- Left: (a) EPLB: static even token split across replicas ----
      \node[anchor=west, font=\rmfamily\fontsize{8.2}{9.4}\selectfont\bfseries, text=black!90] at (-0.14,2.14)
      {(a) EPLB: Static even split (2 $e_1$ copies, peak = 3 tiles)};

      \node[anchor=east, font=\rmfamily\fontsize{7.8}{8.9}\selectfont, text=black!78] at (1.04,1.46) {Device 1};
      \draw[lane] (1.14,1.20) rectangle (7.48,1.72);
      \filldraw[tileblue] (1.20,1.25) rectangle (3.22,1.67);
      \node[font=\rmfamily\fontsize{7.4}{8.5}\selectfont, text=black!90] at (2.21,1.46) {1-copy (64)};
      \begin{scope}
        \clip[rounded corners=0.6pt] (3.30,1.25) rectangle (5.32,1.67);
        \fill[otorange!38] (3.30,1.25) rectangle (4.31,1.67);
        \fill[black!11]     (4.31,1.25) rectangle (5.32,1.67);
      \end{scope}
      \draw[rounded corners=0.6pt, draw=black!44, line width=0.44pt] (3.30,1.25) rectangle (5.32,1.67);
      \draw[densely dashed, draw=black!44, line width=0.38pt] (4.31,1.25) -- (4.31,1.67);
      \node[font=\rmfamily\fontsize{7.4}{8.5}\selectfont, text=black!90] at (3.805,1.46) {$e_1$ (32)};
      \node[font=\rmfamily\fontsize{7.2}{8.3}\selectfont\itshape, text=black!55] at (4.815,1.46) {pad};
      \node[font=\rmfamily\fontsize{7.4}{8.5}\selectfont\itshape, text=black!50] at (6.40,1.46) {idle};

      \node[anchor=east, font=\rmfamily\fontsize{7.8}{8.9}\selectfont, text=black!78] at (1.04,0.74) {Device 2};
      \draw[lane] (1.14,0.48) rectangle (7.48,1.00);
      \filldraw[tileblue] (1.20,0.53) rectangle (3.22,0.95);
      \node[font=\rmfamily\fontsize{7.4}{8.5}\selectfont, text=black!90] at (2.21,0.74) {1-copy (64)};
      \filldraw[tileblue] (3.30,0.53) rectangle (5.32,0.95);
      \node[font=\rmfamily\fontsize{7.4}{8.5}\selectfont, text=black!90] at (4.31,0.74) {1-copy (64)};
      \begin{scope}
        \clip[rounded corners=0.6pt] (5.40,0.53) rectangle (7.42,0.95);
        \fill[otorange!38] (5.40,0.53) rectangle (6.41,0.95);
        \fill[black!11]     (6.41,0.53) rectangle (7.42,0.95);
      \end{scope}
      \draw[rounded corners=0.6pt, draw=black!44, line width=0.44pt] (5.40,0.53) rectangle (7.42,0.95);
      \draw[densely dashed, draw=black!44, line width=0.38pt] (6.41,0.53) -- (6.41,0.95);
      \node[font=\rmfamily\fontsize{7.4}{8.5}\selectfont, text=black!90] at (5.905,0.74) {$e_1$ (32)};
      \node[font=\rmfamily\fontsize{7.2}{8.3}\selectfont\itshape, text=black!55] at (6.915,0.74) {pad};

      \node[anchor=west, font=\rmfamily\fontsize{7.2}{8.3}\selectfont, text=black!66] at (1.14,0.06)
      {5 tiles total (2 padded partial tiles, 2 weight reads of $e_1$)};

      % Vertical dashed divider
      \draw[densely dashed, draw=black!28, line width=0.48pt] (7.86,0.02) -- (7.86,2.28);

      % ---- Right: (b) ECO: online whole-tile packing ----
      \node[anchor=west, font=\rmfamily\fontsize{8.2}{9.4}\selectfont\bfseries, text=black!90] at (8.06,2.14)
      {(b) \econame{}: Whole-tile packing (1 $e_1$ copy, peak = 2 tiles)};

      \node[anchor=east, font=\rmfamily\fontsize{7.8}{8.9}\selectfont, text=black!78] at (9.22,1.46) {Device 1};
      \draw[lane] (9.32,1.20) rectangle (13.56,1.72);
      \filldraw[tileblue]   (9.38,1.25) rectangle (11.40,1.67);
      \node[font=\rmfamily\fontsize{7.4}{8.5}\selectfont, text=black!90] at (10.39,1.46) {1-copy (64)};
      \filldraw[tileorange] (11.48,1.25) rectangle (13.50,1.67);
      \node[font=\rmfamily\fontsize{7.4}{8.5}\selectfont, text=black!90] at (12.49,1.46) {$e_1$ (64)};

      \node[anchor=east, font=\rmfamily\fontsize{7.8}{8.9}\selectfont, text=black!78] at (9.22,0.74) {Device 2};
      \draw[lane] (9.32,0.48) rectangle (13.56,1.00);
      \filldraw[tileblue] (9.38,0.53) rectangle (11.40,0.95);
      \node[font=\rmfamily\fontsize{7.4}{8.5}\selectfont, text=black!90] at (10.39,0.74) {1-copy (64)};
      \filldraw[tileblue] (11.48,0.53) rectangle (13.50,0.95);
      \node[font=\rmfamily\fontsize{7.4}{8.5}\selectfont, text=black!90] at (12.49,0.74) {1-copy (64)};

      \draw[rounded corners=0.9pt, densely dashed, draw=otblue!60!black, fill=otblue!6, line width=0.44pt]
      (13.66,0.48) rectangle (15.66,1.72);
      \node[font=\rmfamily\fontsize{7.4}{8.5}\selectfont, text=otblue!70!black] at (14.66,1.10) {saved};

      \draw[draw=black!48, line width=0.42pt] (9.38,0.14) -- (9.38,0.34);
      \draw[draw=black!48, line width=0.42pt] (11.40,0.14) -- (11.40,0.34);
      \draw[draw=black!55, line width=0.45pt, <->] (9.41,0.24) -- (11.37,0.24);
      \node[anchor=north, font=\rmfamily\fontsize{7.2}{8.3}\selectfont, text=black!75] at (10.39,0.12)
      {1 GEMM tile (tile size = 64 tokens)};
      \node[anchor=east, font=\rmfamily\fontsize{7.4}{8.5}\selectfont\itshape, text=black!68] at (15.66,0.14) {time $\rightarrow$};
  \end{tikzpicture}}
  \caption{\textbf{GEMM tiles across two devices (tile size = 64).} Device~1 has one 1-copy-expert tile and Device~2 has two, while multi-copy expert $e_1$ ($64$ tokens) has a copy on each device. (a)~EPLB splits $e_1$ evenly ($32{+}32$), activating both copies, padding two half-tiles, and pushing Device~2 to $3$ tiles ($5$ total). (b)~\eco{} packs $e_1$ as one full tile onto lighter Device~1, leaving Device~2's copy idle ($0\,\mathrm{MB}$ read) and finishing in $2$ tiles ($4$ total).}
  \label{fig:timeline}
\end{figure}
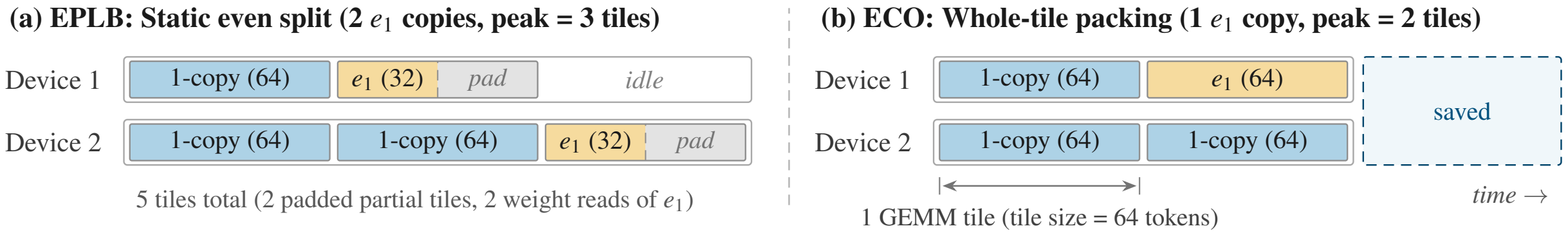

\paragraph{Why existing optimizations backfire.}
Targeting $\text{Bubble}$ or peak $\text{Load}$ in isolation often hurts another term in \cref{eq:intro-latency}. DeepEP~\cite{deepep} splits a decode batch into two micro-batches to hide unpipelined dispatch, which runs memory-bound expert GEMMs twice per layer and reloads active weights from HBM twice. MegaMoE~\cite{deepgemm,dsv4} runs communication and GEMM threads on the same execution units (EUs), where contention for registers and shared memory (SMEM) throttles HBM reads and slows tile handoffs. Static load balancers such as EPLB~\cite{deepseekai2024deepseekv3} duplicate hot experts (\emph{multi-copy} experts, leaving the rest as \emph{1-copy} experts) and split tokens evenly across copies. Because every active copy reads its full weight matrix and split batches pad out to fixed-size hardware tiles, total HBM traffic often grows faster than the busiest device's load drops (\cref{fig:timeline}).

\paragraph{Our approach: online tile planning inside one kernel.}
SP-MoE~\cite{gcmoe} recovers HBM bandwidth by using spatial EU partitioning to dedicate a small set of EUs to communication, separate from compute EUs. Two bottlenecks still keep SP-MoE well above physical latency bounds: three-step cross-device dispatch stalls and uneven per-device tile $\text{Load}$ (or extra weight reads when paired with EPLB).

Inside a $\sim\!100\,\mu$s static execution-graph layer, a serving engine cannot migrate weights across devices, synchronize with the CPU, or launch a standalone planning kernel on the critical path, as Subsections~\ref{sec:bg-hard} and~\ref{sec:bg-related-limits} show. We propose \eco{}, integrated into SP-MoE as a drop-in single-kernel MoE operator (SP-MoE + \eco{}, denoted \sys{} throughout) that refreshes hot expert copies in the background and replaces EPLB's static even split with an in-kernel whole-tile planner on SP-MoE's communication EUs (\cref{fig:timeline}b, \cref{fig:moe-decode}c). Communication EUs broadcast compact routes first and pull assigned activations into a bounded ring buffer. Because the shared expert and 1-copy experts sit at fixed locations, compute EUs execute them immediately (shared GEMM and GEMM~1) while communication EUs compute the multi-copy plan in parallel, then continue straight into balanced multi-copy tiles (GEMM~2) in the same persistent loop while leaving unused copies idle.

\begin{figure}[!htb]
  \centering
  \begin{tikzpicture}[font=\rmfamily\fontsize{7.45}{8.6}\selectfont, x=1cm, y=1cm,
      >={Stealth[length=1.20mm, width=0.92mm]},
      panel/.style={rounded corners=2.0pt, draw=black!30, line width=0.5pt, fill=black!1.5},
      hw/.style={draw=black!72, line width=0.58pt},
      flowdash/.style={dash pattern=on 1.30pt off 0.80pt},
    pstep/.style={rounded corners=0.6pt, draw=black!44, line width=0.40pt}]

    % Clean, fresh architectural palette for hardware IC blocks (sharp corners + double die frame)
    \definecolor{hwblue}{RGB}{180,204,228}
    \definecolor{hwbluedark}{RGB}{44,82,128}
    \definecolor{hwteal}{RGB}{182,218,210}
    \definecolor{hwtealdark}{RGB}{36,100,86}
    \definecolor{hwamber}{RGB}{236,214,174}
    \definecolor{hwamberdark}{RGB}{138,94,28}
    \definecolor{hwplum}{RGB}{214,198,224}
    \definecolor{hwplumdark}{RGB}{102,68,124}

    % ==== Panel (a): MegaMoE: Intra-EU Pipeline ====
    \draw[panel] (5.55,0.00) rectangle (10.91,5.40);
    \node[anchor=west, font=\rmfamily\fontsize{8.45}{9.7}\selectfont\bfseries, text=black!92] at (5.69,5.08) {(a) MegaMoE: Intra-EU Pipeline};

    % Top EU Array
    \filldraw[hw, fill=black!22, draw=black!78, line width=0.72pt] (5.71,4.30) rectangle (6.63,4.76);
    \node[font=\rmfamily\fontsize{7.25}{8.3}\selectfont\bfseries, text=black!94] at (6.17,4.53) {EU 0};

    \filldraw[hw, fill=black!11] (6.73,4.30) rectangle (7.65,4.76);
    \node[font=\rmfamily\fontsize{7.25}{8.3}\selectfont\bfseries, text=black!86] at (7.19,4.53) {EU 1};

    \filldraw[hw, fill=black!11] (7.75,4.30) rectangle (8.67,4.76);
    \node[font=\rmfamily\fontsize{7.25}{8.3}\selectfont\bfseries, text=black!86] at (8.21,4.53) {EU 2};

    \node[font=\rmfamily\fontsize{7.45}{8.6}\selectfont\bfseries, text=black!70] at (9.11,4.53) {$\cdots$};

    \filldraw[hw, fill=black!11] (9.55,4.30) rectangle (10.75,4.76);
    \node[font=\rmfamily\fontsize{7.0}{8.1}\selectfont\bfseries, text=black!86] at (10.15,4.53) {EU $N{-}1$};

    % Gray callout cone from EU 0 into Intra-EU Pipeline frame
    \fill[black!9] (5.71,4.30) -- (6.63,4.30) -- (10.75,3.92) -- (5.71,3.92) -- cycle;
    \draw[flowdash, draw=black!62, line width=0.52pt] (5.71,4.30) -- (5.71,3.92);
    \draw[flowdash, draw=black!62, line width=0.52pt] (6.63,4.30) -- (10.75,3.92);

    % Intra-EU Pipeline Frame (single EU containing both thread groups)
    \filldraw[flowdash, draw=black!68, fill=white, line width=0.60pt] (5.71,1.24) rectangle (10.75,3.92);

    % Left-aligned Comm thread group header + 2 widened stage boxes + ellipsis
    \node[anchor=west, font=\rmfamily\fontsize{5.55}{6.4}\selectfont\bfseries, text=otteal!82!black] (commw) at (5.78,3.58) {Comm thread group};
    \node[anchor=west, font=\rmfamily\fontsize{7.05}{8.0}\selectfont, text=black!78] at (5.80,3.30) {Vector + DMA};
    \filldraw[pstep, fill=otteal!30] (7.84,3.12) rectangle (9.08,3.78);
    \node[align=center, font=\rmfamily\fontsize{7.15}{8.0}\selectfont, text=black!90] at (8.46,3.45) {tile 1\\[-0.6pt]activations};
    \filldraw[pstep, fill=otteal!30] (9.16,3.12) rectangle (10.40,3.78);
    \node[align=center, font=\rmfamily\fontsize{7.15}{8.0}\selectfont, text=black!90] at (9.78,3.45) {tile 2\\[-0.6pt]activations};
    \node[font=\rmfamily\fontsize{7.2}{8.2}\selectfont, text=black!65] at (10.58,3.45) {$\cdots$};

    % Shared Regs/SMEM contention pill (two-line layout for breathing room)
    \filldraw[rounded corners=1.4pt, fill=hwplum, draw=hwplumdark, line width=0.50pt] (5.82,2.27) rectangle (7.72,2.89);
    \node[align=center, font=\rmfamily\fontsize{6.85}{7.5}\selectfont\bfseries, text=black!94] at (6.77,2.58) {shared\\[-0.6pt]Regs\,/\,SMEM};
    \draw[->, draw=hwplumdark, line width=0.58pt] (6.77,2.89) -- (6.77,3.15);
    \draw[->, draw=hwplumdark, line width=0.58pt] (6.77,2.27) -- (6.77,2.01);
    \node[font=\rmfamily\fontsize{7.2}{8.2}\selectfont\itshape, text=black!65] at (8.46,2.58) {time $\rightarrow$};

    % Left-aligned Compute thread group header + 2 widened stage boxes + ellipsis
    \node[anchor=west, font=\rmfamily\fontsize{5.55}{6.4}\selectfont\bfseries, text=otblue!85!black] (compw) at (5.78,1.84) {Compute thread group};
    \node[anchor=west, font=\rmfamily\fontsize{7.05}{8.0}\selectfont, text=black!78] at (5.80,1.56) {Matrix + DMA};
    \filldraw[pstep, fill=otblue!32] (7.84,1.38) rectangle (9.08,2.04);
    \node[font=\rmfamily\fontsize{7.35}{8.4}\selectfont, text=black!90] at (8.46,1.71) {shared};
    \filldraw[pstep, fill=otblue!32] (9.16,1.38) rectangle (10.40,2.04);
    \node[align=center, font=\rmfamily\fontsize{7.15}{8.0}\selectfont, text=black!90] at (9.78,1.71) {routed\\[-0.6pt]expert 1};
    \node[font=\rmfamily\fontsize{7.2}{8.2}\selectfont, text=black!65] at (10.58,1.71) {$\cdots$};
    \draw[-{Stealth[length=1.50mm, width=1.18mm]}, draw=black!42, line width=0.72pt] (8.72,3.12) -- (9.32,2.04);
    \draw[-{Stealth[length=1.50mm, width=1.18mm]}, draw=black!42, line width=0.72pt] (9.96,3.12) -- (10.52,2.04);

    % Two Achieved HBM Bandwidth Bars (EP8: 82.7% BW_max; EP32: 44.7% BW_max)
    \fill[black!5] (5.71,0.66) rectangle (10.75,1.06);
    \fill[hwamber] (5.71,0.66) rectangle (9.88,1.06);
    \draw[draw=hwamberdark, line width=0.54pt] (5.71,0.66) rectangle (10.75,1.06);
    \node[anchor=west, font=\rmfamily\fontsize{7.15}{8.1}\selectfont\bfseries, text=black!94] at (5.81,0.86) {Achieved HBM BW at EP8};
    \node[anchor=east, font=\rmfamily\fontsize{7.25}{8.2}\selectfont\bfseries, text=hwamberdark] at (10.65,0.86) {$82.7\%\,\text{BW}_{\max}$};

    \fill[black!5] (5.71,0.14) rectangle (10.75,0.54);
    \fill[hwamber] (5.71,0.14) rectangle (7.96,0.54);
    \draw[draw=hwamberdark, line width=0.54pt] (5.71,0.14) rectangle (10.75,0.54);
    \node[anchor=west, font=\rmfamily\fontsize{7.15}{8.1}\selectfont\bfseries, text=black!94] at (5.81,0.34) {Achieved HBM BW at EP32};
    \node[anchor=east, font=\rmfamily\fontsize{7.25}{8.2}\selectfont\bfseries, text=hwamberdark] at (10.65,0.34) {$44.7\%\,\text{BW}_{\max}$};

    % ==== Panel (b): SP-MoE: Inter-EU Pipeline ====
    \draw[panel] (11.10,0.00) rectangle (16.46,5.40);
    \node[anchor=west, font=\rmfamily\fontsize{8.45}{9.7}\selectfont\bfseries, text=black!92] at (11.24,5.08) {(b) SP-MoE: Inter-EU Pipeline};

    % Top Comm EUs Hardware Row
    \filldraw[fill=hwteal, draw=hwtealdark, line width=0.60pt] (11.26,4.30) rectangle (12.08,4.76);
    \node[font=\rmfamily\fontsize{7.2}{8.2}\selectfont\bfseries, text=black!94] at (11.67,4.53) {EU 0};

    \filldraw[fill=hwteal, draw=hwtealdark, line width=0.58pt] (12.16,4.30) rectangle (12.98,4.76);
    \node[font=\rmfamily\fontsize{7.2}{8.2}\selectfont\bfseries, text=black!94] at (12.57,4.53) {EU 1};

    \node[font=\rmfamily\fontsize{7.45}{8.6}\selectfont\bfseries, text=black!70] at (13.19,4.53) {$\cdots$};

    \filldraw[fill=hwteal, draw=hwtealdark, line width=0.58pt] (13.40,4.30) rectangle (14.48,4.76);
    \node[font=\rmfamily\fontsize{7.1}{8.1}\selectfont\bfseries, text=black!94] at (13.94,4.53) {EU $C{-}1$};

    \node[font=\rmfamily\fontsize{6.8}{7.8}\selectfont\bfseries, text=hwtealdark, align=center] at (15.44,4.53) {$\sim\!5\text{--}10\%$\\[-0.8pt]Comm EUs};

    % Callout cones
    \fill[hwteal!22] (11.26,4.30) -- (14.48,4.30) -- (16.30,3.88) -- (11.26,3.88) -- cycle;
    \draw[flowdash, draw=hwtealdark, line width=0.52pt] (11.26,4.30) -- (11.26,3.88);
    \draw[flowdash, draw=hwtealdark, line width=0.52pt] (14.48,4.30) -- (16.30,3.88);

    \fill[hwblue!22] (11.26,1.70) -- (14.52,1.70) -- (16.30,1.92) -- (11.26,1.92) -- cycle;
    \draw[flowdash, draw=hwbluedark, line width=0.52pt] (11.26,1.70) -- (11.26,1.92);
    \draw[flowdash, draw=hwbluedark, line width=0.52pt] (14.52,1.70) -- (16.30,1.92);

    % Separate Top Rectangle: Dedicated Comm EUs lane
    \filldraw[flowdash, draw=black!68, fill=white, line width=0.60pt] (11.26,3.08) rectangle (16.30,3.88);
    \node[anchor=west, font=\rmfamily\fontsize{7.35}{8.3}\selectfont\bfseries, text=otteal!82!black, align=left] at (11.36,3.48) {Comm\\[-0.6pt]EUs};
    \filldraw[pstep, fill=otteal!30] (12.56,3.16) rectangle (14.10,3.80);
    \node[align=center, font=\rmfamily\fontsize{7.2}{8.1}\selectfont, text=black!92] at (13.33,3.48) {tile 1\\[-0.6pt]activations};
    \filldraw[pstep, fill=otteal!30] (14.22,3.16) rectangle (15.76,3.80);
    \node[align=center, font=\rmfamily\fontsize{7.2}{8.1}\selectfont, text=black!92] at (14.99,3.48) {tile 2\\[-0.6pt]activations};
    \node[font=\rmfamily\fontsize{7.2}{8.2}\selectfont, text=black!65] at (16.04,3.48) {$\cdots$};

    % Separate Bottom Rectangle: Dedicated Compute EUs lane
    \filldraw[flowdash, draw=black!68, fill=white, line width=0.60pt] (11.26,1.92) rectangle (16.30,2.72);
    \node[anchor=west, font=\rmfamily\fontsize{7.35}{8.3}\selectfont\bfseries, text=otblue!85!black, align=left] at (11.36,2.32) {Compute\\[-0.6pt]EUs};
    \filldraw[pstep, fill=otblue!32] (12.56,2.00) rectangle (14.10,2.64);
    \node[font=\rmfamily\fontsize{7.35}{8.4}\selectfont, text=black!90] at (13.33,2.32) {shared};
    \filldraw[pstep, fill=otblue!32] (14.22,2.00) rectangle (15.76,2.64);
    \node[align=center, font=\rmfamily\fontsize{7.2}{8.1}\selectfont, text=black!90] at (14.99,2.32) {routed\\[-0.6pt]expert 1};
    \node[font=\rmfamily\fontsize{7.2}{8.2}\selectfont, text=black!65] at (16.04,2.32) {$\cdots$};

    % Causal handoff arrows + time cue
    \draw[-{Stealth[length=1.50mm, width=1.18mm]}, draw=black!42, line width=0.72pt] (13.80,3.16) -- (14.34,2.64);
    \draw[-{Stealth[length=1.50mm, width=1.18mm]}, draw=black!42, line width=0.72pt] (15.34,3.16) -- (15.88,2.64);
    \node[font=\rmfamily\fontsize{7.2}{8.2}\selectfont\itshape, text=black!65] at (13.15,2.90) {time $\rightarrow$};

    % Bottom Compute EUs Hardware Row
    \filldraw[fill=hwblue, draw=hwbluedark, line width=0.60pt] (11.26,1.24) rectangle (12.06,1.70);
    \node[font=\rmfamily\fontsize{7.1}{8.1}\selectfont\bfseries, text=black!94] at (11.66,1.47) {EU $C$};

    \filldraw[fill=hwblue, draw=hwbluedark, line width=0.58pt] (12.14,1.24) rectangle (13.18,1.70);
    \node[font=\rmfamily\fontsize{7.1}{8.1}\selectfont\bfseries, text=black!94] at (12.66,1.47) {EU $C{+}1$};

    \node[font=\rmfamily\fontsize{7.45}{8.6}\selectfont\bfseries, text=black!70] at (13.37,1.47) {$\cdots$};

    \filldraw[fill=hwblue, draw=hwbluedark, line width=0.58pt] (13.56,1.24) rectangle (14.52,1.70);
    \node[font=\rmfamily\fontsize{6.85}{7.8}\selectfont\bfseries, text=black!94] at (14.04,1.47) {EU $N{-}1$};

    \node[font=\rmfamily\fontsize{6.65}{7.6}\selectfont\bfseries, text=hwbluedark, align=center] at (15.47,1.47) {$\sim\!90\text{--}95\%$\\[-0.8pt]Compute EUs};

    % Two Achieved HBM Bandwidth Bars (EP8: 90.8% BW_max; EP32: 50.5% BW_max)
    \fill[black!5] (11.26,0.66) rectangle (16.30,1.06);
    \fill[hwamber] (11.26,0.66) rectangle (15.83,1.06);
    \draw[draw=hwamberdark, line width=0.54pt] (11.26,0.66) rectangle (16.30,1.06);
    \node[anchor=west, font=\rmfamily\fontsize{7.15}{8.1}\selectfont\bfseries, text=black!94] at (11.36,0.86) {Achieved HBM BW at EP8};
    \node[anchor=east, font=\rmfamily\fontsize{7.25}{8.2}\selectfont\bfseries, text=hwamberdark] at (16.20,0.86) {$90.8\%\,\text{BW}_{\max}$};

    \fill[black!5] (11.26,0.14) rectangle (16.30,0.54);
    \fill[hwamber] (11.26,0.14) rectangle (13.81,0.54);
    \draw[draw=hwamberdark, line width=0.54pt] (11.26,0.14) rectangle (16.30,0.54);
    \node[anchor=west, font=\rmfamily\fontsize{7.15}{8.1}\selectfont\bfseries, text=black!94] at (11.36,0.34) {Achieved HBM BW at EP32};
    \node[anchor=east, font=\rmfamily\fontsize{7.25}{8.2}\selectfont\bfseries, text=hwamberdark] at (16.20,0.34) {$50.5\%\,\text{BW}_{\max}$};
  \end{tikzpicture}
  \caption{\textbf{Intra-EU vs.\ inter-EU pipelined MoE execution (across $N$ execution units, EUs).} (a)~MegaMoE mixes communication (Vector + DMA) and compute (Matrix + DMA) thread groups inside every EU, throttling effective HBM weight bandwidth to $82.7\%$ of $\text{BW}_{\max}$ at EP8 and $44.7\%$ at EP32. (b)~SP-MoE pipelines across isolated partitions ($C$ comm EUs, $\sim\!5\%$ at EP8 and $\sim\!10\%$ at EP16/EP32, plus $N{-}C$ compute EUs), reaching $90.8\%$ and $50.5\%$ of $\text{BW}_{\max}$ (DeepSeek-V4.1-Flash with shared expert, all-to-all high-speed interconnect, 128 tokens/device, uniform load, matching \cref{fig:bw-roofline}).}
  \label{fig:eu-arch}
\end{figure}
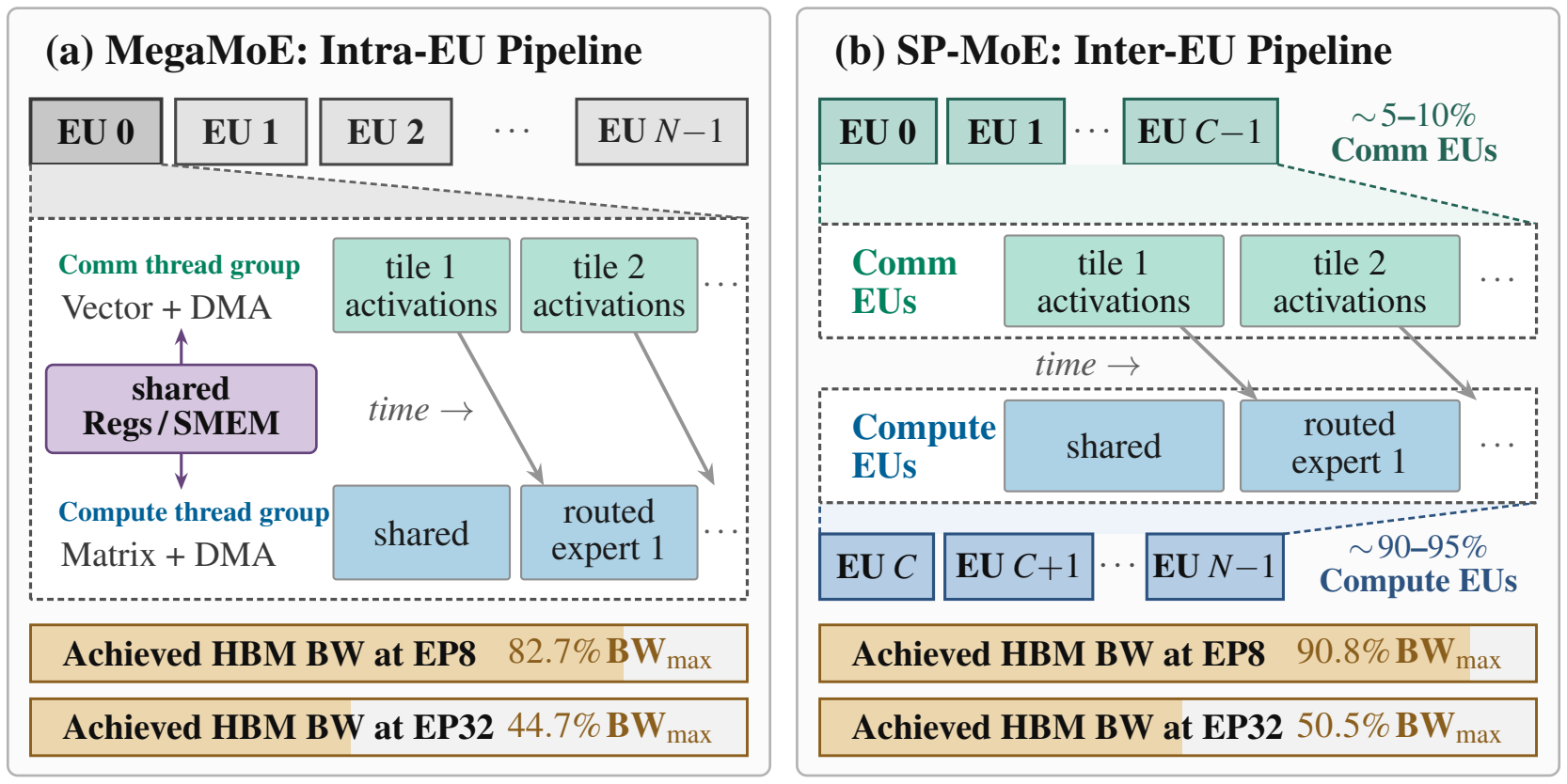

\paragraph{Contributions.}
This paper makes four contributions:
\begin{itemize}\setlength{\itemsep}{1pt}\setlength{\parskip}{0pt}
  \item \textbf{Decode latency model and bottleneck analysis}: Sections~\ref{sec:model} and~\ref{sec:background} decompose MoE decode latency around $\text{Bubble} + \text{Load}/\text{BW}$ and show why shared-EU overlap loses HBM bandwidth while static even token splits inflate weight reads.
  \item \textbf{Two-step push-then-pull dispatch}: Subsection~\ref{sec:gc-roles} introduces an asymmetric dispatch protocol inside one MoE kernel that broadcasts compact routes before pulling assigned activations into a bounded ring buffer.
  \item \textbf{Hidden online whole-tile planning}: Subsections~\ref{sec:gc-host} and~\ref{sec:eco-placement} execute fixed 1-copy experts (GEMM~1) ahead of multi-copy experts (GEMM~2) in one persistent loop, hiding our tile-aware online planner on communication EUs while periodic background placement (\cref{alg:placement}) keeps 1-copy work balanced.
  \item \textbf{Implementation and production evaluation}: Sections~\ref{sec:impl} and~\ref{sec:eval} evaluate \sys{} across 8--32 device layer benchmarks (up to $29.1\%$ lower MoE latency than MegaMoE + EPLB) and live 32-device SGLang~\cite{sglang} full-model serving, cutting end-to-end decode TPOT by $10.8\text{--}11.7\%$ ($516.7\mathrm{k\,tok/s}$) with zero extra memory.
\end{itemize}

%-------------------------------------------------------------------------------
\section{Background and Physical Limits}
\label{sec:model}
%-------------------------------------------------------------------------------

We begin with how MoE decoding runs on modern parallel accelerators and derive the physical latency lower bound used throughout the paper.

\subsection{MoE Decoding and EU Partitioning}
\label{sec:bg-moe}

In a production cluster, expert parallelism (EP) spreads routed experts across $R$ devices connected by a high-speed interconnect~\cite{symm-mem}. Because host kernel launches add tens of microseconds of overhead, production engines capture the entire MoE layer inside a static execution graph~\cite{gcmoe}, ruling out per-step host synchronization or dynamic launch decisions and requiring one self-contained device operator per step. Each layer dispatches tokens, runs GEMMs plus a local shared expert (\cref{tab:models}), and combines outputs. Between layers, attention KV cache streams evict expert weights from the on-chip L2 cache.

\begin{table}[!htb]
  \centering\fontsize{9.2}{11.2}\selectfont
  \setlength{\tabcolsep}{0pt}
  \caption{\textbf{Evaluated open-source MoE models throughout this paper.} Columns list MoE layers, routed experts ($E$), active experts per token ($k$), feed-forward network (FFN) dimensions, and routed 4-bit (FP4) / shared 8-bit (FP8) weights.}
  \label{tab:models}
  \begin{tabular*}{\textwidth}{@{\extracolsep{\fill}}lccccrr@{}}
    \toprule
    Model & Layers & $E$ & $k$ & Hidden / Interm. & Routed (FP4) & Shared (FP8) \\
    \midrule
    DeepSeek-V4.1-Flash~\cite{dsv41flash} & 40 & 384 & 6 & $5120 / 2304$ & $18.80\,\mathrm{MB}$ & $36.50\,\mathrm{MB}$ \\
    GLM-5.3~\cite{glm5}                   & 75 & 256 & 8 & $6144 / 2048$ & $20.05\,\mathrm{MB}$ & $38.04\,\mathrm{MB}$ \\
    \bottomrule
  \end{tabular*}
\end{table}

Two execution properties govern MoE decode latency.
The first is that \emph{expert GEMMs are strictly HBM-bandwidth-bound and execute in fixed-size token tiles}. Matrix units run each active expert in fixed-size token tiles ($M\in[16,128]$ tokens), loading an expert's full weight matrix (\cref{tab:models}) from HBM whether $1$ or $M$ tokens arrive. Because decode batches are small ($T\le 128$ tokens/device), each byte read from HBM performs roughly $3\times$ too little arithmetic to saturate matrix-unit compute, so HBM bandwidth dictates GEMM speed. Once active weights exceed the on-chip L2 cache, repeat tiles must re-read HBM, so lowering compute time requires fewer activated copies and fewer tiles on the busiest device.

The second property is that \emph{sharing EUs between communication and compute throttles HBM bandwidth}. Inside each EU, concurrent thread groups compete for registers, SMEM, and instruction issue slots. Mixing communication and compute thread groups on the same EU (\cref{fig:eu-arch}a) slows HBM reads, whereas assigning them to separate EUs via spatial EU partitioning (\cref{fig:eu-arch}b) avoids that interference. In \cref{fig:bw-roofline}, \emph{Achievable Ceiling} keeps all token activations in local HBM so compute EUs read activations and weights directly from HBM without cross-device token pulls. For $m{\le}16$ tokens per active expert, isolated EUs sustain $91\text{--}94\%$ of $\text{BW}_{\max}$ near this local-HBM ceiling, whereas shared-EU MegaMoE loses up to $\sim\!9\%$ HBM bandwidth to thread group contention.

\subsection{MoE Decode Latency Bounds}
\label{sec:model-rank}
\label{sec:model-gap}

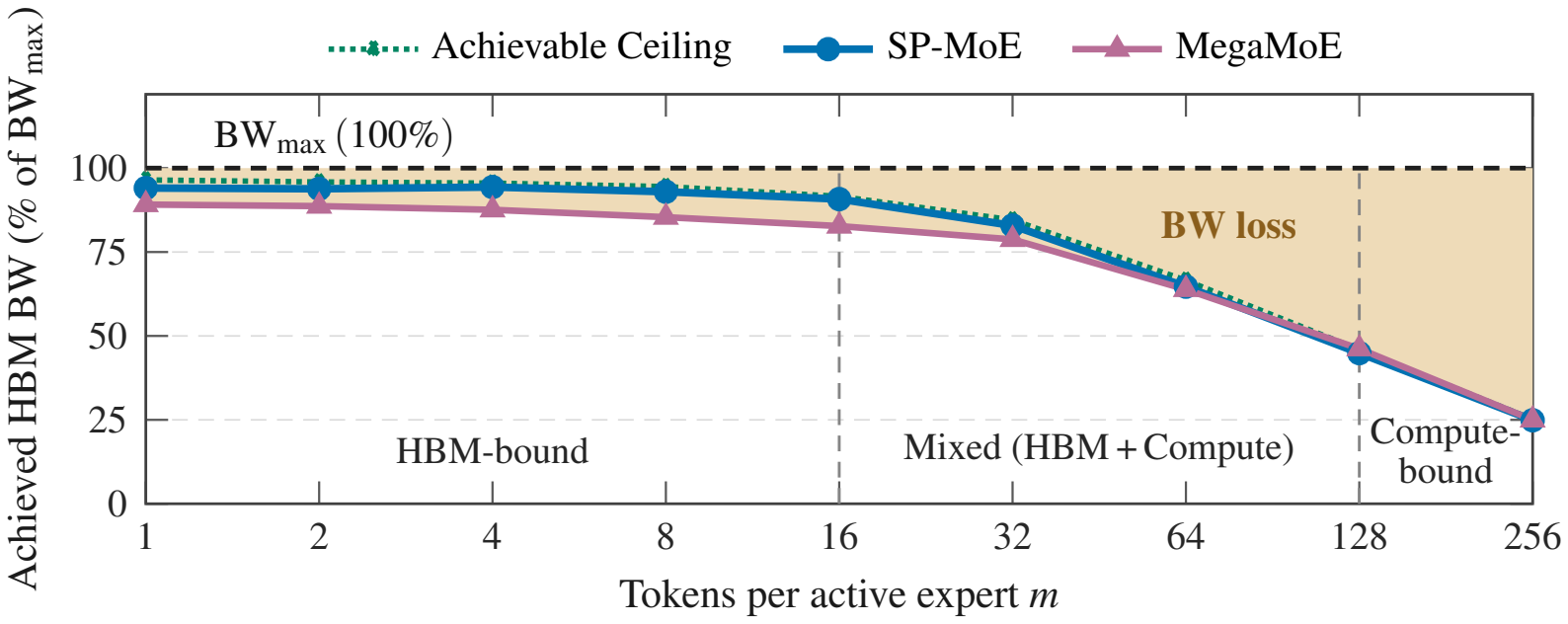
\begin{figure}[!htb]
  \centering
  \begin{tikzpicture}
    \begin{axis}[
        scale only axis,
        clip=false,
        width=0.56\textwidth,
        height=1.08in,
        xmode=log, log basis x=2,
        xmin=1, xmax=256,
        ymin=0, ymax=122,
        xtick={1,2,4,8,16,32,64,128,256},
        xticklabels={1,2,4,8,16,32,64,128,256},
        ytick={0,25,50,75,100},
        axis lines=box,
        axis line style={draw=black!75, line width=0.52pt},
        tick align=inside, tick style={draw=black!65, line width=0.42pt},
        xlabel={Tokens per active expert $m$},
        ylabel={Achieved HBM BW (\% of $\text{BW}_{\max}$)},
        tick label style={font=\rmfamily\fontsize{7.4}{8.5}\selectfont, text=black!85},
        label style={font=\rmfamily\fontsize{7.85}{9.0}\selectfont, text=black!90},
        ylabel style={yshift=-2pt},
        xlabel style={yshift=1pt},
        ymajorgrids=true,
        grid style={densely dashed, line width=0.32pt, draw=black!14},
        legend style={
          at={(0.50,1.04)}, anchor=south, legend columns=3,
          legend cell align={left},
          draw=none, fill=none,
          inner sep=0pt, font=\rmfamily\fontsize{7.45}{8.6}\selectfont,
        /tikz/every even column/.append style={column sep=7pt}}
      ]
      % Solid amber region matching Figure 4's BW loss rectangle
      \fill[hwamber!88]
      (axis cs:1,100) -- (axis cs:256,100) --
      (axis cs:256,24.97) -- (axis cs:128,46.18) -- (axis cs:64,63.85) --
      (axis cs:32,78.76) -- (axis cs:16,82.73) -- (axis cs:8,85.38) --
      (axis cs:4,87.58) -- (axis cs:2,88.68) -- (axis cs:1,89.14) -- cycle;

      % Two clean vertical regime dividers at m = 16 and m = 128
      \draw[densely dashed, draw=black!48, line width=0.54pt] (axis cs:16,0) -- (axis cs:16,100);
      \draw[densely dashed, draw=black!48, line width=0.54pt] (axis cs:128,0) -- (axis cs:128,100);

      % Empirical streaming HBM ceiling
      \addplot[color=black!88, densely dashed, line width=0.90pt, forget plot] coordinates {(1,100) (256,100)};
      \node[anchor=south west, inner ysep=1.2pt, font=\rmfamily\fontsize{7.45}{8.6}\selectfont, text=black!92]
      at (axis cs:1.22,101.2) {$\text{BW}_{\max}\,(100\%)$};

      % Curve 1: No-comm ceiling
      \addplot[color=otteal!85!black, densely dotted, line width=1.05pt, mark=diamond*, mark size=1.40pt]
      coordinates {
        (1,96.48) (2,95.88) (4,95.53) (8,94.50) (16,91.59)
        (32,84.56) (64,66.56) (128,45.91) (256,25.18)
      };

      % Curve 2: SP-MoE
      \addplot[color=otblue, line width=1.45pt, mark=*, mark size=1.60pt]
      coordinates {
        (1,94.06) (2,93.83) (4,94.35) (8,92.95) (16,90.77)
        (32,82.89) (64,64.68) (128,44.88) (256,24.88)
      };

      % Curve 3: MegaMoE
      \addplot[color=otpurple!90!black, line width=1.25pt, mark=triangle*, mark size=1.65pt]
      coordinates {
        (1,89.14) (2,88.68) (4,87.58) (8,85.38) (16,82.73)
        (32,78.76) (64,63.85) (128,46.18) (256,24.97)
      };

      \legend{Achievable Ceiling, SP-MoE, MegaMoE}

      % BW loss label inside the broad amber region
      \node[font=\rmfamily\fontsize{7.45}{8.6}\selectfont\bfseries, text=hwamberdark]
      at (axis cs:76,83.0) {BW loss};

      % Three clean regime labels
      \node[anchor=center, font=\rmfamily\fontsize{7.2}{8.3}\selectfont, text=black!86]
      at (axis cs:4,15.9) {HBM-bound};
      \node[anchor=center, font=\rmfamily\fontsize{7.2}{8.3}\selectfont, text=black!86]
      at (axis cs:45.25,15.9) {Mixed (HBM\,+\,Compute)};
      \node[anchor=center, align=center, font=\rmfamily\fontsize{7.2}{8.3}\selectfont, text=black!86]
      at (axis cs:181.02,15.9) {Compute-\\[-0.8pt]bound};
    \end{axis}
  \end{tikzpicture}
  \caption{\textbf{Achieved HBM bandwidth on $8$ devices (EP8, DeepSeek-V4.1-Flash with shared expert).} \emph{Achievable Ceiling} places all token activations in local HBM so compute EUs read activations and expert weights directly from HBM without cross-device token pulls. Curves report effective weight bandwidth normalized to $\text{BW}_{\max}$ (weight bytes over kernel time): HBM-bound for $m{\le}16$ ($91\text{--}94\%$ of $\text{BW}_{\max}$ on SP-MoE vs.\ MegaMoE's up to $\sim\!9\%$ loss), mixed at $m{=}32,64$ (both HBM traffic and matrix-unit compute limit speed), and compute-bound at $m{\ge}128$.}
  \label{fig:bw-roofline}
\end{figure}

On our target devices, large streaming reads define the empirical HBM bandwidth ceiling $\text{BW}_{\max}$ ($100\%$). Because small decode batches keep expert GEMMs memory-bound rather than compute-bound (\cref{fig:bw-roofline}), \cref{eq:intro-latency} models GEMM time as $\text{Load}_i/\text{BW}_i$, and combine waits for the slowest device, $\max_i(\text{Bubble}_i + \text{Load}_i/\text{BW}_i)$. Here $\text{Bubble}_i \ge 0$ sums non-GEMM stalls, $\text{Load}_i$ sums HBM bytes device~$i$ streams (activations, shared expert, and activated tiles), and $\text{BW}_i = \text{Load}_i / t_{\text{GEMM},i} \le \text{BW}_{\max}$.

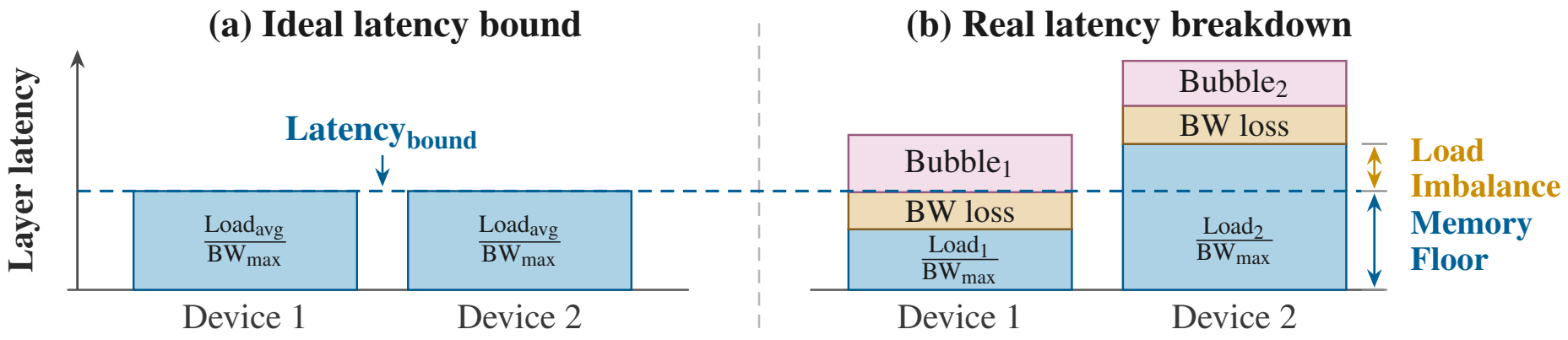
\begin{figure}[!htb]
  \centering
  \begin{tikzpicture}[font=\rmfamily\fontsize{7.85}{9.0}\selectfont, x=1cm, y=0.88cm,
      >={Stealth[length=1.45mm, width=1.15mm]},
    bar/.style={line width=0.46pt}]
    \path (0.10,-0.02) (12.55,2.92);

    % Shared Y-axis (Layer latency)
    \draw[->, draw=black!72, line width=0.52pt] (0.76,0.36) -- (0.76,2.50);
    \node[rotate=90, font=\rmfamily\fontsize{7.85}{9.0}\selectfont\bfseries, text=black!84] at (0.34,1.43) {Layer latency};

    % ---- (a) Ideal latency bound ----
    \node[font=\rmfamily\fontsize{8.45}{9.7}\selectfont\bfseries, text=black!90] at (3.25,2.70)
    {(a) Ideal latency bound};
    \draw[draw=black!65, line width=0.48pt] (0.68,0.36) -- (5.55,0.36);

    \filldraw[bar, fill=otblue!32, draw=otblue!80!black] (1.20,0.36) rectangle (2.95,1.24);
    \node[font=\rmfamily\fontsize{7.45}{8.6}\selectfont, text=black!90] at (2.075,0.80)
    {$\frac{\text{Load}_{\text{avg}}}{\text{BW}_{\max}}$};
    \node[font=\rmfamily\fontsize{7.85}{9.0}\selectfont, text=black!78] at (2.075,0.12) {Device 1};

    \filldraw[bar, fill=otblue!32, draw=otblue!80!black] (3.35,0.36) rectangle (5.10,1.24);
    \node[font=\rmfamily\fontsize{7.45}{8.6}\selectfont, text=black!90] at (4.225,0.80)
    {$\frac{\text{Load}_{\text{avg}}}{\text{BW}_{\max}}$};
    \node[font=\rmfamily\fontsize{7.85}{9.0}\selectfont, text=black!78] at (4.225,0.12) {Device 2};

    \node[font=\rmfamily\fontsize{7.85}{9.0}\selectfont\bfseries, text=otblue!85!black] at (3.15,1.76)
    {$\text{Latency}_{\text{bound}}$};
    \draw[->, draw=otblue!80!black, line width=0.48pt] (3.15,1.56) -- (3.15,1.28);

    % Center divider
    \draw[densely dashed, draw=black!28, line width=0.48pt] (6.10,0.02) -- (6.10,2.80);

    % ---- (b) Real latency breakdown ----
    \node[font=\rmfamily\fontsize{8.45}{9.7}\selectfont\bfseries, text=black!90] at (9.00,2.70)
    {(b) Real latency breakdown};
    \draw[draw=black!65, line width=0.48pt] (6.50,0.36) -- (11.00,0.36);

    % Device 1 real stacked bar
    \filldraw[bar, fill=otblue!32, draw=otblue!80!black] (6.80,0.36) rectangle (8.55,0.90);
    \node[font=\rmfamily\fontsize{7.45}{8.6}\selectfont, text=black!90] at (7.675,0.63)
    {$\frac{\text{Load}_1}{\text{BW}_{\max}}$};

    \filldraw[fill=hwamber!88, draw=hwamberdark, line width=0.46pt] (6.80,0.90) rectangle (8.55,1.23);
    \node[font=\rmfamily\fontsize{7.2}{8.2}\selectfont, text=black!90] at (7.675,1.065) {BW loss};

    \filldraw[bar, fill=otpurple!24, draw=otpurple!75!black] (6.80,1.23) rectangle (8.55,1.74);
    \node[font=\rmfamily\fontsize{7.45}{8.6}\selectfont, text=black!90] at (7.675,1.485) {$\text{Bubble}_1$};
    \node[font=\rmfamily\fontsize{7.85}{9.0}\selectfont, text=black!78] at (7.675,0.12) {Device 1};

    % Device 2 real stacked bar
    \filldraw[bar, fill=otblue!32, draw=otblue!80!black] (8.95,0.36) rectangle (10.70,1.66);
    \node[font=\rmfamily\fontsize{7.45}{8.6}\selectfont, text=black!90] at (9.825,0.80)
    {$\frac{\text{Load}_2}{\text{BW}_{\max}}$};

    \filldraw[fill=hwamber!88, draw=hwamberdark, line width=0.46pt] (8.95,1.66) rectangle (10.70,2.00);
    \node[font=\rmfamily\fontsize{7.2}{8.2}\selectfont, text=black!90] at (9.825,1.83) {BW loss};

    \filldraw[bar, fill=otpurple!24, draw=otpurple!75!black] (8.95,2.00) rectangle (10.70,2.40);
    \node[font=\rmfamily\fontsize{7.45}{8.6}\selectfont, text=black!90] at (9.825,2.20) {$\text{Bubble}_2$};
    \node[font=\rmfamily\fontsize{7.85}{9.0}\selectfont, text=black!78] at (9.825,0.12) {Device 2};

    % Reference line across both panels
    \draw[densely dashed, draw=otblue!85!black, line width=0.60pt] (0.76,1.24) -- (10.82,1.24);

    % Right-side brackets
    \draw[draw=black!45, line width=0.42pt] (10.82,0.36) -- (11.02,0.36);
    \draw[draw=black!45, line width=0.42pt] (10.82,1.24) -- (11.02,1.24);
    \draw[draw=black!45, line width=0.42pt] (10.82,1.66) -- (11.02,1.66);

    \draw[draw=otblue!85!black, line width=0.52pt, <->] (10.92,0.38) -- (10.92,1.22);
    \node[anchor=west, align=left, font=\rmfamily\fontsize{7.45}{8.6}\selectfont\bfseries, text=otblue!85!black]
    at (11.08,0.80) {Memory\\[-0.6pt]Floor};

    \draw[draw=otorange!88!black, line width=0.52pt, <->] (10.92,1.26) -- (10.92,1.64);
    \node[anchor=west, align=left, font=\rmfamily\fontsize{7.45}{8.6}\selectfont\bfseries, text=otorange!88!black]
    at (11.08,1.45) {Load\\[-0.6pt]Imbalance};
  \end{tikzpicture}
  \caption{\textbf{Ideal latency bound vs.\ real latency breakdown across two devices.} (a)~At the ideal bound, both devices stream balanced traffic $\text{Load}_{\text{avg}}$ at peak $\text{BW}_{\max}$ with zero $\text{Bubble}$ (Memory Floor). (b)~In practice, the slowest device (Device~2) exceeds the Memory Floor due to Load Imbalance, BW loss, and exposed $\text{Bubble}_2$.}
  \label{fig:latency-bounds}
\end{figure}

With $\text{Load}_{\text{avg}} = \frac{1}{\text{EP}}\sum_i \text{Load}_i$, balancing cluster work evenly at peak HBM bandwidth gives the physical lower bound (\cref{fig:latency-bounds}a):
\begin{equation}
  \label{eq:gap-decomp}
  \text{Latency}_{\text{bound}} = \max_{\text{device}}\!\biggl(\frac{\text{Load}_{\text{avg}}}{\text{BW}_{\max}} + \text{Bubble}_{\text{bound}}\biggr).
\end{equation}
Whenever local shared-expert compute from $t{=}0$ hides the first tile's transfer, $\text{Bubble}_{\text{bound}} = 0$, reducing \cref{eq:gap-decomp} to the \emph{Memory Floor} $\text{Load}_{\text{avg}}/\text{BW}_{\max}$.

On the slowest device~$s$ (Device~2 in \cref{fig:latency-bounds}b, where $\text{Load}_s = \max_i \text{Load}_i$), observed layer latency $\text{Latency}_s$ decomposes into four terms:
\begin{equation}
  \label{eq:real-decomp}
  \text{Latency}_s = \text{Bubble}_s + \frac{\text{Load}_s}{\text{BW}_s}
  = \underbrace{\frac{\text{Load}_{\text{avg}}}{\text{BW}_{\max}}}_{\text{\fontsize{7.0}{8.2}\selectfont\shortstack{Memory\\Floor}}}
  + {\color{otteal!78!black}\underbrace{\frac{\text{Load}_s - \text{Load}_{\text{avg}}}{\text{BW}_{\max}}}_{\text{\fontsize{7.0}{8.2}\selectfont\shortstack{Load Imbalance\\(Optimized by \econame{})}}}}
  + {\color{hwamberdark}\underbrace{\frac{\text{Load}_s}{\text{BW}_s} - \frac{\text{Load}_s}{\text{BW}_{\max}}}_{\text{\fontsize{7.0}{8.2}\selectfont\shortstack{BW loss\\(Optimized by SP-MoE)}}}}
  + {\color{otteal!78!black}\underbrace{\text{Bubble}_s}_{\text{\fontsize{7.0}{8.2}\selectfont\shortstack{Bubble\\(Optimized by \econame{})}}}}.
\end{equation}
In \cref{eq:real-decomp}, \emph{Load Imbalance} captures the extra bytes the slowest device~$s$ transfers above $\text{Load}_{\text{avg}}$. \emph{BW loss} measures achieved HBM bandwidth falling below $\text{BW}_{\max}$ due to the intra-EU register and SMEM contention suffered by MegaMoE, or during heavy per-expert bursts ($m{\ge}32$) as activation traffic and matrix-unit latency transition GEMMs toward compute-bound ($m{\ge}128$). Finally, $\text{Bubble}_s$ sums dispatch stalls, unhidden planning overhead, and combine stalls. Relative to MegaMoE~\cite{deepgemm}, SP-MoE~\cite{gcmoe} shrinks \emph{BW loss} by isolating communication and compute EUs, leaving \emph{Load Imbalance} and \emph{Bubble} as the main gaps to the Memory Floor.

%-------------------------------------------------------------------------------
\section{Challenges in Closing the Latency Gap}
\label{sec:background}
%-------------------------------------------------------------------------------

Even after SP-MoE~\cite{gcmoe} removes most BW loss in \cref{eq:real-decomp}, decode latency across 8--32 devices remains well above the Memory Floor (\cref{fig:gap}). Subsections~\ref{sec:bg-hard} and~\ref{sec:bg-related-limits} first examine why sub-$100\,\mu$s layer budgets rule out prior dynamic balancers, after which Subsections~\ref{sec:bg-imbalance} and~\ref{sec:bg-bubble} break down the remaining Load Imbalance and dispatch Bubble on production traces.

\subsection{Why Existing Gaps Are Difficult to Close}
\label{sec:bg-hard}

Compared with millisecond-scale prefill or training, interactive MoE decoding operates under two tight hardware constraints, which we illustrate with DeepSeek-V4.1-Flash (\cref{tab:models}) at EP32 on our cluster devices. First, \emph{$\sim\!100\,\mu$s layer budgets rule out online weight migration and critical-path scheduling}. Decode batches ($T{\le}128$ tokens/device) execute inside static execution graphs at $60\text{--}122\,\mu$s per layer. Migrating even one $\sim\!19\,\mathrm{MB}$ routed expert over inter-device links takes tens of microseconds, CPU intervention breaks execution-graph capture, and any standalone planning kernel adds directly to $\text{Bubble}$. As a result, production clusters still rely on static periodic placement such as EPLB~\cite{deepseekai2024deepseekv3,eplb}. Second, \emph{mainstream kernels leave no idle EUs for planning}. Shared-EU kernels (MegaMoE, DeepGEMM~\cite{deepgemm,dsv4}) and all-EU collectives (DeepEP's low-latency mode, DeepEP-LL~\cite{deepep}) occupy every EU on the device, so running a planner alongside them contends for registers and SMEM and slows GEMM execution, which motivates building on isolated communication EUs in Subsection~\ref{sec:gc-partition}.

\subsection{Why Prior Systems Fall Short}
\label{sec:bg-related-limits}

Prior dynamic MoE systems either depend on overlap windows that disappear in decode or add stalls on the critical path. EPIC~\cite{epic} hides a cross-device load \texttt{AllReduce} and greedy swap planner behind a standalone post-routing $16$-bit-to-FP8 quantization kernel, an overlap window that vanishes when quantization is fused or inputs arrive pre-quantized, while leaving cross-server hotspots unresolved. PROBE~\cite{probe} hides prediction, planning ($\sim\!180\,\mu$s), and weight transfers ($\sim\!1.2\,\mathrm{ms}$) only at EP8 with $768$ tokens/device ($>\!1.1\,\mathrm{ms}$ per layer), more than $10\times$ longer than a decode layer at $T{\le}128$.

Online token routers face a similar dilemma. Relief~\cite{relief} launches a standalone planning kernel that adds $13\text{--}28\,\mu$s of $\text{Bubble}$ per layer. METRO~\cite{metro} runs an unpipelined \texttt{AllGather} before routing and equalizes only activated-expert counts without splitting multi-tile bursts across copies, piling $M$-token tiles onto busy devices (\cref{fig:limit}b).

\begin{figure}[!htb]
  \centering
  \begin{tikzpicture}[
      legend image code/.code={
        \draw[mark repeat=2, mark phase=2, #1]
        plot coordinates {(0cm,0cm) (0.18cm,0cm) (0.36cm,0cm)};
    }]
    % (a) Scaling with EP degree
    \begin{axis}[
        name=ax1,
        scale only axis,
        clip=false,
        width=0.25\textwidth,
        height=0.64in,
        xmode=log, log basis x=2,
        xmin=6.8, xmax=96,
        ymin=0.88, ymax=3.18,
        xtick={8,16,32,64},
        xticklabels={8,16,32,64},
        ytick={1.0,1.5,2.0,2.5,3.0},
        axis x line*=bottom, axis y line*=left,
        axis line style={draw=black!38, line width=0.48pt},
        tick align=outside, tick style={draw=black!38, line width=0.42pt},
        xlabel={EP degree $R$},
        ylabel={Peak / mean tiles},
        tick label style={font=\rmfamily\fontsize{7.4}{8.5}\selectfont, text=black!80},
        label style={font=\rmfamily\fontsize{7.8}{8.9}\selectfont, text=black!85},
        ylabel style={yshift=-2pt},
        xlabel style={yshift=1pt},
        ymajorgrids=true,
        grid style={solid, line width=0.36pt, draw=black!12},
        legend style={
          at={(0.48,1.03)}, anchor=south, legend columns=2,
          legend cell align={left},
          draw=none, fill=none,
          inner sep=0pt, row sep=0.4pt,
          font=\rmfamily\fontsize{7.4}{8.4}\selectfont,
        /tikz/every even column/.append style={column sep=5pt}}
      ]
      \addplot[color=otgray, densely dashed, line width=1.05pt, mark=triangle*, mark size=1.45pt]
      coordinates {(8,1.170) (16,1.338) (32,1.838) (64,2.897)};
      \addplot[color=otblue, densely dashdotted, line width=1.1pt, mark=square*, mark size=1.40pt]
      coordinates {(8,1.080) (16,1.121) (32,1.193) (64,1.309)};
      \addplot[color=otorange!90!black, line width=1.3pt, mark=*, mark size=1.50pt]
      coordinates {(8,1.017) (16,1.037) (32,1.049) (64,1.096)};
      \addplot[color=otteal!85!black, densely dotted, line width=1.2pt]
      coordinates {(8,1.014) (16,1.031) (32,1.040) (64,1.065)};
      \legend{1-copy, EPLB, \econame{}, Tile floor}
      \node[font=\rmfamily\fontsize{7.2}{8.3}\selectfont, text=otgray!85!black, anchor=east, inner sep=1.5pt] at (axis cs:55,2.95) {$2.90\times$};
      \node[font=\rmfamily\fontsize{7.2}{8.3}\selectfont, text=otblue, anchor=west, inner sep=1.5pt] at (axis cs:68,1.50) {$1.31\times$};
      \node[font=\rmfamily\fontsize{7.2}{8.3}\selectfont, text=otorange!90!black, anchor=west, inner sep=1.5pt] at (axis cs:68,1.03) {$1.10\times$};
    \end{axis}
    \node[anchor=south, font=\rmfamily\fontsize{8.0}{9.2}\selectfont\bfseries, text=black!90] at ([yshift=0.68cm]ax1.north) {(a) Tile imbalance vs.\ EP};

    % (b) Activated Copies vs Extra Replicas (+0/+2/+4/+8 slots/device)
    \begin{axis}[
        name=ax2,
        at={(ax1.east)}, anchor=west, xshift=1.24cm,
        scale only axis,
        clip=false,
        width=0.25\textwidth,
        height=0.64in,
        xmin=-0.25, xmax=3.25,
        xtick={0,1,2,3},
        xticklabels={+0,+2,+4,+8},
        ymin=25, ymax=38.5,
        ytick={26,30,34,38},
        axis x line*=bottom, axis y line*=left,
        axis line style={draw=black!38, line width=0.48pt},
        tick align=outside, tick style={draw=black!38, line width=0.42pt},
        xlabel={Extra copies / device},
        ylabel={Activated copies / device},
        tick label style={font=\rmfamily\fontsize{7.4}{8.5}\selectfont, text=black!80},
        label style={font=\rmfamily\fontsize{7.8}{8.9}\selectfont, text=black!85},
        ylabel style={yshift=-2pt},
        xlabel style={yshift=1pt},
        ymajorgrids=true,
        grid style={solid, line width=0.36pt, draw=black!12},
        legend style={
          at={(0.50,1.15)}, anchor=south, legend columns=2,
          legend cell align={left},
          draw=none, fill=none,
          inner sep=0pt, row sep=0.6pt,
          font=\rmfamily\fontsize{7.4}{8.4}\selectfont,
        /tikz/every even column/.append style={column sep=7pt}}
      ]
      \addplot[color=otblue, densely dashdotted, line width=1.1pt, mark=square*, mark size=1.40pt]
      coordinates {(0,27.4) (1,30.3) (2,32.2) (3,36.2)};
      \addplot[color=otorange!90!black, line width=1.3pt, mark=*, mark size=1.50pt]
      coordinates {(0,27.4) (1,28.6) (2,27.8) (3,28.3)};
      \legend{EPLB, \econame{}}
    \end{axis}
    \node[anchor=south, font=\rmfamily\fontsize{8.0}{9.2}\selectfont\bfseries, text=black!90] at ([yshift=0.68cm]ax2.north) {(b) Activated vs.\ extra copies};
  \end{tikzpicture}
  \caption{\textbf{Tile imbalance and activated copies.} (a)~Peak-to-mean per-device tile ratio across 480 layer-steps on DeepSeek-V4.1-Flash ($T{=}128$, $M{=}64$, $+2$ extra copies/device vs.\ 1-copy only), compared against the \emph{tile floor} (the minimum peak tiles achievable under the placement). (b)~Activated copies on the slowest device vs.\ extra copies/device on GLM-5.3 (EP8, $T{=}128$): EPLB activates every added copy (from $27.4$ to $36.2$ copies), whereas \eco{} leaves unneeded copies idle ($27.8\text{--}28.6$ copies).}
  \label{fig:anomalies}
\end{figure}
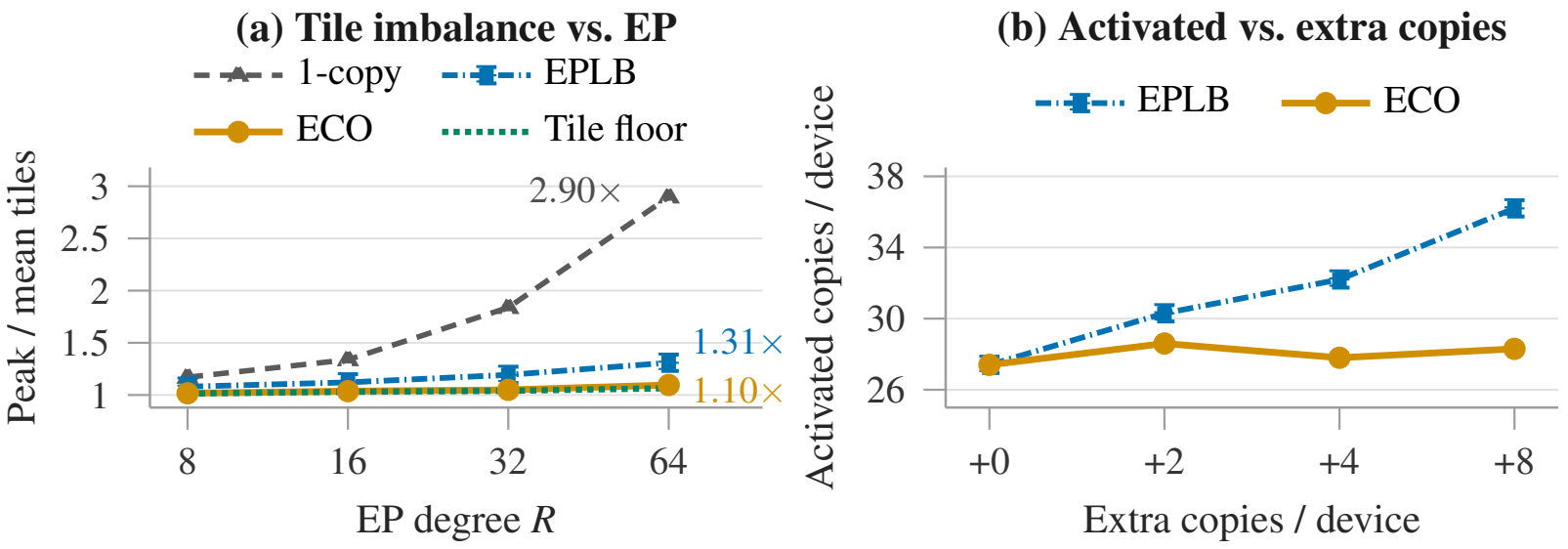

\subsection{Load Imbalance}
\label{sec:bg-imbalance}

\paragraph{Observation 1: Balancing per-device tokens does not balance per-device tiles.}
Hardware GEMM work scales with fixed $M$-token tiles rather than raw tokens, yet static planners such as EPLB equalize per-device tokens. Suppose four hot experts each receive $260$ tokens across four devices at $M{=}64$. Splitting each expert evenly at $65$ tokens per device forces every device to run $\lceil 65/64\rceil = 2$ tiles per expert, totaling $8$ tiles and $4$ expert weight loads per device. Placing each expert undivided on a single device instead runs $\lceil 260/64\rceil = 5$ tiles and loads just one weight matrix, cutting tile work by $1.6\times$ and weight reads by $4\times$. On production DeepSeek-V4.1-Flash traces (\cref{fig:anomalies}a), peak-to-mean tile imbalance reaches $2.90\times$ without extra copies. Adding EPLB with $+2$ extra copies per device still leaves $1.08\times$ imbalance at EP8, $1.19\times$ at EP32, and $1.31\times$ at EP64, and drifts higher between rebalances. Lowering $\text{Load}_{\max}$ therefore requires balancing whole $M$-token tiles rather than raw tokens.

\begin{figure}[!htb]
  \centering
  \begin{tikzpicture}
    \begin{axis}[
        scale only axis,
        ybar stacked,
        area legend,
        bar width=15pt,
        width=0.58\textwidth,
        height=0.80in,
        clip=false,
        ymin=0, ymax=104,
        xmin=0.45, xmax=5.55,
        ylabel={Layer latency ($\mu$s)},
        xtick={1,2,3,4,5},
        xticklabels={
          MegaMoE,
          MegaMoE + EPLB,
          SP-MoE,
          SP-MoE + EPLB,
          \sysname
        },
        xtick style={draw=none},
        xticklabel style={font=\rmfamily\fontsize{8.2}{9.4}\selectfont, align=center, yshift=1pt},
        ytick={0,30,60,90},
        axis x line*=bottom, axis y line*=left,
        axis line style={draw=black!38, line width=0.48pt},
        tick align=outside, tick style={draw=black!38, line width=0.42pt},
        yticklabel style={font=\rmfamily\fontsize{8.2}{9.4}\selectfont, text=black!80},
        ylabel style={font=\rmfamily\fontsize{8.8}{10.0}\selectfont, text=black!85, yshift=-2pt},
        ymajorgrids=true,
        grid style={solid, line width=0.36pt, draw=black!12},
        legend image code/.code={\draw[#1] (0cm,-0.07cm) rectangle (0.25cm,0.11cm);},
        legend style={
          at={(0.5,1.05)}, anchor=south, legend columns=3,
          legend cell align={left},
          draw=none, fill=none, font=\rmfamily\fontsize{8.4}{9.6}\selectfont,
        /tikz/every even column/.append style={column sep=10pt}}
      ]
      % 1: Fixed 1-copy Memory Floor = 39.8 us (DeepSeek-V4.1-Flash EP32 T=16)
      \addplot+[ybar, draw=otblue!80!black, fill=otblue!32] coordinates {
      (1,39.8) (2,39.8) (3,39.8) (4,39.8) (5,39.8)};
      % 2: Load Imbalance = (Load_max - Load_avg) / BW_max (north east lines hatch)
      \addplot+[ybar, draw=otorange!85!black, fill=otorange!38,
      postaction={pattern=north east lines, pattern color=otorange!85!black}] coordinates {
      (1,19.5) (2,7.0) (3,19.5) (4,7.0) (5,1.5)};
      % 3: Extra weight reads + BW loss + Bubble (north west lines hatch)
      \addplot+[ybar, draw=otpurple!80!black, fill=otpurple!20,
      postaction={pattern=north west lines, pattern color=otpurple!75!black}] coordinates {
      (1,27.1) (2,38.1) (3,17.0) (4,21.9) (5,19.0)};
      \legend{Memory Floor, Load Imbalance, BW loss + Bubble}
      \node[font=\rmfamily\fontsize{8.2}{9.4}\selectfont, text=black!82, anchor=south] at (axis cs:1,86.4) {$86.4$};
      \node[font=\rmfamily\fontsize{8.2}{9.4}\selectfont, text=black!82, anchor=south] at (axis cs:2,84.9) {$84.9$};
      \node[font=\rmfamily\fontsize{8.2}{9.4}\selectfont, text=black!82, anchor=south] at (axis cs:3,76.3) {$76.3$};
      \node[font=\rmfamily\fontsize{8.2}{9.4}\selectfont, text=black!82, anchor=south] at (axis cs:4,68.7) {$68.7$};
      \node[font=\rmfamily\fontsize{8.2}{9.4}\selectfont, text=black!92, anchor=south] at (axis cs:5,60.3) {$60.3$};
    \end{axis}
  \end{tikzpicture}
  \caption{\textbf{Latency breakdown (\cref{eq:real-decomp}) on $32$ devices ($16$ tokens/device, EP32, DeepSeek-V4.1-Flash).} All bars share the $39.8\,\mu$s 1-copy Memory Floor (folding extra multi-copy weight reads into BW loss + Bubble). Pairing \eco{} with SP-MoE (\sys{}) cuts Load Imbalance to $1.5\,\mu$s ($13\times$ below SP-MoE's $19.5\,\mu$s and $4.7\times$ below EPLB's $7.0\,\mu$s) without activating unneeded copies as EPLB does, lowering layer latency to $60.3\,\mu$s.}
  \label{fig:gap}
\end{figure}
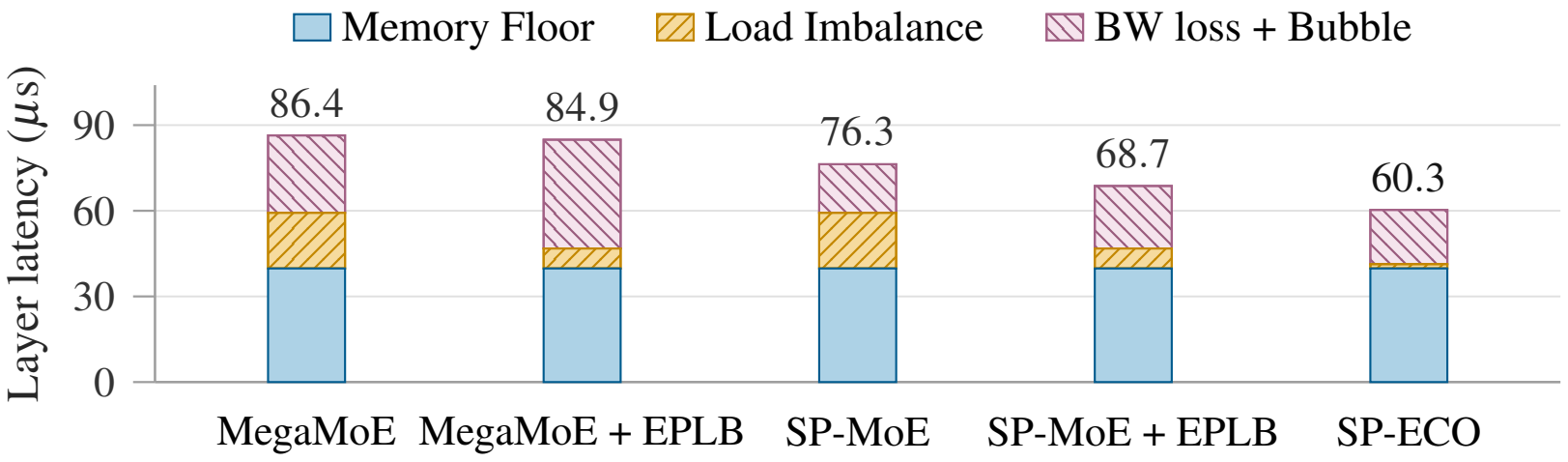

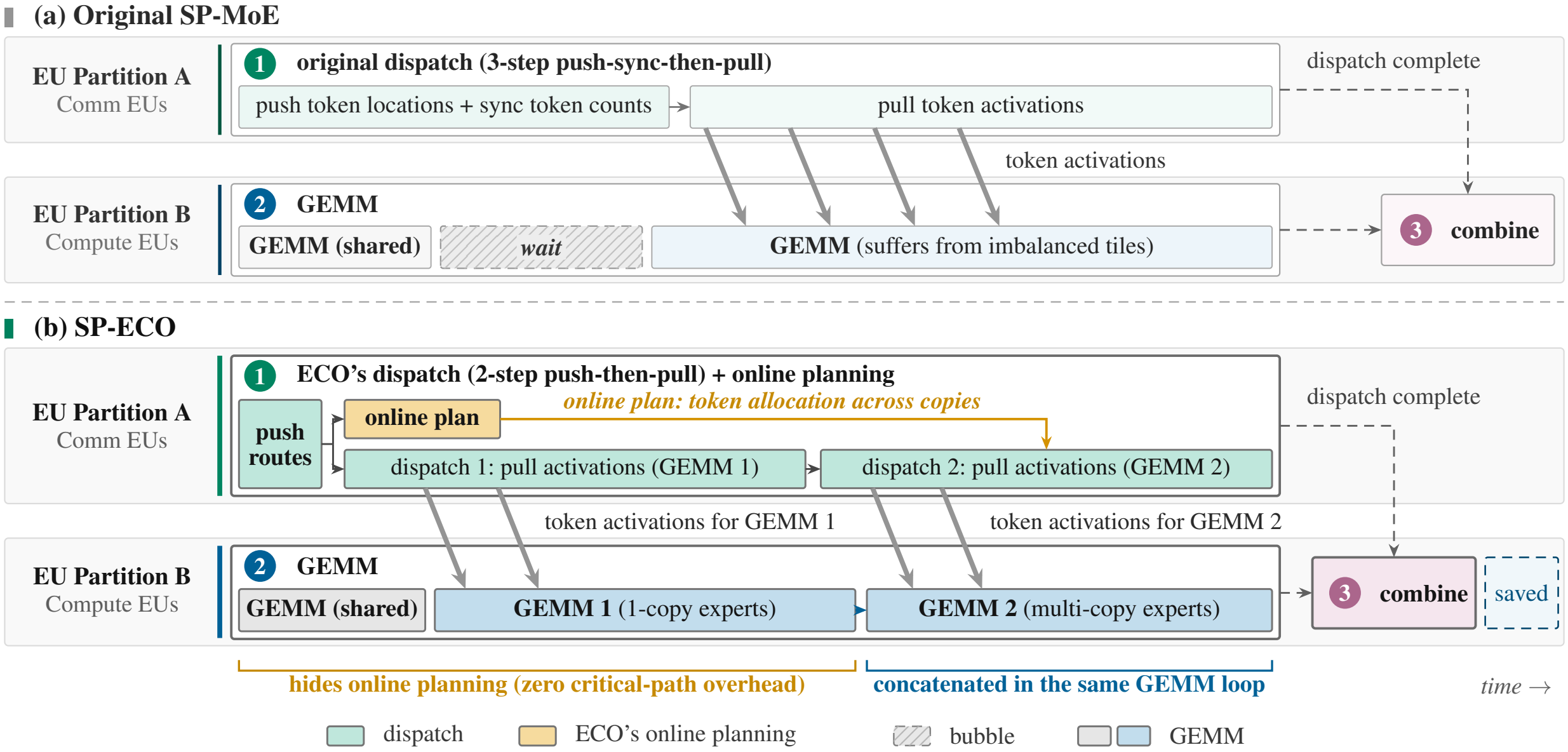
\begin{figure}[!htb]
  \centering
  \begin{tikzpicture}[font=\rmfamily\fontsize{7.2}{8.3}\selectfont, x=1cm, y=1cm,
      >={Stealth[length=1.40mm, width=1.10mm]},
      rbadge/.style={circle, minimum size=9.4pt, inner sep=0pt, font=\rmfamily\fontsize{7.0}{7.0}\selectfont\bfseries, text=white},
      swim/.style={rounded corners=1.1pt, draw=black!14, fill=black!2.2, line width=0.40pt},
      roleAbase/.style={rounded corners=0.9pt, draw=black!36, fill=white, line width=0.42pt},
      roleBbase/.style={rounded corners=0.9pt, draw=black!36, fill=white, line width=0.42pt},
      roleCbase/.style={rounded corners=0.9pt, draw=black!36, fill=otpurple!6.5, line width=0.42pt},
      roleA/.style={rounded corners=0.9pt, draw=black!58, fill=white, line width=0.72pt},
      roleB/.style={rounded corners=0.9pt, draw=black!58, fill=white, line width=0.72pt},
      roleC/.style={rounded corners=0.9pt, draw=black!58, fill=otpurple!19, line width=0.72pt},
      dispbase/.style={rounded corners=0.75pt, draw=black!34, fill=otteal!8, line width=0.36pt},
      dispbase2/.style={rounded corners=0.75pt, draw=black!34, fill=otteal!5, line width=0.36pt},
      dispbox/.style={rounded corners=0.75pt, draw=black!54, fill=otteal!25, line width=0.56pt},
      dispboxsoft/.style={rounded corners=0.75pt, draw=black!54, fill=otteal!25, line width=0.56pt},
      planbox/.style={rounded corners=0.75pt, draw=black!54, fill=otorange!38, line width=0.56pt},
      shboxA/.style={rounded corners=0.75pt, draw=black!34, fill=black!3, line width=0.36pt},
      shboxB/.style={rounded corners=0.75pt, draw=black!54, fill=black!10, line width=0.56pt},
      waitboxA/.style={rounded corners=0.75pt, densely dashed, draw=black!42, fill=black!7, postaction={pattern=north east lines, pattern color=black!24}, line width=0.40pt},
      waitbox/.style={rounded corners=0.75pt, densely dashed, draw=black!48, fill=black!9, postaction={pattern=north east lines, pattern color=black!28}, line width=0.46pt},
      compbase/.style={rounded corners=0.75pt, draw=black!34, fill=otblue!7, line width=0.36pt},
      compbox/.style={rounded corners=0.75pt, draw=black!54, fill=otblue!24, line width=0.56pt},
      repbox/.style={rounded corners=0.75pt, draw=black!54, fill=otblue!24, line width=0.56pt},
      savebox/.style={rounded corners=0.75pt, densely dashed, draw=otblue!60!black, fill=otblue!6, line width=0.48pt},
      dataarr/.style={-{Stealth[length=2.00mm, width=1.64mm]}, draw=black!42, line width=1.45pt},
      joinarr/.style={densely dashed, draw=black!62, line width=0.54pt, ->}]

    % =====================================================================
    % (a) Original SP-MoE
    % =====================================================================
    \fill[black!42] (0.00,6.62) rectangle (0.09,6.82);
    \node[anchor=west, font=\rmfamily\fontsize{8.2}{9.4}\selectfont\bfseries, text=black!84] at (0.18,6.72)
    {(a) Original SP-MoE};

    % Top Swimlane (a): EU Partition A
    \draw[swim] (0.00,5.42) rectangle (16.24,6.52);
    \node[align=center, font=\rmfamily\fontsize{7.35}{8.4}\selectfont, text=black!80] at (1.12,5.97)
    {\textbf{EU Partition A}\\[-0.4pt]{\fontsize{7.0}{8.0}\selectfont\color{black!56}Comm EUs}};
    \draw[draw=otteal!54!black, line width=1.00pt] (2.24,5.50) -- (2.24,6.44);

    \draw[roleAbase] (2.36,5.49) rectangle (13.28,6.45);
    \node[rbadge, fill=otteal!84!black] at (2.66,6.24) {1};
    \node[anchor=west, font=\rmfamily\fontsize{7.25}{8.3}\selectfont\bfseries, text=black!86] at (2.92,6.24)
    {original dispatch (3-step push-sync-then-pull)};

    \draw[dispbase] (2.44,5.57) rectangle (6.92,6.01);
    \node[font=\rmfamily\fontsize{7.15}{8.2}\selectfont, text=black!86] at (4.68,5.79)
    {push token locations + sync token counts};

    \draw[dispbase2] (7.14,5.57) rectangle (13.20,6.01);
    \node[font=\rmfamily\fontsize{7.15}{8.2}\selectfont, text=black!86] at (10.17,5.79)
    {pull token activations};

    % Bottom Swimlane (a): EU Partition B
    \draw[swim] (0.00,3.96) rectangle (16.24,5.06);
    \node[align=center, font=\rmfamily\fontsize{7.35}{8.4}\selectfont, text=black!80] at (1.12,4.51)
    {\textbf{EU Partition B}\\[-0.4pt]{\fontsize{7.0}{8.0}\selectfont\color{black!56}Compute EUs}};
    \draw[draw=otblue!56!black, line width=1.00pt] (2.24,4.04) -- (2.24,4.98);

    \draw[roleBbase] (2.36,4.03) rectangle (13.28,4.99);
    \node[rbadge, fill=otblue!85!black] at (2.66,4.78) {2};
    \node[anchor=west, font=\rmfamily\fontsize{7.25}{8.3}\selectfont\bfseries, text=black!86] at (2.92,4.78) {GEMM};

    \draw[shboxA] (2.44,4.11) rectangle (4.44,4.55);
    \node[font=\rmfamily\fontsize{7.15}{8.2}\selectfont\bfseries, text=black!86] at (3.44,4.33) {GEMM (shared)};

    \draw[waitboxA] (4.54,4.11) rectangle (6.64,4.55);
    \node[fill=black!7, inner sep=1.2pt, rounded corners=0.5pt, font=\rmfamily\fontsize{7.15}{8.2}\selectfont\bfseries\itshape, text=black!80] at (5.59,4.33) {wait};

    \draw[compbase] (6.74,4.11) rectangle (13.20,4.55);
    \node[font=\rmfamily\fontsize{7.15}{8.2}\selectfont, text=black!86] at (9.97,4.33)
    {\textbf{GEMM} (suffers from imbalanced tiles)};

    \draw[roleCbase] (14.34,4.14) rectangle (16.14,4.88);
    \node[rbadge, fill=otpurple!84!black] at (14.70,4.51) {3};
    \node[anchor=west, font=\rmfamily\fontsize{7.25}{8.3}\selectfont\bfseries, text=black!86] at (14.94,4.51)
    {combine};

    % Clean horizontal dashed separator between (a) and (b)
    \draw[densely dashed, draw=black!30, line width=0.52pt] (0.00,3.76) -- (16.24,3.76);

    % =====================================================================
    % (b) ECO
    % =====================================================================
    \fill[otteal!82!black] (0.00,3.38) rectangle (0.09,3.58);
    \node[anchor=west, font=\rmfamily\fontsize{8.2}{9.4}\selectfont\bfseries, text=black!94] at (0.18,3.48)
    {(b) \sysname{}};

    % Top Swimlane (b): EU Partition A
    \draw[swim] (0.00,1.66) rectangle (16.24,3.28);
    \node[align=center, font=\rmfamily\fontsize{7.35}{8.4}\selectfont, text=black!92] at (1.12,2.47)
    {\textbf{EU Partition A}\\[-0.4pt]{\fontsize{7.0}{8.0}\selectfont\color{black!64}Comm EUs}};
    \draw[draw=otteal!84!black, line width=1.45pt] (2.24,1.74) -- (2.24,3.20);

    \draw[roleA] (2.36,1.74) rectangle (13.28,3.20);
    \node[rbadge, fill=otteal!84!black] at (2.66,2.99) {1};
    \node[anchor=west, font=\rmfamily\fontsize{7.25}{8.3}\selectfont\bfseries, text=black!92] at (2.92,2.99)
    {\eco{}'s dispatch (2-step push-then-pull) + online planning};

    \draw[dispbox] (2.44,1.82) rectangle (3.30,2.74);
    \node[font=\rmfamily\fontsize{7.1}{8.0}\selectfont\bfseries, text=black!92, align=center] at (2.87,2.28)
    {push\\[-0.6pt]routes};

    \draw[planbox] (3.54,2.34) rectangle (5.16,2.74);
    \node[font=\rmfamily\fontsize{7.15}{8.2}\selectfont\bfseries, text=black!92] at (4.35,2.54) {online plan};

    \draw[dispbox] (3.54,1.82) rectangle (8.34,2.22);
    \node[font=\rmfamily\fontsize{7.05}{8.0}\selectfont, text=black!92] at (5.94,2.02)
    {dispatch 1: pull activations (GEMM 1)};

    \draw[dispboxsoft] (8.50,1.82) rectangle (13.20,2.22);
    \node[font=\rmfamily\fontsize{7.05}{8.0}\selectfont, text=black!92] at (10.85,2.02)
    {dispatch 2: pull activations (GEMM 2)};

    % Bottom Swimlane (b): EU Partition B
    \draw[swim] (0.00,0.18) rectangle (16.24,1.30);
    \node[align=center, font=\rmfamily\fontsize{7.35}{8.4}\selectfont, text=black!92] at (1.12,0.74)
    {\textbf{EU Partition B}\\[-0.4pt]{\fontsize{7.0}{8.0}\selectfont\color{black!64}Compute EUs}};
    \draw[draw=otblue!85!black, line width=1.45pt] (2.24,0.26) -- (2.24,1.22);

    \draw[roleB] (2.36,0.25) rectangle (13.28,1.22);
    \node[rbadge, fill=otblue!85!black] at (2.66,1.01) {2};
    \node[anchor=west, font=\rmfamily\fontsize{7.25}{8.3}\selectfont\bfseries, text=black!92] at (2.92,1.01) {GEMM};

    \draw[shboxB] (2.44,0.33) rectangle (4.38,0.77);
    \node[font=\rmfamily\fontsize{7.15}{8.2}\selectfont\bfseries, text=black!92] at (3.41,0.55) {GEMM (shared)};

    \draw[compbox] (4.48,0.33) rectangle (8.86,0.77);
    \node[font=\rmfamily\fontsize{7.15}{8.2}\selectfont, text=black!92] at (6.67,0.55)
    {\textbf{GEMM 1} (1-copy experts)};

    \draw[repbox] (8.98,0.33) rectangle (13.20,0.77);
    \node[font=\rmfamily\fontsize{7.15}{8.2}\selectfont, text=black!92] at (11.09,0.55)
    {\textbf{GEMM 2} (multi-copy experts)};

    \draw[roleC] (13.62,0.36) rectangle (15.32,1.10);
    \node[rbadge, fill=otpurple!84!black] at (13.96,0.73) {3};
    \node[anchor=west, font=\rmfamily\fontsize{7.25}{8.3}\selectfont\bfseries, text=black!92] at (14.20,0.73)
    {combine};

    \draw[savebox] (15.42,0.36) rectangle (16.18,1.10);
    \node[font=\rmfamily\fontsize{7.15}{8.2}\selectfont, text=otblue!70!black] at (15.80,0.73) {saved};

    % =====================================================================
    % TOPMOST Z-LAYER: ALL ARROWS & READINESS LABELS IN (a) AND (b)
    % =====================================================================
    % Arrows for (a)
    \draw[draw=black!55, line width=0.50pt, ->] (6.92,5.79) -- (7.14,5.79);
    \draw[dataarr] (7.30,5.57) -- (7.72,4.55);
    \draw[dataarr] (8.18,5.57) -- (8.60,4.55);
    \draw[dataarr] (9.06,5.57) -- (9.48,4.55);
    \draw[dataarr] (9.94,5.57) -- (10.36,4.55);
    \node[anchor=west, font=\rmfamily\fontsize{7.05}{8.0}\selectfont, text=black!80] at (10.30,5.24)
    {token activations};
    \draw[joinarr] (13.28,5.97) -- (15.24,5.97) -- (15.24,4.88);
    \node[anchor=south west, font=\rmfamily\fontsize{7.1}{8.1}\selectfont, text=black!75] at (13.44,6.02)
    {dispatch complete};
    \draw[joinarr] (13.28,4.51) -- (14.34,4.51);

    % Arrows for (b)
    \draw[draw=black!72, line width=0.54pt] (3.30,2.28) -- (3.42,2.28);
    \draw[draw=black!72, line width=0.54pt, ->] (3.42,2.28) -- (3.42,2.54) -- (3.54,2.54);
    \draw[draw=black!72, line width=0.54pt, ->] (3.42,2.28) -- (3.42,2.02) -- (3.54,2.02);

    \draw[draw=otorange!92!black, line width=0.72pt, ->] (5.16,2.54) -- (10.85,2.54) -- (10.85,2.22);
    \node[anchor=south, inner sep=0.7pt, font=\rmfamily\fontsize{7.05}{8.0}\selectfont\bfseries\itshape, text=otorange!86!black] at (8.00,2.57)
    {online plan: token allocation across copies};

    \draw[draw=black!72, line width=0.54pt, ->] (8.34,2.02) -- (8.50,2.02);

    \draw[dataarr] (4.38,1.82) -- (4.80,0.77);
    \draw[dataarr] (5.14,1.82) -- (5.56,0.77);
    \node[anchor=west, font=\rmfamily\fontsize{7.05}{8.0}\selectfont, text=black!84] at (5.50,1.48)
    {token activations for GEMM 1};

    \draw[dataarr] (9.04,1.82) -- (9.46,0.77);
    \draw[dataarr] (9.76,1.82) -- (10.18,0.77);
    \node[anchor=west, font=\rmfamily\fontsize{7.05}{8.0}\selectfont, text=black!84] at (10.14,1.48)
    {token activations for GEMM 2};

    % Seamless GEMM 1 -> GEMM 2 transition + two bold callout spans
    \draw[draw=otblue!85!black, line width=0.95pt, ->] (8.86,0.55) -- (8.98,0.55);

    \draw[draw=otorange!85!black, line width=0.62pt] (2.44,0.03) -- (2.44,-0.08) -- (8.86,-0.08) -- (8.86,0.03);
    \node[font=\rmfamily\fontsize{7.1}{8.1}\selectfont\bfseries, text=otorange!86!black] at (5.65,-0.24)
    {hides online planning (zero critical-path overhead)};

    \draw[draw=otblue!85!black, line width=0.62pt] (8.98,0.03) -- (8.98,-0.08) -- (13.20,-0.08) -- (13.20,0.03);
    \node[font=\rmfamily\fontsize{7.1}{8.1}\selectfont\bfseries, text=otblue!85!black] at (11.09,-0.24)
    {concatenated in the same GEMM loop};

    \draw[joinarr] (13.28,2.47) -- (14.47,2.47) -- (14.47,1.10);
    \node[anchor=south west, font=\rmfamily\fontsize{7.1}{8.1}\selectfont, text=black!75] at (13.44,2.52)
    {dispatch complete};
    \draw[joinarr] (13.28,0.73) -- (13.62,0.73);

    % time -> aligned on the same row
    \node[anchor=east, font=\rmfamily\fontsize{7.1}{8.1}\selectfont\itshape, text=black!65] at (16.24,-0.24) {time $\rightarrow$};

    % ---- Centered bottom legend ----
    \draw[dispbox] (3.36,-0.86) rectangle (3.74,-0.66);
    \node[anchor=west, font=\rmfamily\fontsize{7.15}{8.2}\selectfont, text=black!78] at (3.82,-0.76) {dispatch};
    \draw[planbox] (5.36,-0.86) rectangle (5.74,-0.66);
    \node[anchor=west, font=\rmfamily\fontsize{7.15}{8.2}\selectfont, text=black!78] at (5.82,-0.76) {\eco{}'s online planning};
    \draw[waitbox] (9.26,-0.86) rectangle (9.64,-0.66);
    \node[anchor=west, font=\rmfamily\fontsize{7.15}{8.2}\selectfont, text=black!78] at (9.72,-0.76) {bubble};
    \draw[shboxB] (11.18,-0.86) rectangle (11.52,-0.66);
    \draw[compbox] (11.59,-0.86) rectangle (11.93,-0.66);
    \node[anchor=west, font=\rmfamily\fontsize{7.15}{8.2}\selectfont, text=black!78] at (12.01,-0.76) {GEMM};
  \end{tikzpicture}
  \caption{\textbf{Original SP-MoE vs.\ \sys{}.} Both partition the device into EU Partition~A (communication EUs for dispatch, plus online planning in \eco{}) and EU Partition~B (compute EUs for expert GEMMs and combine). (a)~Original SP-MoE stalls past shared GEMM (\emph{wait}) because its 3-step push-sync-then-pull blocks token transfers, and then runs imbalanced tiles. (b)~\eco{} hides online planning with zero critical-path overhead via two back-to-back GEMM stages inside SP-MoE's persistent loop: fixed shared and 1-copy compute (shared + \textbf{GEMM~1}) hides online planning on communication EUs, and balanced multi-copy compute (\textbf{GEMM~2}) follows \textbf{GEMM~1} with no pause.}
  \label{fig:arch}
\end{figure}

    \paragraph{Observation 2: More expert copies can slow decoding.}
    Adding extra hot-expert copies under EPLB often slows decoding (\cref{fig:anomalies}b). Because EPLB splits tokens evenly across every copy, each added copy streams another $\sim\!20\,\mathrm{MB}$ weight matrix while chopping full tiles into padded partial ones faster than Load Imbalance drops. On DeepSeek-V4.1-Flash at EP8 and EP16, $+2$ extra copies per device already makes MegaMoE + EPLB slower than 1-copy-only MegaMoE. Scaling from $+0$ to $+8$ extra copies per device on GLM-5.3 EP8 pushes EPLB from $27.4$ to $36.2$ activated copies on the slowest device, whereas \eco{} leaves unneeded copies idle.

    \subsection{Critical-Path Bubble}
    \label{sec:bg-bubble}
    \label{sec:bg-anomalies}

    \paragraph{Observation 3: The 3-step dispatch handshake exposes critical-path Bubble at scale.}
    Standalone online routers add $13\text{--}28\,\mu$s of planning stalls in Relief~\cite{relief}, and even EPLB's token-remapping kernel costs $1.0\text{--}3.7\,\mu$s. More fundamentally, EU-isolated SP-MoE with no online planning still incurs substantial critical-path $\text{Bubble}$ at scale (\cref{fig:gap}) due to the 3-step dispatch handshake inherited from MegaMoE (\cref{fig:dispatch-cmp}a), where senders push token locations and synchronize per-expert counts across all devices before pulls begin. On our cluster, these $17\text{--}21\,\mu$s count-sync waits outlast the $11\text{--}16\,\mu$s local shared-expert GEMM, exposing dispatch stalls (\cref{fig:arch}a) and pinning tokens to fixed copies before global demand is known.

    \subsection{Summary and Design Rules}
    \label{sec:model-cut}

    \begin{table}[!htb]
      \centering\fontsize{9.2}{11.2}\selectfont
      \setlength{\tabcolsep}{0pt}
      \caption{\textbf{Summary of MoE decode designs} across the three latency factors (\emph{Near ceiling} denotes approaching the achievable HBM bandwidth ceiling in \cref{fig:bw-roofline}).}
      \label{tab:lineage}
      \begin{tabular*}{\textwidth}{@{\extracolsep{\fill}}lccc@{}}
        \toprule
        System Design & Achieved HBM $\text{BW}$ & Critical-Path $\text{Bubble}$ & Per-device HBM $\text{Load}$ \\
        \midrule
        MegaMoE                 & Throttled    & Dispatch stalls         & Tile imbalance \\
        MegaMoE + EPLB          & Throttled    & Dispatch stalls         & Extra weight reads \\
        SP-MoE                  & Near ceiling & Dispatch stalls         & Tile imbalance \\
        SP-MoE + EPLB           & Near ceiling & Dispatch stalls         & Extra weight reads \\
        \sys{}                  & Near ceiling & Minimal & Balanced tiles \\
        \bottomrule
      \end{tabular*}
    \end{table}

\Cref{tab:lineage} compares existing decode kernels across the three terms of \cref{eq:real-decomp}. Closing the remaining gap to the Memory Floor under the constraints of Subsection~\ref{sec:bg-hard} requires balancing whole $M$-token tiles rather than raw tokens, skipping unused expert copies, and completing dispatch without three-step stalls or exposed planning time.

    %-------------------------------------------------------------------------------
    \section{\econame{} Design}
    \label{sec:eco}
    \label{sec:gc}
    %-------------------------------------------------------------------------------

    We build \eco{} on SP-MoE inside one persistent MoE kernel (\cref{fig:arch}b). Three ideas guide \eco{}.

    \paragraph{Insight 1: Pack tokens into whole tiles online and leave unneeded copies idle.}
    Instead of splitting tokens evenly across every copy of a hot expert, \eco{} assigns live token demand in full $M$-token tiles (\cref{fig:placement}) and leaves zero-token copies completely inactive, avoiding both tile padding and extra weight reads (Observations~1 and~2).

    \paragraph{Insight 2: Push tiny local token routes first, then pull token activations on demand.}
    Rather than synchronizing per-expert token counts across all devices before pulling data (Observation~3), each device broadcasts compact local routes first and then pulls only its assigned activations into a bounded ring buffer as GEMMs consume them (\cref{fig:dispatch-cmp}c), avoiding DeepEP's large static push buffers (\cref{fig:dispatch-cmp}b).

    \paragraph{Insight 3 (Core Insight): Run 1-copy experts before multi-copy experts to hide online planning for free.}
    Shared and 1-copy experts sit at fixed locations and need no online plan. Compute EUs therefore start the shared expert and 1-copy experts (GEMM~1) immediately while isolated communication EUs compute the multi-copy plan in parallel, then continue straight into multi-copy experts (GEMM~2) in the same GEMM loop with zero critical-path overhead. Subsection~\ref{sec:gc-partition} next describes EU partitioning, followed by two-step dispatch in Subsection~\ref{sec:gc-roles}, overlapped planning in Subsection~\ref{sec:gc-host}, and our online and periodic planners in Subsection~\ref{sec:eco-planner}.

    \subsection{Extending SP-MoE}
    \label{sec:gc-partition}

    We integrate \eco{} on top of SP-MoE~\cite{gcmoe} rather than shared-EU kernels like MegaMoE~\cite{deepgemm} for two reasons. SP-MoE's EU split isolates online planning from GEMMs so \eco{} fits cleanly inside one MoE operator (\cref{fig:arch}): compute EUs run shared and 1-copy GEMMs at full speed while communication EUs exchange routes and plan concurrently. In contrast, MegaMoE mixes communication and compute on every EU, so sharing EUs loses HBM bandwidth (\cref{fig:bw-roofline}) and adding planning stalls GEMM tiles further.

    During each layer, attention and routing run across all EUs, after which spatial EU partitioning splits the device into two partitions that reunite on exit: \emph{EU Partition~A} (dedicated communication EUs for token dispatch and online planning) and \emph{EU Partition~B} (remaining compute EUs for expert GEMMs and output combine). Communication EUs stream pulled token tiles into SP-MoE's bounded ring buffer as compute EUs consume them.

    \subsection{\econame{}'s Dispatch}
    \label{sec:gc-roles}

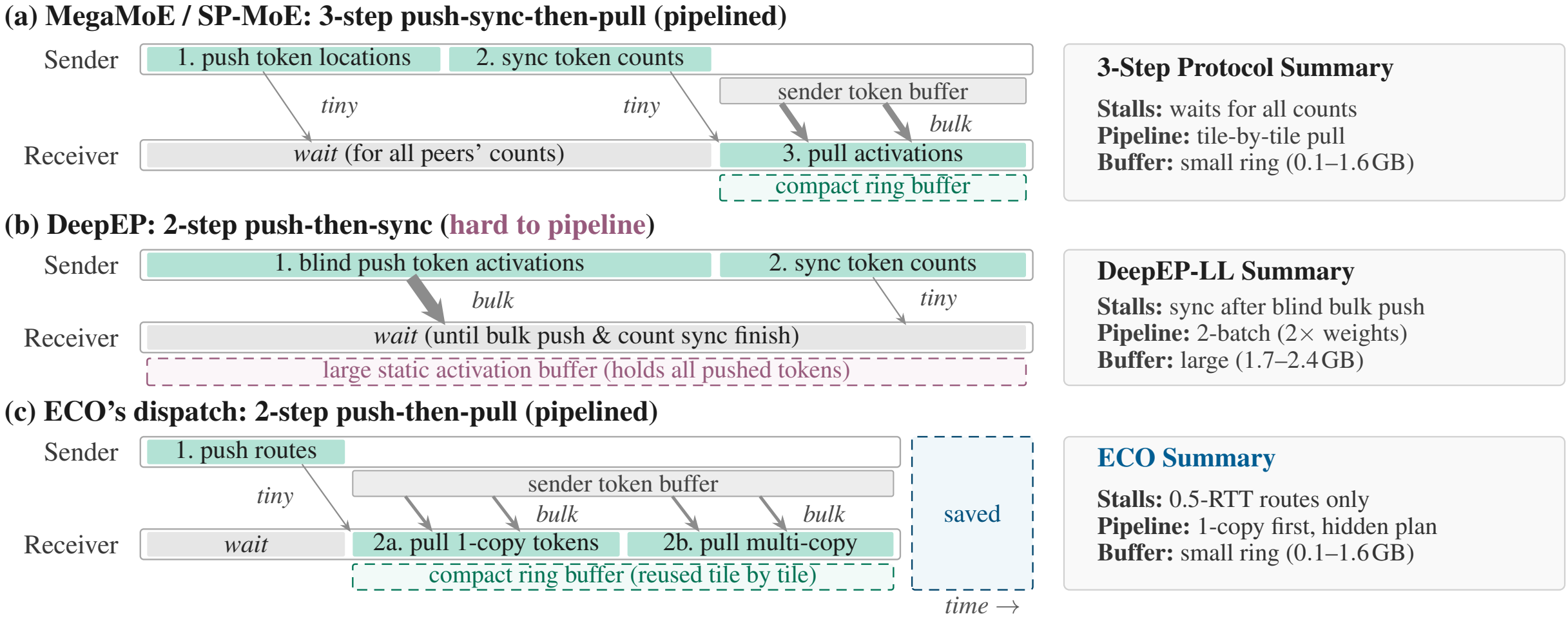
\begin{figure}[!htb]
      \centering
      \begin{tikzpicture}[font=\rmfamily\fontsize{7.45}{8.6}\selectfont, x=1cm, y=0.60cm,
          lane/.style={rounded corners=1.0pt, draw=black!34, line width=0.44pt, fill=white},
          bar/.style={rounded corners=0.6pt, draw=none},
          waitbar/.style={rounded corners=0.6pt, draw=none, fill=black!10},
          memstrip/.style={rounded corners=0.6pt, draw=black!34, fill=black!7, line width=0.38pt},
          rbufsmall/.style={rounded corners=0.7pt, densely dashed, draw=otteal!75!black, fill=otteal!5, line width=0.44pt},
          rbuflarge/.style={rounded corners=0.7pt, densely dashed, draw=otpurple!75!black, fill=otpurple!7, line width=0.46pt},
          card/.style={rounded corners=1.6pt, draw=black!18, fill=black!2.2, line width=0.42pt},
          tinyarr/.style={-{Stealth[length=1.22mm, width=0.95mm]}, draw=black!45, line width=0.42pt},
          bulkarr/.style={-{Stealth[length=1.68mm, width=1.32mm]}, draw=black!45, line width=0.92pt},
          bulkarrA/.style={-{Stealth[length=2.05mm, width=1.74mm]}, draw=black!45, line width=1.80pt},
          bulkarrB/.style={-{Stealth[length=2.55mm, width=2.45mm]}, draw=black!45, line width=3.55pt}]
        \path (0.00,-2.18) (16.18,8.25);

        % ---- (a) MegaMoE / original SP-MoE: 3-step push-sync-then-pull ----
        \node[anchor=west, font=\rmfamily\fontsize{8.45}{9.7}\selectfont\bfseries, text=black!90] at (0.00,7.92)
        {(a) MegaMoE / SP-MoE: 3-step push-sync-then-pull (pipelined)};

        \node[anchor=east, font=\rmfamily\fontsize{7.85}{9.0}\selectfont, text=black!78] at (1.42,7.22) {Sender};
        \draw[lane] (1.52,6.96) rectangle (10.68,7.48);
        \fill[bar, fill=otteal!30] (1.59,7.01) rectangle (4.60,7.43);
        \node[font=\rmfamily\fontsize{7.45}{8.6}\selectfont, text=black!88] at (3.095,7.22) {1. push token locations};
        \fill[bar, fill=otteal!30] (4.69,7.01) rectangle (7.38,7.43);
        \node[font=\rmfamily\fontsize{7.45}{8.6}\selectfont, text=black!88] at (6.035,7.22) {2. sync token counts};

        \draw[memstrip] (7.47,6.46) rectangle (10.61,6.90);
        \node[font=\rmfamily\fontsize{7.20}{8.3}\selectfont, text=black!74] at (9.04,6.68) {sender token buffer};

        \node[anchor=east, font=\rmfamily\fontsize{7.85}{9.0}\selectfont, text=black!78] at (1.42,5.58) {Receiver};
        \draw[lane] (1.52,5.32) rectangle (10.68,5.84);
        \fill[waitbar] (1.59,5.37) rectangle (7.38,5.79);
        \node[font=\rmfamily\fontsize{7.45}{8.6}\selectfont, text=black!88] at (4.485,5.58) {\textit{wait} (for all peers' counts)};
        \fill[bar, fill=otteal!30] (7.47,5.37) rectangle (10.61,5.79);
        \node[font=\rmfamily\fontsize{7.45}{8.6}\selectfont, text=black!90] at (9.04,5.58) {3. pull activations};

        \draw[rbufsmall] (7.47,4.80) rectangle (10.61,5.24);
        \node[font=\rmfamily\fontsize{7.20}{8.3}\selectfont, text=otteal!72!black] at (9.04,5.02) {compact ring buffer};

        % Card (a)
        \draw[card] (11.00,4.80) rectangle (16.14,7.48);
        \node[anchor=west, font=\rmfamily\fontsize{7.85}{9.0}\selectfont\bfseries, text=black!88] at (11.22,7.04) {3-Step Protocol Summary};
        \node[anchor=west, align=left, font=\rmfamily\fontsize{7.20}{8.3}\selectfont, text=black!76] at (11.22,5.88)
        {\textbf{Stalls:} waits for all counts\\[-0.5pt]\textbf{Pipeline:} tile-by-tile pull\\[-0.5pt]\textbf{Buffer:} small ring ($0.1\text{--}1.6\,\mathrm{GB}$)};

        % ---- (b) DeepEP: 2-step push-then-sync ----
        \node[anchor=west, font=\rmfamily\fontsize{8.45}{9.7}\selectfont\bfseries, text=black!90] at (0.00,4.35)
        {(b) DeepEP: 2-step push-then-sync ({\color{otpurple!74!black}hard to pipeline})};

        \node[anchor=east, font=\rmfamily\fontsize{7.85}{9.0}\selectfont, text=black!78] at (1.42,3.70) {Sender};
        \draw[lane] (1.52,3.44) rectangle (10.68,3.96);
        \fill[bar, fill=otteal!30] (1.59,3.49) rectangle (7.38,3.91);
        \node[font=\rmfamily\fontsize{7.45}{8.6}\selectfont, text=black!88] at (4.485,3.70) {1. blind push token activations};
        \fill[bar, fill=otteal!30] (7.47,3.49) rectangle (10.61,3.91);
        \node[font=\rmfamily\fontsize{7.45}{8.6}\selectfont, text=black!88] at (9.04,3.70) {2. sync token counts};

        \node[anchor=east, font=\rmfamily\fontsize{7.85}{9.0}\selectfont, text=black!78] at (1.42,2.46) {Receiver};
        \draw[lane] (1.52,2.20) rectangle (10.68,2.72);
        \fill[waitbar] (1.59,2.25) rectangle (10.61,2.67);
        \node[font=\rmfamily\fontsize{7.45}{8.6}\selectfont, text=black!88] at (6.10,2.46) {\textit{wait} (until bulk push \& count sync finish)};

        \draw[rbuflarge] (1.59,1.64) rectangle (10.61,2.10);
        \node[font=\rmfamily\fontsize{7.20}{8.3}\selectfont, text=otpurple!74!black] at (6.10,1.87) {large static activation buffer (holds all pushed tokens)};

        % Card (b)
        \draw[card] (11.00,1.64) rectangle (16.14,3.96);
        \node[anchor=west, font=\rmfamily\fontsize{7.85}{9.0}\selectfont\bfseries, text=black!88] at (11.22,3.56) {DeepEP-LL Summary};
        \node[anchor=west, align=left, font=\rmfamily\fontsize{7.20}{8.3}\selectfont, text=black!76] at (11.22,2.50)
        {\textbf{Stalls:} sync after blind bulk push\\[-0.5pt]\textbf{Pipeline:} 2-batch ($2\times$ weights)\\[-0.5pt]\textbf{Buffer:} large ($1.7\text{--}2.4\,\mathrm{GB}$)};

        % ---- (c) ECO's dispatch: 2-step push-then-pull ----
        \node[anchor=west, font=\rmfamily\fontsize{8.45}{9.7}\selectfont\bfseries, text=black!90] at (0.00,1.15)
        {(c) \econame{}'s dispatch: 2-step push-then-pull (pipelined)};

        \node[anchor=east, font=\rmfamily\fontsize{7.85}{9.0}\selectfont, text=black!78] at (1.42,0.50) {Sender};
        \draw[lane] (1.52,0.24) rectangle (9.32,0.76);
        \fill[bar, fill=otteal!30] (1.59,0.29) rectangle (3.62,0.71);
        \node[font=\rmfamily\fontsize{7.45}{8.6}\selectfont, text=black!88] at (2.605,0.50) {1. push routes};

        \draw[memstrip] (3.70,-0.26) rectangle (9.25,0.18);
        \node[font=\rmfamily\fontsize{7.20}{8.3}\selectfont, text=black!74] at (6.475,-0.04) {sender token buffer};

        \node[anchor=east, font=\rmfamily\fontsize{7.85}{9.0}\selectfont, text=black!78] at (1.42,-1.08) {Receiver};
        \draw[lane] (1.52,-1.34) rectangle (9.32,-0.82);
        \fill[waitbar] (1.59,-1.29) rectangle (3.62,-0.87);
        \node[font=\rmfamily\fontsize{7.45}{8.6}\selectfont\itshape, text=black!84] at (2.605,-1.08) {wait};
        \fill[bar, fill=otteal!30] (3.70,-1.29) rectangle (6.44,-0.87);
        \node[font=\rmfamily\fontsize{7.45}{8.6}\selectfont, text=black!90] at (5.07,-1.08) {2a. pull 1-copy tokens};
        \fill[bar, fill=otteal!30] (6.52,-1.29) rectangle (9.25,-0.87);
        \node[font=\rmfamily\fontsize{7.45}{8.6}\selectfont, text=black!90] at (7.885,-1.08) {2b. pull multi-copy};

        \draw[rbufsmall] (3.70,-1.86) rectangle (9.25,-1.42);
        \node[font=\rmfamily\fontsize{7.20}{8.3}\selectfont, text=otteal!72!black] at (6.475,-1.64) {compact ring buffer (reused tile by tile)};

        \draw[rounded corners=0.9pt, densely dashed, draw=otblue!60!black, fill=otblue!6, line width=0.44pt]
        (9.44,-1.86) rectangle (10.68,0.76);
        \node[font=\rmfamily\fontsize{7.45}{8.6}\selectfont, text=otblue!70!black] at (10.06,-0.55) {saved};

        \node[anchor=east, font=\rmfamily\fontsize{7.45}{8.6}\selectfont\itshape, text=black!68] at (10.68,-2.12) {time $\rightarrow$};

        % Card (c)
        \draw[card] (11.00,-1.86) rectangle (16.14,0.76);
        \node[anchor=west, font=\rmfamily\fontsize{7.85}{9.0}\selectfont\bfseries, text=otblue!82!black] at (11.22,0.36) {\econame{} Summary};
        \node[anchor=west, align=left, font=\rmfamily\fontsize{7.20}{8.3}\selectfont, text=black!80] at (11.22,-0.80)
        {\textbf{Stalls:} 0.5-RTT routes only\\[-0.5pt]\textbf{Pipeline:} 1-copy first, hidden plan\\[-0.5pt]\textbf{Buffer:} small ring ($0.1\text{--}1.6\,\mathrm{GB}$)};

        % ---- Topmost Z-layer arrows ----
        \draw[tinyarr] (2.78,7.01) -- (3.28,5.79);
        \node[anchor=west, font=\rmfamily\fontsize{7.20}{8.3}\selectfont\itshape, text=black!72] at (3.25,6.40) {tiny};
        \draw[tinyarr] (6.96,7.01) -- (7.46,5.79);
        \node[anchor=east, font=\rmfamily\fontsize{7.20}{8.3}\selectfont\itshape, text=black!72] at (6.98,6.40) {tiny};
        \draw[bulkarrA] (8.10,6.46) -- (8.38,5.79);
        \draw[bulkarrA] (9.16,6.46) -- (9.44,5.79);
        \node[anchor=west, font=\rmfamily\fontsize{7.20}{8.3}\selectfont\itshape, text=black!72] at (9.50,6.12) {bulk};

        \draw[bulkarrB] (4.30,3.49) -- (4.65,2.67);
        \node[anchor=west, font=\rmfamily\fontsize{7.20}{8.3}\selectfont\itshape, text=black!72] at (4.80,3.10) {bulk};
        \draw[tinyarr] (9.04,3.49) -- (9.38,2.67);
        \node[anchor=west, font=\rmfamily\fontsize{7.20}{8.3}\selectfont\itshape, text=black!72] at (9.40,3.10) {tiny};

        \draw[tinyarr] (3.18,0.29) -- (3.68,-0.87);
        \node[anchor=east, font=\rmfamily\fontsize{7.20}{8.3}\selectfont\itshape, text=black!72] at (3.22,-0.28) {tiny};
        \draw[bulkarr] (4.24,-0.26) -- (4.52,-0.87);
        \draw[bulkarr] (5.14,-0.26) -- (5.42,-0.87);
        \node[anchor=west, font=\rmfamily\fontsize{7.20}{8.3}\selectfont\itshape, text=black!72] at (5.46,-0.56) {bulk};
        \draw[bulkarr] (6.98,-0.26) -- (7.26,-0.87);
        \draw[bulkarr] (7.88,-0.26) -- (8.16,-0.87);
        \node[anchor=west, font=\rmfamily\fontsize{7.20}{8.3}\selectfont\itshape, text=black!72] at (8.20,-0.56) {bulk};
      \end{tikzpicture}
      \caption{\textbf{Comparison of MoE dispatch protocols.} (a)~MegaMoE and original SP-MoE use 3-step push-sync-then-pull (tiny per-token location writes and cross-device count sync before bulk activation pulls from the sender token buffer), stalling receivers until all counts arrive. (b)~DeepEP uses 2-step push-then-sync (pushing bulk token activations upfront into a large static receiver buffer followed by a tiny count sync), making tile pipelining hard and stalling receivers until count sync finishes. (c)~\eco{} uses 2-step push-then-pull: senders push tiny routes (\textbf{1}) so receivers immediately pull 1-copy tokens (\textbf{2a}) while planning whole-tile allocations locally, and then pull balanced multi-copy tokens (\textbf{2b}) from the sender token buffer into a compact ring buffer.}
      \label{fig:dispatch-cmp}
    \end{figure}

    Before any device can balance multi-copy experts online, it must learn how many tokens each peer routes to every expert, which requires at least a one-way route push (half a round trip, $0.5\text{-RTT}$) before transferring activations. Existing dispatchers miss this two-step bound in three ways (\cref{fig:dispatch-cmp}). MegaMoE and original SP-MoE use a 3-step handshake (\cref{fig:dispatch-cmp}a): senders scatter per-token locations, synchronize dispatch EUs, and update token counts across all copies including $0$-token ones, which stalls receivers until every count arrives. DeepEP~\cite{deepep} instead pushes bulk activations upfront without tile pipelining (\cref{fig:dispatch-cmp}b): its standard mode relies on host-side waits incompatible with static execution graphs, while its low-latency mode (DeepEP-LL) reserves $1.74\text{--}2.39\,\mathrm{GB/device}$ of static receive buffers, pins tokens to fixed copies, and uses two-microbatch overlap that doubles GEMM weight reads in decode, as we benchmark in Subsection~\ref{sec:eval-matrix}. A two-round-trip (2-RTT) pure pull keeps a compact ring buffer without count-sync waits, but pays one full round trip for metadata before a second for activations, exposing $\text{Bubble}$ on small batches.

    \paragraph{Asymmetric push-then-pull.}
    \eco{}'s dispatch (\cref{fig:dispatch-cmp}c) reaches this two-step bound by separating compact route metadata from large token activations. In the \emph{one-way route push}, each device broadcasts a small routing packet with its active token count (even when zero) and chosen expert IDs, letting peers reconstruct the exact global route table without extra flags. Communication EUs scan incoming packets in arrival order to avoid waiting on slow peers. In the \emph{receiver-driven activation pull}, every device runs the same deterministic online planner on that shared route table and pulls assigned token tiles in a fixed peer order: 1-copy experts pull activations immediately (dispatch~1), and multi-copy experts pull their balanced allocations (dispatch~2) into SP-MoE's bounded ring buffer.

    \begin{figure}[!htb]
      \centering
      \begin{tikzpicture}[font=\rmfamily\fontsize{7.2}{8.2}\selectfont, x=1cm, y=1cm,
          cmbox/.style={rounded corners=0.6pt, draw=otorange!85!black, fill=otorange!34, line width=0.44pt},
          shiftbox/.style={rounded corners=0.6pt, draw=black!85, fill=otorange!46, line width=0.80pt}]
        \path (0.00,-0.50) (10.80,3.84);

        % ================================================================
        % Top-Left: Input (hosted copies per device + batch token demand)
        % ================================================================
        \node[anchor=west, font=\rmfamily\fontsize{7.8}{8.8}\selectfont\bfseries, text=black!92] at (0.04,3.68)
        {Input {\normalfont\fontsize{6.9}{7.9}\selectfont(tile $M{=}64$ tokens)}};

        \foreach \g/\yy/\H in {1/3.26/{A,\, B}, 2/2.86/{B,\, C}, 3/2.46/{A,\, C}} {
          \node[anchor=west, font=\rmfamily\fontsize{7.2}{8.2}\selectfont\bfseries, text=black!84] at (0.06,\yy) {Device \g:};
          \node[anchor=west, font=\rmfamily\fontsize{7.2}{8.2}\selectfont, text=black!82] at (1.34,\yy) {hosts $\{\H\}$};
        }
        \filldraw[rounded corners=1.0pt, fill=black!4, draw=black!22, line width=0.40pt] (0.04,2.08) rectangle (4.94,2.34);
        \node[font=\rmfamily\fontsize{6.9}{7.9}\selectfont, text=black!86] at (2.49,2.21)
        {Demand: $A{=}64$ ($1$ tile), $B{=}256$ ($4$ tiles), $C{=}38$};

        % ================================================================
        % Top-Right: (a) Step 1: Assign full tiles (max = 3)
        % ================================================================
        \node[anchor=west, font=\rmfamily\fontsize{7.8}{8.8}\selectfont\bfseries, text=black!92] at (5.28,3.68)
        {(a) Step 1: Assign full tiles (max = 3)};

        \foreach \g/\yy/\H in {1/3.26/{A,B}, 2/2.86/{B,C}, 3/2.46/{A,C}} {
          \node[anchor=west, font=\rmfamily\fontsize{7.2}{8.2}\selectfont\bfseries, text=black!82] at (5.28,\yy)
          {Device \g\,{\normalfont\fontsize{6.6}{7.5}\selectfont\color{black!55}\{\H\}}};
        }
        % Device 1: A + B + B (3)
        \filldraw[cmbox] (7.38,3.115) rectangle (8.00,3.405);
        \node[font=\rmfamily\fontsize{7.2}{8.2}\selectfont\bfseries, text=black!92] at (7.69,3.26) {A};
        \filldraw[cmbox] (8.07,3.115) rectangle (8.69,3.405);
        \node[font=\rmfamily\fontsize{7.2}{8.2}\selectfont\bfseries, text=black!92] at (8.38,3.26) {B};
        \filldraw[cmbox] (8.76,3.115) rectangle (9.38,3.405);
        \node[font=\rmfamily\fontsize{7.2}{8.2}\selectfont\bfseries, text=black!92] at (9.07,3.26) {B};
        \draw[densely dashed, draw=black!48, line width=0.44pt] (9.56,2.32) -- (9.56,3.44);
        \node[anchor=west, font=\rmfamily\fontsize{7.2}{8.2}\selectfont\bfseries, text=black!90] at (9.68,3.26) {3};

        % Device 2: B + B (2)
        \filldraw[cmbox] (7.38,2.715) rectangle (8.00,3.005);
        \node[font=\rmfamily\fontsize{7.2}{8.2}\selectfont\bfseries, text=black!92] at (7.69,2.86) {B};
        \filldraw[cmbox] (8.07,2.715) rectangle (8.69,3.005);
        \node[font=\rmfamily\fontsize{7.2}{8.2}\selectfont\bfseries, text=black!92] at (8.38,2.86) {B};
        \node[anchor=west, font=\rmfamily\fontsize{7.2}{8.2}\selectfont, text=black!72] at (9.68,2.86) {2};

        % Device 3: 0 tiles (no B copy)
        \node[anchor=west, font=\rmfamily\fontsize{6.9}{7.9}\selectfont\itshape, text=black!50] at (7.38,2.46) {(no $B$ copy)};
        \node[anchor=west, font=\rmfamily\fontsize{7.2}{8.2}\selectfont, text=black!72] at (9.68,2.46) {0};
        \node[font=\rmfamily\fontsize{6.9}{7.9}\selectfont, text=black!78] at (8.22,2.21)
        {$A$ assigned first, $B$ ($4$ tiles) fits only on Devices 1--2};

        % Grid dividers
        \draw[densely dashed, draw=black!28, line width=0.46pt] (5.10,0.02) -- (5.10,3.78);
        \draw[densely dashed, draw=black!28, line width=0.46pt] (0.00,1.98) -- (10.80,1.98);

        % ================================================================
        % Bottom-Left: (b) Step 2: Rebalance tiles (max = 2)
        % ================================================================
        \node[anchor=west, font=\rmfamily\fontsize{7.8}{8.8}\selectfont\bfseries, text=black!92] at (0.04,1.76)
        {(b) Step 2: Rebalance tiles (max = 2)};

        \foreach \g/\yy/\H in {1/1.36/{A,B}, 2/0.96/{B,C}, 3/0.56/{A,C}} {
          \node[anchor=west, font=\rmfamily\fontsize{7.2}{8.2}\selectfont\bfseries, text=black!82] at (0.06,\yy)
          {Device \g\,{\normalfont\fontsize{6.6}{7.5}\selectfont\color{black!55}\{\H\}}};
        }
        % Device 1: B + B (2)
        \filldraw[cmbox] (2.12,1.215) rectangle (2.74,1.505);
        \node[font=\rmfamily\fontsize{7.2}{8.2}\selectfont\bfseries, text=black!92] at (2.43,1.36) {B};
        \filldraw[cmbox] (2.81,1.215) rectangle (3.43,1.505);
        \node[font=\rmfamily\fontsize{7.2}{8.2}\selectfont\bfseries, text=black!92] at (3.12,1.36) {B};
        \draw[densely dashed, draw=black!48, line width=0.44pt] (3.62,0.40) -- (3.62,1.54);
        \node[anchor=west, font=\rmfamily\fontsize{7.2}{8.2}\selectfont\bfseries, text=black!90] at (3.74,1.36) {2};

        % Device 2: B + B (2)
        \filldraw[cmbox] (2.12,0.815) rectangle (2.74,1.105);
        \node[font=\rmfamily\fontsize{7.2}{8.2}\selectfont\bfseries, text=black!92] at (2.43,0.96) {B};
        \filldraw[cmbox] (2.81,0.815) rectangle (3.43,1.105);
        \node[font=\rmfamily\fontsize{7.2}{8.2}\selectfont\bfseries, text=black!92] at (3.12,0.96) {B};
        \node[anchor=west, font=\rmfamily\fontsize{7.2}{8.2}\selectfont\bfseries, text=black!90] at (3.74,0.96) {2};

        % Device 3: moved A (1)
        \filldraw[shiftbox] (2.12,0.415) rectangle (2.74,0.705);
        \node[font=\rmfamily\fontsize{7.2}{8.2}\selectfont\bfseries, text=black!95] at (2.43,0.56) {A};
        \node[anchor=west, font=\rmfamily\fontsize{7.2}{8.2}\selectfont, text=black!72] at (3.74,0.56) {1};
        \draw[-{Stealth[length=1.15mm, width=0.90mm]}, draw=black!72, line width=0.45pt] (2.43,0.24) -- (2.43,0.40);
        \node[anchor=north, font=\rmfamily\fontsize{6.9}{7.9}\selectfont, text=black!84] at (2.56,0.22)
        {move $A$: Device~1 $\to$ Device~3 ($3{-}0 \ge 2$)};

        % ================================================================
        % Bottom-Right: (c) Step 3: Assign remaining tokens (all = 2)
        % ================================================================
        \node[anchor=west, font=\rmfamily\fontsize{7.8}{8.8}\selectfont\bfseries, text=black!92] at (5.28,1.76)
        {(c) Step 3: Assign remaining tokens (all = 2)};

        \foreach \g/\yy/\H in {1/1.36/{A,B}, 2/0.96/{B,C}, 3/0.56/{A,C}} {
          \node[anchor=west, font=\rmfamily\fontsize{7.2}{8.2}\selectfont\bfseries, text=black!82] at (5.28,\yy)
          {Device \g\,{\normalfont\fontsize{6.6}{7.5}\selectfont\color{black!55}\{\H\}}};
        }
        % Device 1: B + B (2)
        \filldraw[cmbox] (7.38,1.215) rectangle (8.00,1.505);
        \node[font=\rmfamily\fontsize{7.2}{8.2}\selectfont\bfseries, text=black!92] at (7.69,1.36) {B};
        \filldraw[cmbox] (8.07,1.215) rectangle (8.69,1.505);
        \node[font=\rmfamily\fontsize{7.2}{8.2}\selectfont\bfseries, text=black!92] at (8.38,1.36) {B};
        \draw[densely dashed, draw=black!48, line width=0.44pt] (8.88,0.40) -- (8.88,1.54);
        \node[anchor=west, font=\rmfamily\fontsize{7.2}{8.2}\selectfont\bfseries, text=black!90] at (9.00,1.36) {2};

        % Device 2: B + B (2)
        \filldraw[cmbox] (7.38,0.815) rectangle (8.00,1.105);
        \node[font=\rmfamily\fontsize{7.2}{8.2}\selectfont\bfseries, text=black!92] at (7.69,0.96) {B};
        \filldraw[cmbox] (8.07,0.815) rectangle (8.69,1.105);
        \node[font=\rmfamily\fontsize{7.2}{8.2}\selectfont\bfseries, text=black!92] at (8.38,0.96) {B};
        \node[anchor=west, font=\rmfamily\fontsize{7.2}{8.2}\selectfont\bfseries, text=black!90] at (9.00,0.96) {2};

        % Device 3: A + [C: 38 + pad] (2)
        \filldraw[cmbox] (7.38,0.415) rectangle (8.00,0.705);
        \node[font=\rmfamily\fontsize{7.2}{8.2}\selectfont\bfseries, text=black!92] at (7.69,0.56) {A};
        \begin{scope}
          \clip[rounded corners=0.6pt] (8.07,0.415) rectangle (8.69,0.705);
          \fill[otorange!34] (8.07,0.415) rectangle (8.44,0.705);
          \fill[black!11]    (8.44,0.415) rectangle (8.69,0.705);
        \end{scope}
        \draw[rounded corners=0.6pt, draw=otorange!85!black, line width=0.44pt] (8.07,0.415) rectangle (8.69,0.705);
        \draw[densely dashed, draw=black!42, line width=0.36pt] (8.44,0.415) -- (8.44,0.705);
        \node[font=\rmfamily\fontsize{7.2}{8.2}\selectfont\bfseries, text=black!92] at (8.255,0.56) {C};
        \node[anchor=west, font=\rmfamily\fontsize{7.2}{8.2}\selectfont\bfseries, text=black!90] at (9.00,0.56) {2};
        \draw[-{Stealth[length=1.15mm, width=0.90mm]}, draw=black!65, line width=0.45pt] (8.38,0.24) -- (8.38,0.40);
        \node[anchor=north, font=\rmfamily\fontsize{6.9}{7.9}\selectfont, text=black!84] at (8.18,0.22)
        {remaining $C$ ($38$ tok + pad), unused copies idle};

        % ---- Clean bottom hairline + centered 2-item legend ----
        \draw[draw=black!16, line width=0.42pt] (0.00,-0.12) -- (10.80,-0.12);
        \filldraw[cmbox] (1.05,-0.43) rectangle (1.43,-0.25);
        \node[anchor=west, font=\rmfamily\fontsize{6.9}{7.9}\selectfont, text=black!84] at (1.53,-0.34) {full multi-copy tile ($64$ tok)};
        \begin{scope}
          \clip[rounded corners=0.6pt] (5.05,-0.43) rectangle (5.43,-0.25);
          \fill[otorange!34] (5.05,-0.43) rectangle (5.28,-0.25);
          \fill[black!11]    (5.28,-0.43) rectangle (5.43,-0.25);
        \end{scope}
        \draw[rounded corners=0.6pt, draw=otorange!85!black, line width=0.44pt] (5.05,-0.43) rectangle (5.43,-0.25);
        \draw[densely dashed, draw=black!42, line width=0.36pt] (5.28,-0.43) -- (5.28,-0.25);
        \node[anchor=west, font=\rmfamily\fontsize{6.9}{7.9}\selectfont, text=black!84] at (5.53,-0.34) {partial multi-copy tile ($<64$ tok + pad)};
      \end{tikzpicture}
      \caption{\textbf{Walkthrough of \eco{}'s three-step online tile planner (\cref{alg:eco}) across three devices.} Two-copy experts $\{A,B,C\}$ receive $A{=}64$ ($1$ tile), $B{=}256$ ($4$ tiles), and $C{=}38$ tokens (equal 1-copy base tiles are omitted for clarity, while in execution $\id{tiles}[g]$ starts from device~$g$'s 1-copy tile count). (a)~Step~1 assigns full $64$-token tiles greedily ($A$ on Device~1, then four tiles of $B$ across Devices~1--2), leaving max $3$ tiles. (b)~Step~2 rebalances by moving $A$ from Device~1 to Device~3 ($3{-}0 \ge 2$), lowering the max to $2$. (c)~Step~3 assigns remaining tokens of $C$ undivided onto lightest host Device~3 so all devices run $2$ tiles while unused copies ($A$ on Device~1, $C$ on Device~2) stay idle.}
      \label{fig:placement}
    \end{figure}
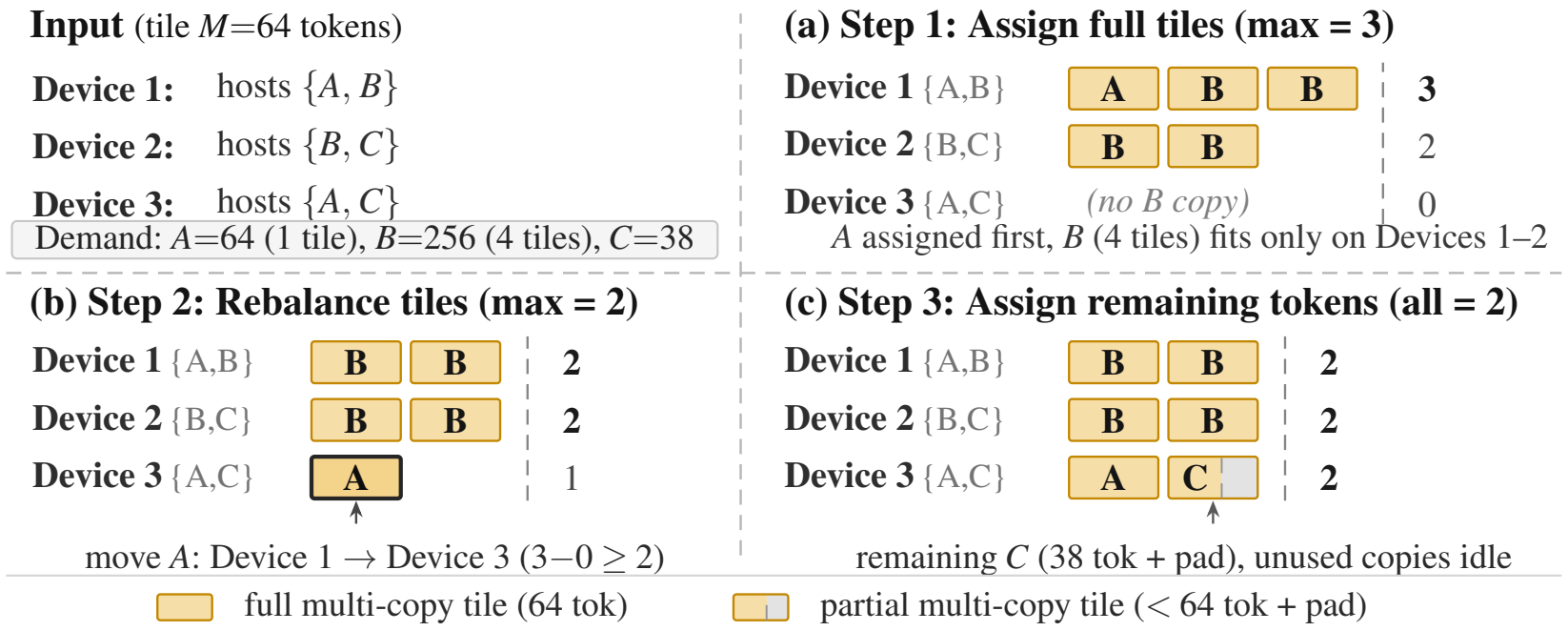

    \subsection{Online Planning with Zero Critical-Path Overhead}
    \label{sec:gc-host}

    If compute EUs wait for a planner before starting GEMMs, the delay turns directly into $\text{Bubble}$. \eco{} avoids this wait because the shared expert is local and every 1-copy expert stays on one fixed device, so only multi-copy experts require online placement. Ordering all 1-copy experts ahead of multi-copy experts runs GEMM execution as two \emph{back-to-back GEMM stages} inside one persistent loop (\cref{fig:arch}b). Compute EUs run the shared expert immediately and continue straight into 1-copy experts (GEMM~1) at full HBM bandwidth once routes arrive. Meanwhile, communication EUs pull 1-copy token activations (dispatch~1) while one communication EU computes the multi-copy token plan, finishing well before GEMM~1 ends.

    Once the plan is ready, planning threads rejoin activation pulling with no barrier and stream assigned multi-copy tiles (dispatch~2) into the ring buffer. By the time compute EUs finish the last tile of GEMM~1, the first tile of GEMM~2 is already waiting, so execution continues straight into GEMM~2 with no pause and no extra kernel launch. Any multi-copy expert assigned zero tokens is marked inactive, so compute EUs skip both its weight read during GEMM~2 and its output reduction during combine.

    \subsection{Tile-Aware Online Planner}
    \label{sec:eco-placement}
    \label{sec:eco-planner}

    Because each extra $M$-token tile on the busiest device directly extends critical-path GEMM time, \Cref{alg:eco} lowers peak per-device tiles in three steps while leaving unused copies idle (\cref{fig:placement}). Starting from each device's fixed 1-copy tile count $\id{tiles}[g]$, Step~1 assigns each multi-copy expert's full $M$-token tiles to its lightest host devices (lines~2--5, \cref{fig:placement}a), breaking ties by reusing an already-active copy to avoid extra weight reads. Step~2 repeatedly moves full tiles off the busiest device $\id{src}$ to any target device $\id{dst}$ with at least two fewer tiles (lines~6--13, \cref{fig:placement}b), either directly to another host of that expert or through one intermediate device~$m$. Step~3 assigns each expert's remaining ($<\!M$) tokens undivided to its lightest host device (lines~14--16, \cref{fig:placement}c), leaving $0$-token copies idle with no weight read. Because experts and $\id{hosts}[e]$ follow fixed orders, every device computes the exact same plan locally.

    \begin{figure}[!htb]
      \centering
      \begin{minipage}{0.86\textwidth}
        \captionsetup{type=algorithm}
        \hrule height 0.9pt
        \vspace{3pt}
        \caption{\eco{} online tile planner}
        \label{alg:eco}
        \vspace{-2pt}
        \hrule height 0.45pt
        \setcounter{orcaline}{0}%
        \begingroup\fontsize{9.2}{11.3}\selectfont\lineskiplimit=-8pt\parindent=0pt\parskip=0pt
        \vspace{4pt}
        {\parindent=1.85em\hangindent=1.85em\lineskiplimit=0pt\rightskip=0pt plus 1fill
        \textbf{Input: }token counts $\id{tokens}[e]$ and host devices $\id{hosts}[e]$ per multi-copy expert $e$; tile size $M$; initial 1-copy tile counts $\id{tiles}[g]$\par\vspace{1.5pt}
        \textbf{Output: }per-copy token assignment $\id{assign}[e,\, g]$ ($0$ leaves copy idle)\par\vspace{3pt}}
        \orcaln $\id{assign}[e,\, g] \leftarrow 0$ \kw{for each} multi-copy expert $e$ and device $g$\par
        \orcastep{Step 1: Assign full $M$-token tiles to lightest host devices}
        \orcaln \kw{for each} multi-copy expert $e$ \kw{do}\par
        \orcaln\orcabar \kw{while} $\id{tokens}[e] \ge M$ \kw{do}\par
        \orcaln\orcabar\orcabar $g \leftarrow \text{device in } \id{hosts}[e] \text{ with min } \id{tiles}[g]$ \textcolor{black!58}{\textit{(ties: reuse active copy)}}\par
        \orcaln\orcabar\orcabar $\id{assign}[e,\, g] \mathrel{+}= M$;\; $\id{tiles}[g] \mathrel{+}= 1$;\; $\id{tokens}[e] \mathrel{-}= M$\par
        \orcastep{Step 2: Rebalance full tiles off the busiest device}
        \orcaln \kw{while true do}\par
        \orcaln\orcabar $\id{src} \leftarrow \text{device with max } \id{tiles}[g]$\par
        \orcaln\orcabar $\id{targets} \leftarrow \text{devices } g \text{ with } \id{tiles}[g] \le \id{tiles}[\id{src}] - 2$\par
        \orcaln\orcabar \kw{if} some $\id{dst} \in \id{targets}$ hosts $e$ with $\id{assign}[e,\, \id{src}] \ge M$ \kw{then}\par
        \orcaln\orcabar\orcabar move $M$ tokens of $e$ from $\id{src}$ to $\id{dst}$\par
        \orcaln\orcabar \kw{else if} can move full tiles $e_1$ ($\id{src}{\to}m$) and $e_2$ ($m{\to}\id{dst} \in \id{targets}$) \kw{then}\par
        \orcaln\orcabar\orcabar move $M$ tokens of $e_1$ ($\id{src} \to m$) and $e_2$ ($m \to \id{dst}$)\par
        \orcaln\orcabar \kw{else break}\par
        \orcastep{Step 3: Assign remaining ($<\!M$) tokens without splitting}
        \orcaln \kw{for each} multi-copy expert $e$ \kw{with} $0 < \id{tokens}[e] < M$ \kw{do}\par
        \orcaln\orcabar $g \leftarrow \text{device in } \id{hosts}[e] \text{ with min } \id{tiles}[g]$ \textcolor{black!58}{\textit{(ties: reuse active copy)}}\par
        \orcaln\orcabar $\id{assign}[e,\, g] \mathrel{+}= \id{tokens}[e]$;\; $\id{tiles}[g] \mathrel{+}= 1$\par
        \orcaln \kw{return} $\id{assign}$\par
        \vspace{4pt}
        \endgroup
        \hrule height 0.9pt
      \end{minipage}
    \end{figure}

    \paragraph{Periodic copy placement.}
    Like EPLB, \eco{} refreshes expert copy placement every few minutes from recent token counts, but uses its own tile-aware background procedure (\cref{alg:placement}). Placing 1-copy experts first (lines~3--5) orders 1-copy slots ahead of multi-copy slots and balances GEMM~1 across devices, while spreading multi-copy experts across devices with fewest shared hot experts (lines~6--9) creates relay paths for Step~2 of \cref{alg:eco} (\cref{fig:placement}b). Changed weights copy asynchronously over high-speed interconnect symmetric memory~\cite{symm-mem} before swapping pointers between steps.

    \begin{figure}[!htb]
      \centering
      \begin{minipage}{0.86\textwidth}
        \captionsetup{type=algorithm}
        \hrule height 0.9pt
        \vspace{3pt}
        \caption{\eco{} periodic copy placement (background)}
        \label{alg:placement}
        \vspace{-2pt}
        \hrule height 0.45pt
        \setcounter{orcaline}{0}%
        \begingroup\fontsize{9.2}{11.3}\selectfont\lineskiplimit=-8pt\parindent=0pt\parskip=0pt
        \vspace{4pt}
        {\parindent=1.85em\hangindent=1.85em\lineskiplimit=0pt\rightskip=0pt plus 1fill
        \textbf{Input: }recent token counts $\id{demand}[e]$, tile size $M$, extra copy budget\par\vspace{3pt}}
        \orcaln choose $\id{copies}[e] \ge 1$ from $\id{demand}[e]$ within the copy budget\par
        \orcaln $\id{load}[g] \leftarrow 0$;\; $\id{layout}[g] \leftarrow [\,]$ \kw{for all} devices $g$\par
        \orcastep{Step 1: place 1-copy experts first so GEMM 1 starts balanced}
        \orcaln \kw{foreach} 1-copy expert $e$ (hottest first) \kw{do}\par
        \orcaln\orcabar $g \leftarrow$ device with smallest $\id{load}[g]$\par
        \orcaln\orcabar append $e$ to $\id{layout}[g]$;\; $\id{load}[g] \mathrel{+}= \text{tiles}(\id{demand}[e],\, M)$\par
        \orcastep{Step 2: spread multi-copy experts across distinct devices}
        \orcaln \kw{foreach} multi-copy expert $e$ (hottest first) \kw{do}\par
        \orcaln\orcabar \kw{repeat} $\id{copies}[e]$ times\par
        \orcaln\orcabar\orcabar $g \leftarrow$ device without $e$, fewest shared hot experts \textcolor{black!58}{\textit{(ties: min $\id{load}$)}}\par
        \orcaln\orcabar\orcabar append $e$ to $\id{layout}[g]$;\; $\id{load}[g] \mathrel{+}= \text{tiles}(\id{demand}[e] / \id{copies}[e],\, M)$\par
        \orcastep{Step 3: update weights in background without stalling decode}
        \orcaln copy changed weights asynchronously and swap pointers between steps\par
        \orcaln \kw{return} $\id{layout}$\par
        \vspace{4pt}
        \endgroup
        \hrule height 0.9pt
      \end{minipage}
    \end{figure}

    %-------------------------------------------------------------------------------
    \section{Implementation}
    \label{sec:impl}
    %-------------------------------------------------------------------------------

    \begin{figure}[!htb]
      \centering
      \begin{tikzpicture}
        \pgfplotsset{
          gcpanel/.style={
            scale only axis,
            width=0.215\textwidth, height=0.76in, log basis x=2,
            axis lines=box,
            axis line style={draw=black!75, line width=0.52pt},
            tick align=inside, tick style={draw=black!65, line width=0.42pt},
            tick label style={font=\rmfamily\fontsize{7.8}{8.9}\selectfont, text=black!85},
            label style={font=\rmfamily\fontsize{8.2}{9.4}\selectfont, text=black!90},
            grid=both,
            grid style={densely dashed, line width=0.32pt, draw=black!16},
            xmin=13, xmax=155,
            xtick={16,32,64,128}, xticklabels={16,32,64,128}
          },
          megabase/.style={color=otpurple!52, densely dotted, line width=1.00pt, mark=square*, mark options={solid}, mark size=1.35pt},
          megaeplb/.style={color=otpurple!88!black, densely dashdotted, line width=1.15pt, mark=triangle*, mark options={solid}, mark size=1.60pt},
          gcbase/.style={color=otblue!48, densely dotted, line width=1.00pt, mark=square, mark options={solid, line width=0.75pt, fill=white}, mark size=1.35pt},
          gceplb/.style={color=otblue!88!black, dashed, line width=1.15pt, mark=triangle*, mark options={solid}, mark size=1.60pt},
          ecoline/.style={color=otorange!88!red!90!black, solid, line width=1.60pt, mark=*, mark size=1.65pt},
          gcgreedy/.style={color=black!88, densely dashed, line width=1.05pt, mark=none}
        }
        % Row 1: (a) GLM-5.3 EP8, (b) GLM-5.3 EP16, (c) GLM-5.3 EP32
        \begin{semilogxaxis}[
            gcpanel, name=p1,
            xticklabels=\empty,
            ymin=76, ymax=208, ytick={80,120,160,200},
            ylabel={Layer latency ($\mu$s)}, ylabel style={yshift=1pt}
          ]
          \addplot[megabase] coordinates {(16,109.01) (32,141.61) (64,151.83) (128,170.98)};
          \addplot[megaeplb] coordinates {(16,109.96) (32,131.30) (64,141.25) (128,157.49)};
          \addplot[gcbase]   coordinates {(16,93.28) (32,122.84) (64,137.01) (128,200.21)};
          \addplot[gceplb]   coordinates {(16,92.49) (32,112.44) (64,129.18) (128,174.57)};
          \addplot[ecoline]   coordinates {(16,81.66) (32,94.27) (64,106.21) (128,132.23)};
          \addplot[gcgreedy] coordinates {(16,81.03) (32,93.32) (64,105.18) (128,130.10)};
        \end{semilogxaxis}
        \node[anchor=south west, yshift=2.5pt, font=\rmfamily\fontsize{7.5}{8.6}\selectfont\bfseries, text=black!90] at (p1.north west) {(a) GLM-5.3, EP8};

        \begin{semilogxaxis}[
            gcpanel, name=p2, at={(p1.east)}, anchor=west, xshift=0.96cm,
            xticklabels=\empty,
            ymin=58, ymax=156, ytick={60,90,120,150},
            legend style={
              at={(0.5,1.28)}, anchor=south, legend columns=6,
              legend cell align={left},
              draw=none, fill=none, inner sep=0pt,
              font=\rmfamily\fontsize{7.8}{8.9}\selectfont,
            /tikz/every even column/.append style={column sep=4.5pt}}
          ]
          \addplot[megabase] coordinates {(16,100.31) (32,109.01) (64,119.62) (128,148.89)};
          \addplot[megaeplb] coordinates {(16,90.05) (32,96.27) (64,103.70) (128,117.85)};
          \addplot[gcbase]   coordinates {(16,89.91) (32,97.47) (64,110.22) (128,144.92)};
          \addplot[gceplb]   coordinates {(16,74.41) (32,80.58) (64,88.11) (128,104.04)};
          \addplot[ecoline]   coordinates {(16,64.45) (32,69.93) (64,79.52) (128,101.59)};
          \addplot[gcgreedy] coordinates {(16,64.67) (32,69.04) (64,79.22) (128,101.42)};
          \legend{MegaMoE, MegaMoE + EPLB, SP-MoE, SP-MoE + EPLB, \sysname, SP-MoE + Greedy Oracle}
        \end{semilogxaxis}
        \node[anchor=south west, yshift=2.5pt, font=\rmfamily\fontsize{7.5}{8.6}\selectfont\bfseries, text=black!90] at (p2.north west) {(b) GLM-5.3, EP16};

        \begin{semilogxaxis}[
            gcpanel, name=p3, at={(p2.east)}, anchor=west, xshift=0.96cm,
            xticklabels=\empty,
            ymin=48, ymax=180, ytick={50,90,130,170}
          ]
          \addplot[megabase] coordinates {(16,86.41) (32,95.17) (64,114.09) (128,173.69)};
          \addplot[megaeplb] coordinates {(16,76.86) (32,80.46) (64,91.58) (128,104.85)};
          \addplot[gcbase]   coordinates {(16,76.05) (32,89.47) (64,109.30) (128,173.58)};
          \addplot[gceplb]   coordinates {(16,61.55) (32,65.02) (64,78.15) (128,94.20)};
          \addplot[ecoline]   coordinates {(16,57.26) (32,62.95) (64,70.23) (128,92.46)};
          \addplot[gcgreedy] coordinates {(16,53.03) (32,59.62) (64,67.88) (128,91.95)};
        \end{semilogxaxis}
        \node[anchor=south west, yshift=2.5pt, font=\rmfamily\fontsize{7.5}{8.6}\selectfont\bfseries, text=black!90] at (p3.north west) {(c) GLM-5.3, EP32};

        % Row 2: (d) DeepSeek-V4.1-Flash EP8, (e) EP16, (f) EP32
        \begin{semilogxaxis}[
            gcpanel, name=p4, at={(p1.south)}, anchor=north, yshift=-0.78cm,
            ymin=90, ymax=198, ytick={90,125,160,195},
            xlabel={Tokens / device $T$}, xlabel style={yshift=-2pt},
            ylabel={Layer latency ($\mu$s)}, ylabel style={yshift=1pt}
          ]
          \addplot[megabase] coordinates {(16,125.24) (32,143.26) (64,175.40) (128,190.47)};
          \addplot[megaeplb] coordinates {(16,128.15) (32,147.11) (64,172.06) (128,188.93)};
          \addplot[gcbase]   coordinates {(16,109.68) (32,128.78) (64,159.50) (128,175.98)};
          \addplot[gceplb]   coordinates {(16,109.42) (32,129.00) (64,153.34) (128,175.34)};
          \addplot[ecoline]   coordinates {(16,98.39) (32,116.38) (64,133.37) (128,150.82)};
          \addplot[gcgreedy] coordinates {(16,97.89) (32,116.09) (64,132.44) (128,149.59)};
        \end{semilogxaxis}
        \node[anchor=south west, yshift=2.5pt, font=\rmfamily\fontsize{7.4}{8.5}\selectfont\bfseries, text=black!90] at (p4.north west) {(d) DeepSeek-V4.1-Flash, EP8};

        \begin{semilogxaxis}[
            gcpanel, name=p5, at={(p4.east)}, anchor=west, xshift=0.96cm,
            ymin=70, ymax=142, ytick={70,93,116,139},
            xlabel={Tokens / device $T$}, xlabel style={yshift=-2pt}
          ]
          \addplot[megabase] coordinates {(16,97.54) (32,112.96) (64,120.17) (128,134.68)};
          \addplot[megaeplb] coordinates {(16,102.87) (32,113.46) (64,120.87) (128,130.79)};
          \addplot[gcbase]   coordinates {(16,85.04) (32,106.46) (64,111.02) (128,123.53)};
          \addplot[gceplb]   coordinates {(16,84.84) (32,97.37) (64,102.19) (128,112.24)};
          \addplot[ecoline]   coordinates {(16,75.80) (32,83.86) (64,90.38) (128,102.56)};
          \addplot[gcgreedy] coordinates {(16,75.62) (32,84.52) (64,90.10) (128,103.32)};
        \end{semilogxaxis}
        \node[anchor=south west, yshift=2.5pt, font=\rmfamily\fontsize{7.4}{8.5}\selectfont\bfseries, text=black!90] at (p5.north west) {(e) DeepSeek-V4.1-Flash, EP16};

        \begin{semilogxaxis}[
            gcpanel, name=p6, at={(p5.east)}, anchor=west, xshift=0.96cm,
            ymin=56, ymax=128, ytick={60,80,100,120},
            xlabel={Tokens / device $T$}, xlabel style={yshift=-2pt}
          ]
          \addplot[megabase] coordinates {(16,86.36) (32,91.95) (64,100.99) (128,121.99)};
          \addplot[megaeplb] coordinates {(16,84.95) (32,87.75) (64,92.97) (128,106.41)};
          \addplot[gcbase]   coordinates {(16,76.31) (32,80.95) (64,90.97) (128,112.34)};
          \addplot[gceplb]   coordinates {(16,68.68) (32,71.51) (64,75.46) (128,93.58)};
          \addplot[ecoline]   coordinates {(16,60.26) (32,63.88) (64,68.94) (128,81.87)};
          \addplot[gcgreedy] coordinates {(16,60.75) (32,64.63) (64,69.03) (128,82.18)};
        \end{semilogxaxis}
        \node[anchor=south west, yshift=2.5pt, font=\rmfamily\fontsize{7.4}{8.5}\selectfont\bfseries, text=black!90] at (p6.north west) {(f) DeepSeek-V4.1-Flash, EP32};
      \end{tikzpicture}
      \caption{\textbf{Single-layer MoE decode latency across both models and EP8--EP32.} Latency across $T{\in}\{16,32,64,128\}$ with $+2$ extra copies/device. Greedy Oracle precomputes per-step greedy tile plans on the CPU at zero runtime cost.}
      \label{fig:layer}
    \end{figure}
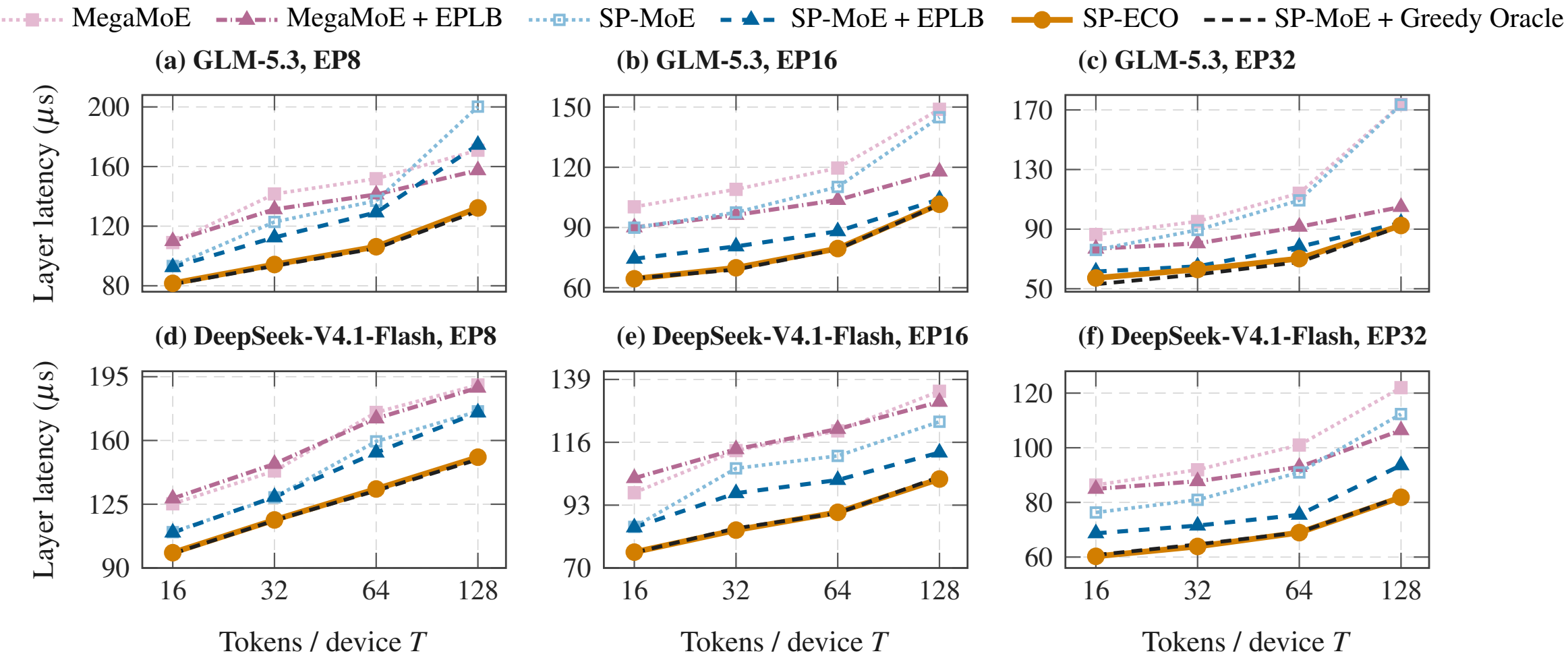

We implement \eco{} on open-source SP-MoE~\cite{gcmoe} ($7.8\mathrm{K}$ lines of C++ accelerator kernel templates) in $1.7\mathrm{K}$ lines of device kernel C++ and $290$ lines of Python as a drop-in operator for vLLM~\cite{vllm}, SGLang~\cite{sglang}, and RTP-LLM~\cite{rtpllm}. Preserving the single-operator signature (token activations $x$ and routed indices \texttt{topk\_idx}, with no helper kernels) enables direct deployment in multi-node engines. To fit sub-$100\,\mu$s budgets, \eco{} packs placement bitmasks under $16\,\mathrm{KB}$ per EU, compresses routes to $2\,\mathrm{B}$, orders expert IDs for topology locality, and alternates two route buffers across layers.

    Engines capture one static execution graph per batch size $T\in\{16,32,64,128\}$ and pad smaller batches with masked dummy tokens skipped via the route header's active count. Standalone EU-partition switching costs under $0.9\,\mu$s/layer, but when we initially nested per-layer EU-partitioned subgraphs inside SGLang's (\texttt{v0.5.23}) $1{,}000{+}$-node execution graph, driver fences against DeepSeek-V4.1-Flash's parallel residual stream (mHC~\cite{dsv41flash}) blocked dependent-launch execution overlap and added $413\,\mu$s of step-wide gaps. On 32-device multi-node high-speed interconnect clusters, we instead flatten dispatch, GEMM, and combine into SGLang's top-level execution graph with launch-order and dependent-launch edges, keeping the dedicated communication-and-compute EU split ($\sim\!10\%$/$90\%$) while fusing input quantization and passing logical expert IDs directly to hold step-wide gaps to $40\text{--}44\,\mu$s. Adding $+2$ extra copies/device uses $1.50\,\mathrm{GB/device}$ on DeepSeek-V4.1-Flash and $3.01\,\mathrm{GB/device}$ on GLM-5.3 ($<2\%$ of device HBM), and background updates finish in $5.3\,\mathrm{ms}$ (GLM-5.3 EP8) and $8.9\,\mathrm{ms}$ (DeepSeek-V4.1-Flash EP16) before swapping pointers with zero median spike.

    %-------------------------------------------------------------------------------
    \section{Evaluation}
    \label{sec:eval}
    %-------------------------------------------------------------------------------

    We evaluate \sys{} across controlled single-layer decode latency, live SGLang end-to-end serving, whole-tile load balance, online planning overhead, and few-experts-per-device regimes. Every \sys{} run matches reference outputs bitwise ($\max|\mathrm{diff}|{=}0.0$).

    \subsection{Experimental Setup}
    \label{sec:eval-setup}

    \begin{table}[!htb]
      \centering\fontsize{7.8}{9.6}\selectfont
      \setlength{\tabcolsep}{0pt}
      \caption{\textbf{Mean layer latency ($\mu$s) across $T{\in}\{16,32,64,128\}$ for both models and EP8--EP32 ($+2$ extra copies/device).} Columns compare MegaMoE baselines (including end-to-end +EPLB, denoted E2E, with EPLB's extra $1.0\text{--}3.7\,\mu$s token-remapping kernel), SP-MoE variants, \sys{}'s latency reductions, and two precomputed CPU oracles with zero runtime planning cost. \sys{} outperforms every deployable baseline across all 24 settings.}
      \label{tab:summary}
      \begin{tabular*}{\textwidth}{@{\extracolsep{\fill}}lcrrrrrrrrrrr@{}}
        \toprule
        & & \multicolumn{3}{c}{MegaMoE ($\mu$s)} & \multicolumn{4}{c}{SP-MoE \& \sysname{} ($\mu$s)} & \multicolumn{2}{c}{\sysname{} Reduction} & \multicolumn{2}{c}{Oracles ($\mu$s)} \\
        \cmidrule(lr){3-5}\cmidrule(lr){6-9}\cmidrule(lr){10-11}\cmidrule(lr){12-13}
        Model \& EP & Exp./dev. & 1-copy & +EPLB & \shortstack[r]{+EPLB\\(E2E)} & 1-copy & +EPLB & \shortstack[r]{\econame{}\\disp.} & \sysname & \shortstack[r]{vs.\ Mega\\+EPLB} & \shortstack[r]{vs.\ SP\\+EPLB} & \shortstack[r]{Greedy\\Oracle} & \shortstack[r]{Exact\\MIP} \\
        \midrule
        GLM-5.3, EP8             & 32 & 143.4 & 135.0 & 138.1 & 138.3 & 127.2 & 116.0 & \textbf{103.6} & $-23.3\%$ & $-18.5\%$ & 102.4 & 101.7 \\
        GLM-5.3, EP16            & 16 & 119.5 & 102.0 & 104.9 & 110.6 &  86.8 &  86.1 &  \textbf{78.9} & $-22.7\%$ &  $-9.1\%$ &  78.6 &  77.3 \\
        GLM-5.3, EP32            &  8 & 117.3 &  88.4 &  91.3 & 112.1 &  74.7 &  74.3 &  \textbf{70.7} & $-20.0\%$ &  $-5.4\%$ &  68.1 &  67.7 \\
        DeepSeek-V4.1-Flash, EP8 & 48 & 158.6 & 159.1 & 162.1 & 143.5 & 141.8 & 139.2 & \textbf{124.7} & $-21.6\%$ & $-12.0\%$ & 124.0 & 123.5 \\
        DeepSeek-V4.1-Flash, EP16& 24 & 116.3 & 117.0 & 118.4 & 106.5 &  99.2 &  98.6 &  \textbf{88.2} & $-24.7\%$ & $-11.1\%$ &  88.4 &  87.8 \\
        DeepSeek-V4.1-Flash, EP32& 12 & 100.3 &  93.0 &  95.2 &  90.1 &  77.3 &  77.6 &  \textbf{68.7} & $-26.1\%$ & $-11.1\%$ &  69.2 &  68.4 \\
        \bottomrule
      \end{tabular*}
    \end{table}

    Controlled single-layer experiments run on a 32-device multi-node high-speed interconnect cluster with high-bandwidth memory (HBM). MegaMoE and DeepEP-LL occupy all EUs on each device, whereas SP-MoE and \sys{} isolate a lightweight communication partition ($C$ EUs, $\sim\!5\%$ at EP8 and $\sim\!10\%$ at EP16/EP32) from the remaining compute EUs ($N{-}C$). We replay production traces from DeepSeek-V4.1-Flash ($1{,}500$ requests) and GLM-5.3 across $T\in\{16,32,64,128\}$ and $T{=}256$, fitting periodic placement on the first half and evaluating held-out steps. Running nine modes back-to-back in one worker across $16$ held-out steps, we report the step mean of the slowest device's median execution-graph latency: 1-copy MegaMoE~\cite{deepgemm}, MegaMoE + EPLB (kernel-only and E2E with EPLB's $1.0\text{--}3.7\,\mu$s token-remapping kernel~\cite{deepep,gcmoe}), 1-copy SP-MoE~\cite{gcmoe}, SP-MoE + EPLB, \eco{} dispatch (push-then-pull on static EPLB), \sys{} (full \eco{} on SP-MoE), and two zero-cost offline CPU oracles: \emph{Greedy Oracle} (\cref{alg:eco} on CPU) and \emph{Exact MIP} (a mixed-integer program minimizing peak per-device tiles).

    Full-model end-to-end serving runs in SGLang (\texttt{v0.5.23}) with FP8 KV caches and prefix KV caching disabled on the 32-device multi-node high-speed interconnect cluster (32-way data-parallel attention and expert parallelism \texttt{DP32+EP32}) serving 40-layer DeepSeek-V4.1-Flash ($+2$ extra copies/device, $448$ total expert copies across 32 devices vs.\ $384$ in 1-copy mode). Placement is fitted on the first half of a $3{,}025$-prompt production trace ($12.8\times$ mean and $35.4\times$ peak expert skew) and evaluated on held-out prompts.

    \subsection{Layer Latency and Ablation}
    \label{sec:eval-matrix}

    Across all 24 settings (\cref{fig:layer,tab:summary}), \sys{} beats every deployable baseline. It cuts MoE layer latency by $11.8\text{--}29.1\%$ over MegaMoE + EPLB ($14.1\text{--}30.7\%$ end-to-end), $1.8\text{--}24.2\%$ over SP-MoE + EPLB, and $1.2\text{--}15.8\%$ over \eco{} dispatch. Even at $T{=}256$ on DeepSeek-V4.1-Flash EP8 and EP16, where larger batches fill tiles more evenly, \sys{} remains $13.5\text{--}14.7\%$ faster than MegaMoE + EPLB.

    \begin{table}[!htb]
      \centering\fontsize{9.2}{11.2}\selectfont
      \setlength{\tabcolsep}{18pt}
      \caption{\textbf{Incremental optimization attribution on DeepSeek-V4.1-Flash EP32 at $T{=}128$ ($\mu$s, $+2$ extra copies/device).} Rows isolate spatial EU partitioning, \eco{}'s push-then-pull dispatch, and tile-aware online planning with co-designed placement.}
      \label{tab:waterfall}
      \begin{tabular}{lrr}
        \toprule
        Cumulative Configuration ($T{=}128$) & DeepSeek-V4.1-Flash EP32 ($\mu$s) & Step $\Delta$ ($\mu$s) \\
        \midrule
        1. MegaMoE + EPLB (E2E)                          & 109.9 &         \\
        2. $+$ EU isolation (SP-MoE + EPLB)              &  93.6 & $-16.3$ \\
        3. $+$ \eco{}'s dispatch (on EPLB)               &  91.3 &  $-2.3$ \\
        4. $+$ Planning \& placement (\sysname) & \textbf{81.9} &  $-9.4$ \\
        \midrule
        Reduction vs.\ MegaMoE + EPLB (E2E)              & $-25.5\%$ & $-28.0$ \\
        Reference: Greedy Oracle                         &  82.2 &         \\
        Lower bound: Exact MIP                           &  81.5 &         \\
        \bottomrule
      \end{tabular}
    \end{table}

    \Cref{tab:waterfall} breaks down the speedup on DeepSeek-V4.1-Flash EP32 at $T{=}128$. Isolating communication and compute EUs reduces latency by $16.3\,\mu$s ($109.9$ to $93.6\,\mu$s) by removing thread group contention. Switching to push-then-pull on the same EPLB layout saves another $2.3\,\mu$s ($91.3\,\mu$s), and up to $36.7\,\mu$s at EP8 where a narrow ($\sim\!5\%$) communication partition otherwise starves. At $T\le 64$ on EP32, the $\sim\!10\%$ communication partition ($C{<}32$ EUs) scans $32$ peer headers in two waves, adding $0.9\text{--}1.4\,\mu$s on static EPLB ($+0.3\,\mu$s mean in \cref{tab:summary}). Enabling \eco{}'s online tile planner and periodic placement removes a final $9.4\,\mu$s ($81.9\,\mu$s), running $25.5\%$ faster than MegaMoE + EPLB (E2E) at $T{=}128$ ($30.5\%$ at $T{=}16$, $86.7$ to $60.3\,\mu$s), $0.3\,\mu$s ahead of Greedy Oracle ($82.2\,\mu$s), and within $0.4\,\mu$s of Exact MIP ($81.5\,\mu$s), while matching or beating Greedy Oracle on 7 of 24 settings.

    \paragraph{Achieved HBM bandwidth and remaining gap.}
    To reflect inter-layer KV-cache eviction, we flush the on-chip L2 cache (via an oversized buffer read exceeding L2 capacity) before each step and record in-kernel hardware clock breakdowns across all 24 settings. Mean slowest-device GEMM bandwidth $\text{BW}_s$ rises from $56.2\%$ of $\text{BW}_{\max}$ in MegaMoE and $65.6\%$ in MegaMoE + EPLB to $75.8\%$ in SP-MoE + EPLB and $80.9\%$ in \sys{} (within $0.8$ percentage points of Exact MIP). On DeepSeek-V4.1-Flash EP8, $\text{BW}_s$ hits $95.0\%$ of $\text{BW}_{\max}$, matching the local-HBM plateau in \cref{fig:bw-roofline}. Across all 24 settings, \sys{} lowers mean BW loss from $52.3\,\mu$s in MegaMoE to $15.6\,\mu$s, cuts extra copy reads by $58\%$, and shrinks Load Imbalance to $2.1\text{--}6.5\,\mu$s with zero planning $\text{Bubble}$. Latency stays within $1.05\text{--}1.26\times$ of the 1-copy Memory Floor at EP8 and $1.49\text{--}1.55\times$ on DeepSeek-V4.1-Flash EP32, where output combine ($10.7\text{--}19.1\,\mu$s) dominates the residual gap.

    \paragraph{Comparison with DeepEP.}
    We also benchmark DeepEP~\cite{deepep} (\texttt{v1.2.1}) in the same process over the multi-node high-speed interconnect. Using all-EU resources and $1.74\text{--}2.39\,\mathrm{GB/device}$ of static pools lets DeepEP-LL run standalone dispatch and combine in $39.1\text{--}77.8\,\mu$s versus $54.9\text{--}219.6\,\mu$s for push-then-pull on the $\sim\!5\text{--}10\%$ communication EUs ($0.12\text{--}1.56\,\mathrm{GB/device}$ ring buffer). Paired with DeepGEMM~\cite{deepgemm} across a full MoE layer, however, \sys{} is $1.92\text{--}2.57\times$ faster than serial DeepEP-LL and $3.33\text{--}4.75\times$ faster than dual-microbatch overlap, since occupying all EUs blocks single-batch overlap while two $T/2$ micro-batches reload weights from HBM twice.

    \subsection{End-to-End Serving in SGLang}
    \label{sec:eval-tpot}

    \begin{table}[!htb]
      \centering\fontsize{9.2}{11.2}\selectfont
      \setlength{\tabcolsep}{0pt}
      \caption{\textbf{End-to-end 32-device SGLang decode TPOT (ms/token) and cluster throughput on DeepSeek-V4.1-Flash ($2\mathrm{K}$ context, \texttt{DP32+EP32}).} Compares 1-copy MegaMoE ($384$ total expert copies across 32 devices, one per expert) against $+2$ extra copies/device ($448$ total expert copies). $\Delta$~TPOT reports \sys{} vs.\ MegaMoE + EPLB.}
      \label{tab:sglang}
      \begin{tabular*}{\textwidth}{@{\extracolsep{\fill}}lrrrrrr@{}}
        \toprule
        Regime & 1-copy MegaMoE & MegaMoE + EPLB & SP-MoE + EPLB & \sysname & $\Delta$ TPOT & Cluster Tok/s \\
        \midrule
        2K, $T{=}16$   & 6.57 & 7.09 & 6.81 & \textbf{6.26} & $-11.7\%$ &  81.8k \\
        2K, $T{=}32$   & 7.32 & 7.52 & 7.26 & \textbf{6.67} & $-11.2\%$ & 153.5k \\
        2K, $T{=}64$   & 8.20 & 7.99 & 7.70 & \textbf{7.13} & $-10.8\%$ & 287.4k \\
        2K, $T{=}128$  & 9.22 & 8.95 & 8.93 & \textbf{7.93} & $-11.4\%$ & 516.7k \\
        \bottomrule
      \end{tabular*}
    \end{table}

    \begin{figure}[!htb]
      \centering
      \begin{tikzpicture}
        \begin{semilogxaxis}[
            scale only axis,
            width=0.54\textwidth,
            height=1.02in,
            log basis x=2,
            axis lines=box,
            axis line style={draw=black!75, line width=0.52pt},
            tick align=inside, tick style={draw=black!65, line width=0.42pt},
            tick label style={font=\rmfamily\fontsize{8.2}{9.4}\selectfont, text=black!85},
            label style={font=\rmfamily\fontsize{8.8}{10.0}\selectfont, text=black!90},
            grid=both,
            grid style={densely dashed, line width=0.32pt, draw=black!16},
            xmin=13.5, xmax=148,
            ymin=5.95, ymax=9.55,
            xtick={16,32,64,128},
            xticklabels={16 (512),32 (1024),64 (2048),128 (4096)},
            ytick={6.5,7.5,8.5,9.5},
            xlabel={Tokens / device $T$ (cluster concurrency)}, xlabel style={yshift=1pt},
            ylabel={Decode TPOT (ms/token)}, ylabel style={yshift=-2pt},
            legend style={
              at={(0.5,1.14)}, anchor=south, legend columns=4,
              legend cell align={left},
              draw=none, fill=none, inner sep=0pt, row sep=1pt,
              font=\rmfamily\fontsize{8.2}{9.4}\selectfont,
              /tikz/every even column/.append style={column sep=6pt}}
          ]
          \addplot[color=otpurple!52, densely dotted, line width=1.10pt, mark=square*, mark options={solid}, mark size=1.45pt]
            coordinates {(16,6.57) (32,7.32) (64,8.20) (128,9.22)};
          \addplot[color=otpurple!88!black, densely dashdotted, line width=1.20pt, mark=triangle*, mark options={solid}, mark size=1.65pt]
            coordinates {(16,7.09) (32,7.52) (64,7.99) (128,8.95)};
          \addplot[color=otblue!88!black, dashed, line width=1.20pt, mark=triangle*, mark options={solid}, mark size=1.65pt]
            coordinates {(16,6.81) (32,7.26) (64,7.70) (128,8.93)};
          \addplot[color=otorange!88!red!90!black, solid, line width=1.65pt, mark=*, mark size=1.70pt]
            coordinates {(16,6.26) (32,6.67) (64,7.13) (128,7.93)};
          \legend{1-copy MegaMoE, MegaMoE + EPLB, SP-MoE + EPLB, \sysname}
        \end{semilogxaxis}
      \end{tikzpicture}
      \caption{\textbf{32-device SGLang end-to-end decode TPOT across batch sizes ($2\mathrm{K}$ context, DeepSeek-V4.1-Flash, \texttt{DP32+EP32}).} Flattening EU-partitioned kernels into SGLang's top-level execution graph as described in Section~\ref{sec:impl} lets SP-MoE + EPLB beat MegaMoE + EPLB across all $T$, while \sys{} achieves the lowest TPOT throughout.}
      \label{fig:sglang-obs2}
    \end{figure}
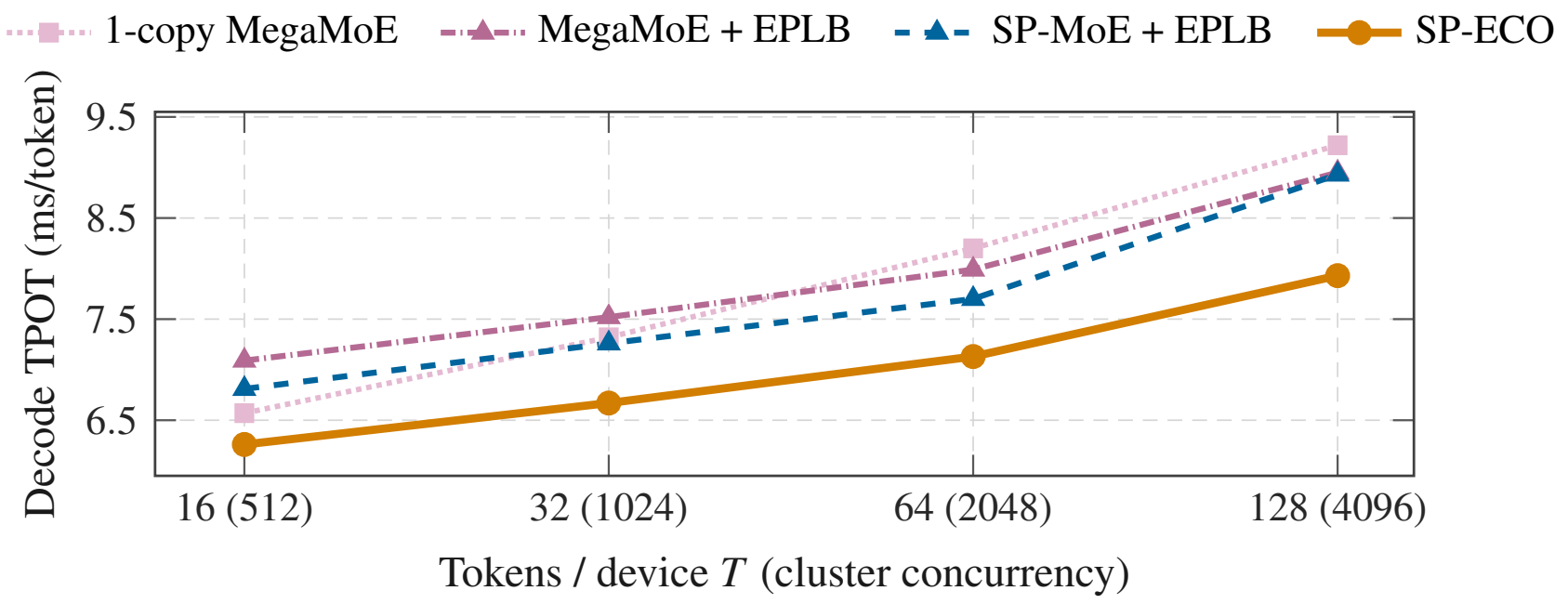

    On the 32-device multi-node high-speed interconnect cluster (\cref{tab:sglang,fig:sglang-obs2}), \sys{} lowers end-to-end decode TPOT by $10.8\text{--}11.7\%$ over MegaMoE + EPLB, $7.4\text{--}11.3\%$ over SP-MoE + EPLB, and up to $14.1\%$ over 1-copy MegaMoE, reaching $516.7\mathrm{k\,tok/s}$ ($7.93\,\mathrm{ms/token}$) at $T{=}128$ with $0.00\,\mathrm{GB}$ extra memory over SP-MoE + EPLB (identical KV capacity). Hardware profiling of steady-state execution graphs separates three effects. First, flattening the EU-partitioned kernels into the top-level execution graph with dependent-launch overlap keeps step-wide gaps at $40\text{--}44\,\mu$s versus MegaMoE's $91\text{--}100\,\mu$s, letting SP-MoE + EPLB beat MegaMoE + EPLB across all $T$. Next, switching to \eco{} dispatch lowers TPOT to $7.32$ and $8.42\,\mathrm{ms}$ ($T{=}64, 128$), while fused input quantization and direct logical-ID routing remove EPLB's $330\text{--}392\,\mu$s/step remapping cost ($186\text{--}207$ vs.\ $556\text{--}587\,\mu$s/step). Finally, online whole-tile planning brings MoE kernel time to $64.4\text{--}79.8\,\mu$s/layer ($13.3\text{--}17.4\%$ below MegaMoE + EPLB and up to $28.1\%$ below 1-copy MegaMoE). Adding more than $+2$ extra copies/device under MegaMoE + EPLB at $T{=}64$ hurts TPOT, rising from $7.99\,\mathrm{ms}$ past 1-copy MegaMoE ($8.20\,\mathrm{ms}$) to $8.21\,\mathrm{ms}$ ($+4$) and $8.48\,\mathrm{ms}$ ($+8$).

    Speedups hold at long contexts as well. Steady-state $8\mathrm{K}$ decode reduces TPOT by $10.2\text{--}11.3\%$ ($6.69$ vs.\ $7.55\,\mathrm{ms}$ at $T{=}32$, and $7.23$ vs.\ $8.05\,\mathrm{ms}$ per-step execution-graph time at $T{=}64$), while $32\mathrm{K}$ at $T{=}64$ cuts TPOT by $11.7\%$ ($7.28$ vs.\ $8.24\,\mathrm{ms}$, $281.5\mathrm{k\,tok/s}$, $-17.4\%$ MoE kernel time). Because DeepSeek-V4.1-Flash pairs sliding-window attention with a sparse token indexer, attention time barely grows from $2\mathrm{K}$ to $32\mathrm{K}$ ($1.30$ to $1.34\,\mathrm{ms/step}$), leaving MoE at $38\text{--}45\%$ of active device time.

    \subsection{Tile Balance and Copy Scaling}
    \label{sec:eval-limit}

    \begin{figure}[!htb]
      \centering
      \begin{tikzpicture}
        \begin{axis}[
            name=lim1,
            scale only axis,
            width=0.30\textwidth,
            height=0.94in,
            axis lines=box,
            axis line style={draw=black!75, line width=0.52pt},
            tick align=inside, tick style={draw=black!65, line width=0.42pt},
            tick label style={font=\rmfamily\fontsize{8.0}{9.2}\selectfont, text=black!85},
            label style={font=\rmfamily\fontsize{8.5}{9.7}\selectfont, text=black!90},
            ymajorgrids=true, grid style={densely dashed, line width=0.32pt, draw=black!16},
            xmin=0.5, xmax=24.5,
            ymin=0.96, ymax=1.31,
            xtick={1,6,12,18,24},
            ytick={1.00,1.10,1.20},
            yticklabels={1.00$\times$,1.10$\times$,1.20$\times$},
            xlabel={Layer-step (3 steps ${\times}$ 8 layers)}, xlabel style={yshift=1pt},
            ylabel={Peak / floor}, ylabel style={yshift=-2pt},
            legend style={
              at={(0.98,0.96)}, anchor=north east, legend columns=2,
              legend cell align={left},
              draw=none, fill=white, fill opacity=0.88, text opacity=1,
              inner xsep=2pt, inner ysep=1pt,
              font=\rmfamily\fontsize{7.8}{8.9}\selectfont,
            /tikz/every even column/.append style={column sep=6pt}}
          ]
          \addplot[color=otblue!85!black, densely dashdotted, line width=0.90pt, mark=square*, mark size=1.45pt] coordinates {
            (1,1.105) (2,1.158) (3,1.158) (4,1.158) (5,1.100) (6,1.100)
            (7,1.200) (8,1.100) (9,1.150) (10,1.158) (11,1.211) (12,1.158)
            (13,1.211) (14,1.211) (15,1.158) (16,1.200) (17,1.150) (18,1.150)
          (19,1.100) (20,1.100) (21,1.100) (22,1.211) (23,1.150) (24,1.211)};
          \addplot[color=otorange!90!black, line width=1.25pt, mark=*, mark size=1.55pt] coordinates {
            (1,1.000) (2,1.000) (3,1.000) (4,1.053) (5,1.000) (6,1.000)
            (7,1.000) (8,1.000) (9,1.000) (10,1.000) (11,1.000) (12,1.000)
            (13,1.000) (14,1.000) (15,1.000) (16,1.000) (17,1.050) (18,1.000)
          (19,1.000) (20,1.000) (21,1.000) (22,1.053) (23,1.000) (24,1.053)};
          \draw[densely dashed, draw=otteal!80!black, line width=0.80pt]
          (axis cs:0.5,1.000) -- (axis cs:24.5,1.000);
          \legend{EPLB, \econame}
        \end{axis}
        \node[anchor=south west, yshift=3pt, font=\rmfamily\fontsize{8.2}{9.4}\selectfont\bfseries, text=black!90] at (lim1.north west) {(a) Per-step peak / floor};

        \begin{axis}[
            name=lim2, at={(lim1.east)}, anchor=west, xshift=1.35cm,
            scale only axis,
            ybar,
            bar shift=0pt,
            bar width=12.5pt,
            width=0.39\textwidth,
            height=0.94in,
            axis lines=box,
            axis line style={draw=black!75, line width=0.52pt},
            tick align=inside, tick style={draw=black!65, line width=0.42pt},
            tick label style={font=\rmfamily\fontsize{8.0}{9.2}\selectfont, text=black!85},
            label style={font=\rmfamily\fontsize{8.5}{9.7}\selectfont, text=black!90},
            ymajorgrids=true, grid style={densely dashed, line width=0.32pt, draw=black!16},
            ymin=0.0, ymax=2.22, clip=false,
            symbolic x coords={MET,Rel,EPL,Tok,GCE},
            xtick={MET,Rel,EPL,Tok,GCE},
            xticklabels={METRO,Relief,EPLB,Token bal.,\econame},
            xtick style={draw=none},
            xticklabel style={font=\rmfamily\fontsize{7.6}{8.7}\selectfont, text=black!85},
            ytick={0.0,0.5,1.0,1.5,2.0},
            yticklabels={0,0.5$\times$,1.0$\times$,1.5$\times$,2.0$\times$},
            xlabel={Policy (EP32 trace, 480 layer-steps)}, xlabel style={yshift=1pt},
            ylabel={Peak / floor}, ylabel style={yshift=-2pt},
            enlarge x limits=0.14
          ]
          \addplot[ybar, draw=otblue!80!black, fill=otblue!22,
          postaction={pattern=north east lines, pattern color=otblue!80!black}, line width=0.50pt]
          coordinates {(MET,1.650) (Rel,1.267) (EPL,1.149) (Tok,1.113)};
          \addplot[ybar, draw=otorange!85!black, fill=otorange!82, line width=0.58pt]
          coordinates {(GCE,1.009)};
          \draw[densely dashed, draw=otteal!80!black, line width=0.85pt]
          ({rel axis cs:0,0}|-{axis cs:MET,1.000}) -- ({rel axis cs:1,0}|-{axis cs:GCE,1.000});
          \node[name=tflbl, anchor=north east, fill=white, fill opacity=0.88, text opacity=1, inner xsep=2pt, inner ysep=1.5pt, font=\rmfamily\fontsize{7.4}{8.5}\selectfont\bfseries, text=otteal!80!black]
          at (rel axis cs:0.98,0.95) {\hspace*{0.36cm}Tile floor ($1.00\times$)};
          \node[font=\rmfamily\fontsize{7.8}{8.9}\selectfont, text=black!85, anchor=south] at (axis cs:MET,1.650) {$1.650\times$};
          \node[font=\rmfamily\fontsize{7.8}{8.9}\selectfont, text=black!85, anchor=south] at (axis cs:Rel,1.267) {$1.267\times$};
          \node[font=\rmfamily\fontsize{7.8}{8.9}\selectfont, text=black!85, anchor=south] at (axis cs:EPL,1.149) {$1.149\times$};
          \node[font=\rmfamily\fontsize{7.8}{8.9}\selectfont, text=black!85, anchor=south] at (axis cs:Tok,1.113) {$1.113\times$};
          \node[font=\rmfamily\fontsize{7.8}{8.9}\selectfont, text=otorange!85!black, anchor=south, yshift=1.5pt] at (axis cs:GCE,1.009) {$1.009\times$};
        \end{axis}
        \draw[densely dashed, draw=otteal!80!black, line width=0.85pt]
        ([xshift=2.2pt]tflbl.west) -- ([xshift=12.5pt]tflbl.west);
        \node[anchor=south west, yshift=3pt, font=\rmfamily\fontsize{8.2}{9.4}\selectfont\bfseries, text=black!90] at (lim2.north west) {(b) Mean peak tiles normalized to floor};
      \end{tikzpicture}
      \caption{\textbf{Tile floor proximity (DeepSeek-V4.1-Flash, 32 devices, EP32, $T{=}128$).} (a)~Per-step ratio of peak device tiles to the placement's tile floor across 24 layer-steps (20/24 hit $1.000\times$). (b)~Mean peak tiles normalized to the tile floor ($19.55$ tiles) across 480 layer-steps (\emph{Token bal.} balances raw tokens on \eco{}'s layout).}
      \label{fig:limit}
    \end{figure}
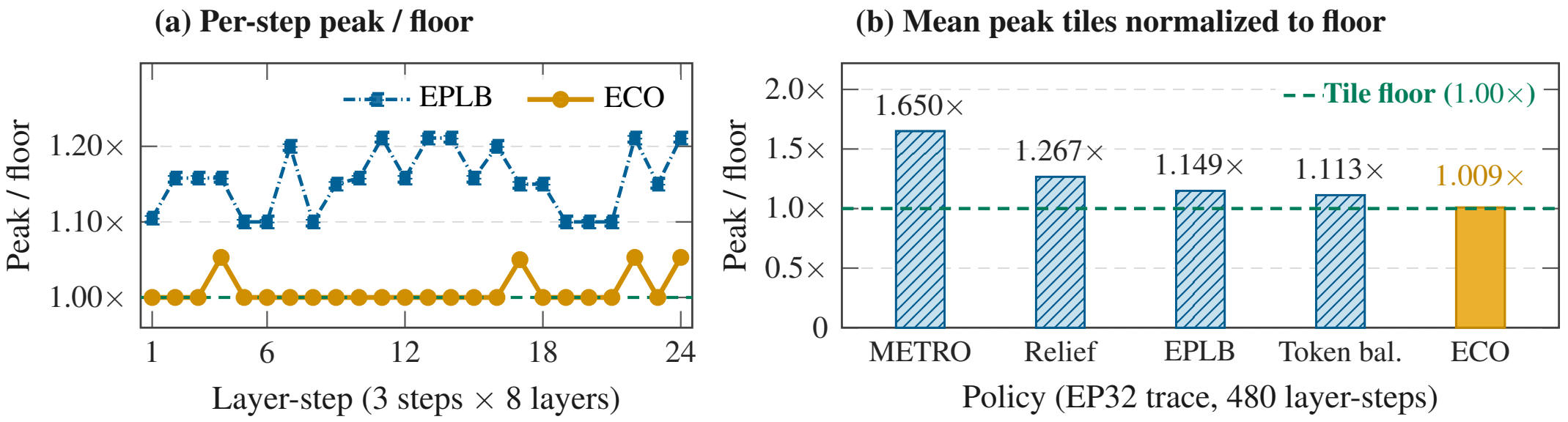

Across 480 DeepSeek-V4.1-Flash layer-steps at $T{=}128$ (\cref{fig:limit}), \eco{} stays within $0.2\text{--}0.9\%$ of the placement's tile floor at EP8--EP32 ($3.0\%$ at EP64) and hits the exact floor on $82.5\text{--}91.5\%$ of steps. Online heuristics sit much higher: METRO~\cite{metro} balances activated-expert counts ($65.0\%$ above floor), Relief~\cite{relief} runs a standalone routing kernel ($26.7\%$ above), and token-only balancing on \eco{}'s layout still adds $11.3\%$ ($22.44$ vs.\ $19.88$ peak tiles at EP32). Over 5,000 steps without rebalancing, EPLB's tile imbalance drifts from $1.191$ to $1.243$, whereas \eco{} holds $1.054\text{--}1.068$.

Scaling from $+0$ to $+8$ extra copies/device on GLM-5.3 EP8 at $T{=}128$ (\cref{fig:anomalies}b) pushes EPLB from $27.4$ to $36.2$ activated copies on the slowest device. \eco{} activates $27.8\text{--}28.6$ copies and lowers latency monotonically from $200.5\,\mu$s ($+0$) to $131.8\,\mu$s ($+2$) and $128.5\,\mu$s ($+8$), matching the monotonic latency drop seen on DeepSeek-V4.1-Flash EP8 and EP16.

    \subsection{Online Planning Overhead}
    \label{sec:eval-planner}

    \begin{figure}[!htb]
      \centering
      \begin{tikzpicture}[font=\rmfamily\fontsize{7.45}{8.6}\selectfont, x=1cm, y=0.94cm,
          >={Stealth[length=1.40mm, width=1.10mm]},
          lane/.style={rounded corners=1.0pt, draw=black!36, line width=0.46pt, fill=black!1.5}]
        % Canvas bounds: x(t) = 2.20 + 0.172*t for t in [0,70] -> ends at 14.240
        \path (0.10,-0.55) (14.45,1.90);

        % Vertical dashed time gridlines
        \foreach \t/\xpos in {0/2.200, 10/3.920, 20/5.640, 30/7.360, 40/9.080, 50/10.800, 60/12.520, 70/14.240} {
          \draw[densely dashed, draw=black!13, line width=0.34pt] (\xpos,0.00) -- (\xpos,1.84);
        }

        % Upper Lane: Comm EUs (~10% EUs), y in [1.28, 1.80]
        \node[anchor=east, align=right, font=\rmfamily\fontsize{7.85}{9.0}\selectfont\bfseries, text=black!86] at (2.05,1.54)
        {Comm EUs\\[-0.6pt]{\normalfont\fontsize{7.15}{8.1}\selectfont\color{black!65}($\sim\!10\%$)}};
        \draw[lane] (2.200,1.28) rectangle (14.240,1.80);

        % Stage 1: Route + Plan + 1st pull (0 -> 18.5 us, x = 2.200 -> 5.382)
        \filldraw[rounded corners=0.6pt, fill=otorange!28, draw=otorange!82!black, line width=0.48pt]
        (2.200,1.32) rectangle (5.382,1.76);
        \node[align=center, font=\rmfamily\fontsize{7.40}{8.5}\selectfont, text=black!92] at (3.791,1.54)
        {Route + plan + 1st pull};

        % Stage 2: Remaining multi-copy pulls (18.5 -> 34.4 us mean, x = 5.382 -> 8.117)
        \filldraw[rounded corners=0.6pt, fill=otteal!30, draw=otteal!76!black, line width=0.48pt]
        (5.382,1.32) rectangle (8.117,1.76);
        \node[align=center, font=\rmfamily\fontsize{7.40}{8.5}\selectfont, text=black!92] at (6.750,1.54)
        {Remaining pulls};

        \node[font=\rmfamily\fontsize{7.40}{8.5}\selectfont\itshape, text=black!48] at (11.18,1.54)
        {idle};

        % Middle Band: Plan Headroom Callout (18.5 -> 49.0 us, x = 5.382 -> 10.628)
        \fill[otblue!10] (5.382,0.72) rectangle (10.628,1.26);
        \draw[densely dashed, draw=black!48, line width=0.46pt] (5.382,0.68) -- (5.382,1.28);
        \draw[densely dashed, draw=black!48, line width=0.46pt] (10.628,0.68) -- (10.628,1.28);
        \draw[<->, draw=otblue!82!black, line width=0.68pt] (5.44,1.10) -- (10.57,1.10);
        \node[font=\rmfamily\fontsize{7.40}{8.5}\selectfont\bfseries, text=otblue!85!black] at (8.005,0.88)
        {Plan headroom: $28\text{--}33\,\mu$s};

        % Lower Lane: Compute EUs (~90% EUs), y in [0.18, 0.70]
        \node[anchor=east, align=right, font=\rmfamily\fontsize{7.85}{9.0}\selectfont\bfseries, text=black!86] at (2.05,0.44)
        {Compute EUs\\[-0.6pt]{\normalfont\fontsize{7.15}{8.1}\selectfont\color{black!65}($\sim\!90\%$)}};
        \draw[lane] (2.200,0.18) rectangle (14.240,0.70);

        % Stage 1: Shared + 1-copy GEMM (GEMM 1, 0 -> 49.0 us mean, x = 2.200 -> 10.628)
        \filldraw[rounded corners=0.6pt, fill=otblue!28, draw=otblue!78!black, line width=0.48pt]
        (2.200,0.22) rectangle (10.628,0.66);
        \node[font=\rmfamily\fontsize{7.40}{8.5}\selectfont, text=black!92] at (6.414,0.44)
        {Shared + 1-copy GEMM (\textbf{GEMM~1})};

        % Stage 2: Multi-copy GEMM (GEMM 2, 49.0 -> 64.8 us mean, x = 10.628 -> 13.346)
        \filldraw[rounded corners=0.6pt, fill=otblue!44, draw=otblue!84!black, line width=0.48pt]
        (10.628,0.22) rectangle (13.346,0.66);
        \node[font=\rmfamily\fontsize{7.35}{8.4}\selectfont, text=black!94] at (11.987,0.44)
        {Multi-copy (\textbf{GEMM~2})};

        % Bottom calibrated Time (us) axis (0..70 us)
        \draw[draw=black!75, line width=0.52pt] (2.200,0.00) -- (14.240,0.00);
        \foreach \t/\xpos in {0/2.200, 10/3.920, 20/5.640, 30/7.360, 40/9.080, 50/10.800, 60/12.520, 70/14.240} {
          \draw[draw=black!68, line width=0.45pt] (\xpos,0.00) -- (\xpos,0.08);
          \node[anchor=north, font=\rmfamily\fontsize{7.40}{8.5}\selectfont, text=black!85] at (\xpos,-0.02) {\t};
        }
        \node[anchor=north, font=\rmfamily\fontsize{7.85}{9.0}\selectfont, text=black!90] at (8.22,-0.28)
        {Time from kernel start ($\mu$s)};
      \end{tikzpicture}
      \caption{\textbf{Measured two-lane timeline on EP32 ($32$ devices, DeepSeek-V4.1-Flash, $T{=}128$, 32-device means).} Route exchange, planning, and the first pull finish in $18.5\,\mu$s, leaving $28\text{--}33\,\mu$s of headroom before shared and 1-copy GEMMs end ($46.4\text{--}51.8\,\mu$s). Remaining pulls end in $28.7\text{--}43.9\,\mu$s, so GEMM~2 waits $0\,\mu$s.}
      \label{fig:eco-hide}
    \end{figure}
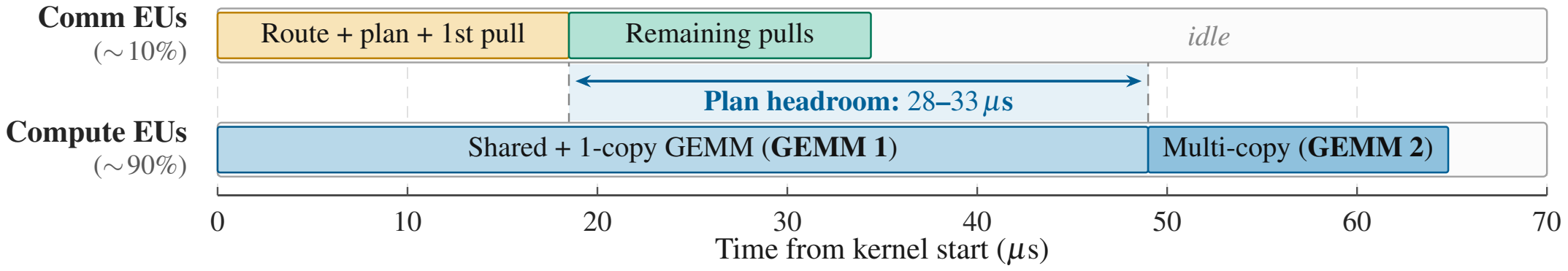

    Because compute EUs run shared and 1-copy experts first, they need the multi-copy plan only after GEMM~1 ends. Even on 32 devices (\cref{fig:eco-hide}), route exchange, planning, and the first pull finish in $18.5\,\mu$s inside GEMM~1's $46.4\text{--}51.8\,\mu$s window, and remaining pulls finish before GEMM~2 with zero $\text{Bubble}$ (at EP8 and EP16, 1-copy compute lasts $3.6\text{--}7.7\times$ planning). On uneven batches including zero-token devices, \sys{} matches reference outputs bitwise and beats SP-MoE + EPLB by $5.2\text{--}21.5\%$. Across 64-step bursts at $T{=}64$ (GLM-5.3 EP8, DeepSeek-V4.1-Flash EP16), it lowers P99 latency by $25.8\text{--}26.7\%$ over MegaMoE + EPLB and $11.7\text{--}16.7\%$ over SP-MoE + EPLB.

    \subsection{Operating Boundaries}
    \label{sec:eval-residuals}

    With $12$ experts/device (DeepSeek-V4.1-Flash EP32), \sys{} runs in $60.26\text{--}68.94\,\mu$s for $T\in\{16,32,64\}$, within $0.1\text{--}0.7\,\mu$s of Exact MIP and $8.6\text{--}14.0\%$ faster than SP-MoE + EPLB. With $8$ experts/device (GLM-5.3 EP32), only $7$ 1-copy experts ($\sim\!20\,\mu$s) remain, yet push-then-pull avoids 3-step stalls and holds latency to $57.26\text{--}92.46\,\mu$s ($11.8\text{--}25.5\%$ below MegaMoE + EPLB and $1.8\text{--}10.1\%$ below SP-MoE + EPLB), leaving $3.3\text{--}4.3\,\mu$s exposed over Exact MIP at $T\in\{16,32\}$.

    %-------------------------------------------------------------------------------
    \section{Generalizable Lessons and Limitations}
    \label{sec:methodology}
    %-------------------------------------------------------------------------------

    Three takeaways from designing \eco{} apply broadly across modern parallel accelerator architectures. First, because matrix units load full expert weights per $M$-token tile, decode balancers should pack whole tiles and leave unused copies idle rather than equalizing token counts. Second, pushing tiny routes before pulling activations gives receivers a global view inside compact ring buffers. Third, running fixed-location work ahead of replicated work opens a free planning window on isolated communication EUs.

    \paragraph{Limitations.}
    At EP32, output combine ($10.7\text{--}19.1\,\mu$s) dominates the remaining gap, keeping DeepSeek-V4.1-Flash EP32 at $1.49\text{--}1.55\times$ the 1-copy Memory Floor. Setups with $\le\!8$ experts/device narrow the 1-copy window and leave $1.4\text{--}4.3\,\mu$s exposed above Exact MIP. Finally, our live SGLang deployment covers up to 32 interconnected devices (\texttt{DP32+EP32}, $516.7\mathrm{k\,tok/s}$) with dedicated communication EUs, leaving multi-tenant prefix caching and $>32$-device clusters to future work.

    %-------------------------------------------------------------------------------
    \section{Related Work}
    \label{sec:related}
    %-------------------------------------------------------------------------------

    \paragraph{MoE communication and accelerator spatial sharing.}
    Distributed MoE runtimes (Tutel~\cite{tutel}, FasterMoE~\cite{fastermoe}, Lina~\cite{lina}, DeepEP~\cite{deepep}, NCCL~EP~\cite{nccl_ep,deepspeedmoe}), serving engines~\cite{megascaleinfer,megablocks,flashinfer,flashdecodingpp}, and multi-NIC transports such as UEP~\cite{uep}, FuseLink~\cite{fuselink}, and EPIC~\cite{epic} rely on standalone dispatch kernels or dual-microbatch overlap. Intra-EU fusion kernels (FLUX~\cite{flux}, TileLink~\cite{tilelink}, Syncopate~\cite{syncopate}, DeepGEMM~\cite{deepgemm}, FlashMoE~\cite{flashmoe}, Comet~\cite{comet}) and NanoFlow~\cite{nanoflow} overlap communication with GEMMs on shared EUs, where thread group contention throttles HBM bandwidth in decode~\cite{overlap_interference}. Unlike prior accelerator partitioning work~\cite{reef,paella,orion,tally,lithos,gcmoe}, \sys{} puts isolated communication EUs to work on tile pulls and online planning.

    \paragraph{Expert placement and online load balancing.}
    Periodic placement systems (EPLB~\cite{deepseekai2024deepseekv3}, SmartMoE~\cite{smartmoe}, FlexMoE~\cite{flexmoe}, Lazarus~\cite{lazarus}) and weight prefetchers~\cite{probe,expertflow} react too slowly for per-step decode skew, Tessera~\cite{tessera} hides imbalance in training backward passes, and host offloading~\cite{moelightning,kairox,localmoe} targets PCIe bottlenecks rather than sub-$100\,\mu$s decode. Online routers~\cite{metro,libra,capacityaware,tempo,realb,relief} ignore tile rounding and extra copy reads or launch standalone planners, while request schedulers~\cite{orca,sarathi,vllm,sglang,distserve} sit above the MoE layer. \eco{} couples dispatch, planning, and two-stage GEMMs inside one SP-MoE kernel.

    %-------------------------------------------------------------------------------
    \section{Conclusion}
    \label{sec:conclusion}
    %-------------------------------------------------------------------------------

    We presented \eco{}, a single-kernel MoE decode operator built on spatial EU partitioning in SP-MoE (\sys{}). \eco{} replaces three-step dispatch with push-then-pull, runs 1-copy experts before multi-copy experts to hide online planning on communication EUs, and packs multi-copy tokens into whole tiles while skipping idle copies. Across 8--32 device benchmarks, \sys{} cuts MoE latency by up to $29.1\%$ over MegaMoE + EPLB, matching an offline MIP oracle within $1\,\mu$s on most settings, and cuts 32-device SGLang decode TPOT by $10.8\text{--}11.7\%$ up to $32\mathrm{K}$ context ($516.7\mathrm{k\,tok/s}$) with zero extra memory.
    %-------------------------------------------------------------------------------
    \bibliographystyle{plainnat}
    \bibliography{main}

\end{document}